\documentclass[showpacs,preprintnumbers,amssymb,twocolum,aps,reprint,superscriptaddress,showkeys,amsmath,floatfix]{revtex4-2}

\usepackage{graphicx}
\usepackage{dcolumn}
\usepackage[dvipsnames]{xcolor}
\usepackage{bm}
\usepackage{amsmath}
\usepackage{amssymb}
\usepackage{epsfig}
\usepackage{amsfonts}
\usepackage{mathrsfs} 
\usepackage{lineno,hyperref}
\usepackage{array}
\usepackage{float}
\usepackage{microtype}
\usepackage{multirow}
\usepackage{adjustbox}
\usepackage[english]{babel}
\usepackage{epstopdf}
\usepackage{blindtext}
\usepackage{booktabs}
\usepackage{subcaption}

\usepackage{tikz}
\usepackage{pgfplots}
\pgfplotsset{compat=1.18}

\usepackage[a4paper, total={6.8in, 10in}]{geometry}
\usepackage{appendix}

\def \be{\begin{equation}}
\def \ee{\end{equation}}
\def \ben{\begin{eqnarray}}
\def \een{\end{eqnarray}}

\def \n{\nonumber\\}

\begin{document}

\title{Quantum-Spin Raychaudhuri Dynamics in DBI $k-$Essence Emergent Spacetime: Fermionic Backreaction and Focusing}

\author{Goutam Manna}
\email{goutammanna.pkc@gmail.com }
\affiliation{Department of Physics, Prabhat Kumar College, Contai, Purba Medinipur 721404, India} 
\affiliation{Institute of Astronomy, Space and Earth Science, Kolkata 700054, India}

\date{\today}

\begin{abstract}
We study quantum-spin corrections to gravitational focusing by deriving a generalized Raychaudhuri equation for fermionic flows in a Dirac-Born-Infeld (DBI) $k$-essence emergent spacetime. Our setup couples a noncanonical DBI scalar field, which induces an effective (emergent) metric, to a massive Dirac field that propagates minimally on this geometry. Starting from a single action for the gravitational, scalar, and fermionic sectors, we obtain the coupled field equations, the covariantly conserved fermionic current, and a semiclassical (WKB) expansion that governs spin-dependent propagation. Using the Dirac-current congruence as the relevant kinematical object, we derive an exact focusing equation in the emergent geometry and isolate the leading contributions from quantum gradients and spin, including spin-curvature coupling and the scalar-gradient forces characteristic of the DBI construction. We then incorporate fermionic backreaction in a self-consistent way and examine how these effects alter the usual convergence conditions. Finally, we discuss the implications for caustic formation and cosmological evolution, highlighting parameter regimes in which the combined effects of the emergent geometry and quantum spin corrections reduce focusing and may help prevent singular behavior.
\end{abstract}



\maketitle

\section{Introduction}
\label{sec:introduction}

Dirac’s relativistic wave equation gives the minimal field-theoretic description of spin-$1/2$ matter and, in doing so, famously predicts the existence of antiparticles \cite{Dirac1928}. Once gravity is present, fermions cannot couple to the metric alone: local Lorentz symmetry is implemented with a tetrad and an associated spin connection, which together define the generally covariant Dirac operator and a notion of spinorial parallel transport with no direct scalar analogue \cite{Fock1929, BirrellDavies1982, Wald1994, Pollock2010}. How this spin structure reshapes quantum propagation, for instance through spin-dependent phases and curvature-induced focusing effects, is therefore a key ingredient in semiclassical gravity and quantum field theory in curved spacetime \cite{Kain2023, Wang2024}.\\

Curvature-driven dynamics can be organized by tracking not a single worldline, but a bundle (a \,\emph{congruence}) of nearby timelike or null geodesics. The Raychaudhuri equation then describes, in practice, how the bundle evolves, whether the separation between neighboring trajectories grows or shrinks along the flow \cite{Raychaudhuri1955,Wald1984,Poisson2004,MisnerThorneWheeler1973}. In this form the impact of curvature is explicit: it enters as a driver of focusing (and, in special situations, defocusing) of the congruence \cite{Wald1984,Poisson2004,MisnerThorneWheeler1973}. Under the usual energy and causality assumptions, this focusing mechanism is a central ingredient in the Hawking--Penrose singularity theorems \cite{HawkingEllis1973,Wald1984,Poisson2004,MisnerThorneWheeler1973}. In particular, for an initially converging congruence the Raychaudhuri equation typically leads to conjugate points (caustics) forming after a finite affine parameter \cite{Wald1984,Poisson2004,MisnerThorneWheeler1973}.

In its standard form the Raychaudhuri equation is kinematical: it treats the congruence as a collection of classical curves and does not, by itself, specify what fundamental matter degrees of freedom are doing \cite{Wald1984,Poisson2004,MisnerThorneWheeler1973}. Several extensions explore how additional physics feeds into the same focusing logic. Das formulated a ``quantum Raychaudhuri equation'' by associating the congruence with Bohmian trajectories, so that an effective quantum potential contributes gradient terms that can compete with classical focusing \cite{Bohm1952,Das2014}. More recently, curvature-driven evolution has also been revisited in explicitly fermionic settings, for example, in the presence of torsion-induced four-fermion interactions and their imprint on Raychaudhuri-type evolution \cite{Choudhury2024}. Since the Bohmian construction is based on a scalar wave function and therefore misses intrinsic spin, a natural next step is to develop an analogous framework directly for Dirac fields, especially in situations where the relevant (effective) geometry can itself change dynamically.

Building on this picture, a spin-sensitive (spinorial) extension is most naturally developed starting from the Dirac equation in curved spacetime and its generally covariant coupling to geometry \cite{BirrellDavies1982,Wald1994,Pollock2010}. In the semiclassical limit, a WKB treatment of localized fermionic wave packets goes beyond the leading eikonal (ray) approximation and produces corrections that depend explicitly on the spin polarization \cite{Audretsch1981,Kain2023,Wang2024}. Oancea and Kumar showed that these subleading effects can be organized into effective transport equations, making contact with the gravitational spin Hall effect and with Mathisson-Papapetrou-type dynamics \cite{Oancea2023}. More broadly, the well-known spin-curvature coupling of relativistic spinning matter leads to motion that is generically nongeodesic \cite{Mathisson1937,Papapetrou1951,Dixon1970,Poisson2004}. This provides a clear mechanism by which fermionic spin can feed back into the evolution, and, in particular, the focusing properties, of a congruence defined by particle or wave-packet trajectories.\\

Noncanonical scalar-field theories add an extra layer of geometry beyond the spacetime metric itself. A standard example is $k$-essence, where the Lagrangian is an arbitrary function of the kinetic invariant. In modern language, $k$-essence sits inside the broader Horndeski (and generalized Horndeski) class as the sector with no explicit curvature couplings and with second-order field equations \cite{Horndeski1974,Chiba2000,ArmendarizPicon2000,ArmendarizPicon2001,Deffayet2011,Kobayashi2011}. In these models, scalar gradients control both the background evolution and the propagation of fluctuations. A key point is that perturbations do not, in general, follow the null cones of the gravitational metric $g_{\mu\nu}$: instead they propagate along characteristics determined by an effective (emergent) metric constructed from $g_{\mu\nu}$ and the scalar configuration \cite{Bekenstein1993,GarrigaMukhanov1999,Babichev2008,Das2023,Mukhanov2005}. This split between gravitational and characteristic geometry motivates studying focusing and congruence evolution directly in the emergent spacetime, with kinematical quantities defined using the effective metric and its associated connection \cite{Panda2024,Ganguly2025,Panda2025,Bhunia2025,Ganguly2026}.

A prominent subclass is provided by Dirac--Born--Infeld (DBI) $k$-essence models, where the nonlinear kinetic structure generates an emergent metric whose causal properties depend explicitly on the scalar gradient \cite{SilversteinTong2004,Alishahiha2004,Babichev2008}. The characteristic geometry is typically disformally related to $g_{\mu\nu}$ rather than conformally related \cite{Bekenstein1993}, so the expansion, shear, vorticity, acceleration, and curvature entering Raychaudhuri-type evolution equations must be formulated with respect to the effective metric. In this setting, Das \textit{et al.}\ identified regimes of conditional singular and nonsingular cosmological evolution from Raychaudhuri dynamics \cite{Das2023}, Panda \textit{et al.}\ constructed the corresponding homogeneous and inhomogeneous inflationary solutions \cite{Panda2024}, and Ganguly \textit{et al.}\ extended the analysis to nonaffine congruences with observational implications \cite{Ganguly2025}, collectively emphasizing the interplay between noncanonical dynamics, emergent geometry, and gravitational focusing.\\

Motivated by the central role of Raychaudhuri focusing in classical singularity arguments \cite{Raychaudhuri1955,HawkingEllis1973,Wald1984,Poisson2004,MisnerThorneWheeler1973}, and by existing attempts to incorporate quantum effects through scalar-based quantum-Raychaudhuri constructions \cite{Bohm1952,Das2014}, we study the corresponding problem for fermions in an emergent geometry. The objective is to determine how intrinsic spin and spin--curvature coupling, together with quantum-gradient corrections and a scalar-induced characteristic metric, modify congruence evolution and caustic formation in a way that is not captured by scalar Bohmian trajectories or by classical $k$-essence congruences \cite{Bekenstein1993,Babichev2008,Choudhury2024}.

To this end, we set up a coupled Dirac-DBI model in which a massive Dirac field propagates on the DBI emergent metric $\bar G_{\mu\nu}$ \cite{SilversteinTong2004,Alishahiha2004}, coexisting with the gravitational metric $g_{\mu\nu}$. The Dirac sector is formulated using the tetrad and spin connection of $\bar G_{\mu\nu}$ \cite{BirrellDavies1982,Wald1994,Pollock2010}, and we allow a scalar-dependent fermion mass via a Yukawa-type coupling.

Our procedure is: (i) derive the curved-spacetime Dirac equation on the characteristic geometry and develop its WKB expansion beyond leading eikonal order to track polarization transport and spin-dependent ray corrections \cite{Audretsch1981,Oancea2023,Kain2023,Wang2024}; (ii) construct the conserved Dirac current, use its timelike domain to define a normalized fermionic congruence, and obtain a generalized Raychaudhuri equation including acceleration, quantum-gradient terms, and spin-curvature coupling \cite{Mathisson1937,Papapetrou1951,Dixon1970,Poisson2004}; (iii) include backreaction by varying the Einstein-Hilbert $+$ DBI $+$ emergent-metric Dirac action and, in a semiclassical treatment, representing the fermionic source by $\langle\hat T_{\mu\nu}\rangle_{\rm ren}$ \cite{BirrellDavies1982,Wald1994}; and (iv) specialize to spatially flat FLRW spacetimes to extract concise focusing/defocusing criteria and identify regimes where spin and quantum terms can delay caustics or support nonsingular evolution \cite{Das2023,Panda2024,Ganguly2025}.

From a phenomenological standpoint, such an extension is well motivated in both cosmology and gravitational/astroparticle settings, where focusing controls the formation of horizons and singularities while matter is inherently quantum and often fermionic. DBI/$k$-essence effective metrics appear in early-universe model building (e.g., DBI inflation) \cite{SilversteinTong2004,Alishahiha2004,Mukhanov2005} and in nonsingular or bouncing scenarios where modified dynamics and effective energy conditions are central \cite{Ford1991,Cai2014,BrandenbergerPeter2017,NovelloPerezBergliaffa2015,Fewster2012,NovelloBergliaffa2008}. In high-density regimes relevant to collapse, compact objects, and the early universe, spin and fermion self-interactions (including torsion-induced four-fermion terms) can become important \cite{Mathisson1937,Papapetrou1951,Dixon1970,Choudhury2024}, making a spin- and backreaction-aware Raychaudhuri framework a natural tool for assessing when caustics can be delayed or avoided \cite{BirrellDavies1982,Wald1994}.\\

The paper is organized as follows. In Sec.~\ref{sec:framework} we introduce the coupled Einstein--DBI--Dirac framework and fix our conventions, including the DBI emergent metric, the tetrad/spin-connection construction, and the total action. In Sec.~\ref{sec:Dirac_dynamics} we derive the Dirac equation on the emergent geometry, construct the conserved fermionic current, and develop a semiclassical WKB expansion to obtain spin-dependent propagation. In Sec.~\ref{sec:generalized_raychaudhuri} we formulate the generalized Raychaudhuri equation for the Dirac-current congruence, identifying the quantum-gradient, scalar-gradient, and spin--curvature contributions to focusing. In Sec.~\ref{sec:fermionic_backreaction} we incorporate fermionic backreaction by varying the full action, present the coupled field equations (and their semiclassical formulation), and discuss covariant conservation and energy exchange. In Sec.~\ref{sec:cosmological_reduction} we specialize the system to homogeneous and isotropic FLRW backgrounds and obtain the reduced dynamical equations and limiting consistency checks. In Sec.~\ref{sec:gravitational_focusing} we apply the resulting focusing equation to singularity avoidance and bounce conditions, separating the gravitational and emergent-geometry contributions and highlighting the role of spin. In Sec.~\ref{sec:ren_backreaction} we outline the renormalized (adiabatic) treatment of fermionic backreaction in emergent FLRW and discuss closing the semiclassical system to construct nonsingular solutions. In Sec.~\ref{sec:perturbations_stability} we briefly address cosmological perturbations and stability across the bounce. Finally, Sec.~\ref{sec:discussion_conclusion} summarizes our results and discusses possible extensions.

\section{Theoretical framework and total action}
\label{sec:framework}

We work on a four-dimensional spacetime endowed with a gravitational metric $g_{\mu\nu}$ of signature $(-,+,+,+)$. The gravitational sector is coupled to a noncanonical scalar field $\phi$ described by a Dirac--Born--Infeld (DBI)-type $k$-essence Lagrangian, and to a massive Dirac spinor field $\psi$.

A key ingredient of our setup is that the fermion is minimally coupled not to the background metric $g_{\mu\nu}$, but to the emergent (effective) metric induced by the scalar-field kinetic structure. As a result, the fermionic dynamics depends on the scalar configuration through the effective metric, its associated tetrad, and the corresponding spin connection.

We use natural units $c=\hbar=1$ and $\kappa=8\pi G$. The scalar kinetic invariant is defined by
\begin{equation}
X=-\frac{1}{2}g^{\mu\nu}\nabla_\mu\phi\nabla_\nu\phi.
\label{1}
\end{equation}
For a homogeneous configuration $\phi=\phi(t)$ in a spatially flat FLRW spacetime with signature $(-,+,+,+)$, one has $X=\dot{\phi}^{\,2}/2$.

All barred geometrical quantities introduced below refer to the emergent spacetime.

\subsection{Gravitational and DBI scalar-field sectors}

The gravitational dynamics are governed by the Einstein-Hilbert action,
\begin{equation}
S_{\mathrm{EH}}=\frac{1}{2\kappa}\int d^4x\sqrt{-g}\,R,
\label{2}
\end{equation}
where $R$ is the Ricci scalar associated with $g_{\mu\nu}$.

The scalar-field sector is described by a general $k$-essence action,
\begin{equation}
S_{\phi}=\int d^4x\sqrt{-g}\,P(X,\phi),
\label{3}
\end{equation}
with $P(X,\phi)$ an arbitrary function of $X$ and $\phi$. Following the DBI-type construction of noncanonical scalar dynamics \cite{GarrigaMukhanov1999,Babichev2008,Das2023}, we take
\begin{equation}
P(X,\phi)=-V(\phi)\sqrt{1-2X}.
\label{4}
\end{equation}
Here $V(\phi)$ is the scalar potential. Differentiating Eq.~\eqref{4} with respect to $X$ yields $P_X=\frac{V(\phi)}{\sqrt{1-2X}}$,~
$P_{XX}=\frac{V(\phi)}{(1-2X)^{3/2}}.$ Differentiation with respect to $\phi$ gives $P_\phi=-V_{,\phi}\sqrt{1-2X},$ where $V_{,\phi}=\frac{\partial V}{\partial\phi}$.\\

The scalar energy-momentum tensor is obtained by varying $S_\phi$ with respect to $g^{\mu\nu}$,
\begin{equation}
T_{\mu\nu}^{(\phi)}=-\frac{2}{\sqrt{-g}}\frac{\delta S_\phi}{\delta g^{\mu\nu}}.
\label{5}
\end{equation}

It takes the standard $k$-essence form
\begin{equation}
T_{\mu\nu}^{(\phi)}=P_X\nabla_\mu\phi\nabla_\nu\phi+Pg_{\mu\nu}.
\label{6}
\end{equation}
and, using the DBI Lagrangian in Eq.~\eqref{4}, becomes
\begin{equation}
T_{\mu\nu}^{(\phi)}=\frac{V(\phi)}{\sqrt{1-2X}}\nabla_\mu\phi\nabla_\nu\phi- V(\phi)\sqrt{1-2X}\,g_{\mu\nu}.\label{7}
\end{equation}

\subsection{DBI $k$-essence emergent geometry}

The nonlinear kinetic structure of the $k$-essence
Lagrangian modifies the characteristic propagation
of scalar perturbations. Equivalently, the principal
part of the perturbation equation can be written in
terms of an effective (emergent) inverse metric
\cite{GarrigaMukhanov1999,Babichev2008}. In the
present convention, we define the normalized
emergent inverse metric by \cite{Panda2024, Das2023, Ganguly2025, Ganguly2026}
\begin{equation}
\bar G^{\mu\nu}
=
g^{\mu\nu}
+
\frac{P_{XX}}{P_X}
\nabla^\mu\phi\nabla^\nu\phi.
\label{8}
\end{equation}
For the DBI-type Lagrangian in Eq.~\eqref{4},
$P_X=\frac{V(\phi)}{\sqrt{1-2X}}$ and
$P_{XX}=\frac{V(\phi)}{(1-2X)^{3/2}}$, so that
\begin{equation}
\frac{P_{XX}}{P_X}=\frac{1}{1-2X}.
\label{9}
\end{equation}
Therefore, the emergent inverse metric becomes
\begin{equation}
\bar G^{\mu\nu}
=
g^{\mu\nu}
-
\frac{1}{1-2X}
\nabla^\mu\phi\nabla^\nu\phi.
\label{10}
\end{equation}
Using the Sherman--Morrison formula (rank-one update) \cite{ShermanMorrison1950},
the corresponding covariant emergent metric is
\begin{equation}
\bar G_{\mu\nu}
=
g_{\mu\nu}
+
\nabla_\mu\phi\nabla_\nu\phi.
\label{11}
\end{equation}
One checks directly that $\bar G_{\mu\alpha}\bar G^{\alpha\nu}=\delta_\mu^\nu$ upon using
$\nabla_\mu\phi\nabla^\mu\phi=-2X$ (cf.~Eq.~\eqref{1}).
The determinant of the emergent metric follows from
the matrix determinant lemma,
\begin{equation}
\sqrt{-\bar G}=\sqrt{-g}\,\sqrt{1-2X}.
\label{12}
\end{equation}
The scalar perturbations propagate with the (field) sound speed
\cite{GarrigaMukhanov1999,Babichev2008,DindaBanerjee2024,Panda2024,Das2023,Ganguly2025,Ganguly2026}
\begin{equation}
 c_{s\,(\phi)}^{2}=\frac{P_X}{P_X+2X P_{XX}}.
 \label{13}
\end{equation}
For the DBI choice in Eq.~\eqref{4}, one finds $c_{s\,(\phi)}^{2}=1-2X$.
Hence, the emergent geometry is Lorentzian (and the scalar perturbations are hyperbolic) provided
$c_{s\,(\phi)}^{2}>0$, i.e.
$1-2X>0$.
For a homogeneous field $\phi=\phi(t)$ in a spatially flat FLRW background, this reduces to
$1-\dot{\phi}^{\,2}>0$.

The effective geometry defined above is not, in
general, conformally equivalent to the background
geometry \cite{Bekenstein1993}. This distinction matters, in particular,
for massive fermionic fields, whose dynamics depends
on the full metric (not only its conformal class)
through the tetrad and spin connection.

\subsection{Tetrad formalism and spin connection in emergent spacetime}

To couple a Dirac field to the emergent curved geometry, it is convenient to work in a local Lorentz frame. We therefore introduce a tetrad (vierbein) $\bar e^a{}_{\mu}$ such that the emergent metric is \cite{Fock1929,BirrellDavies1982,Wald1994, Roy2026}
\begin{equation}
\bar G_{\mu\nu}
=
\bar e^a{}_\mu\bar e^b{}_\nu\eta_{ab},
\label{14}
\end{equation}
with the Minkowski metric $\eta_{ab}=\mathrm{diag}(-1,+1,+1,+1)$ (mostly-plus convention). The inverse tetrad $\bar e_a{}^{\mu}$ is defined by
$\bar e_a{}^\mu\bar e^a{}_\nu=\delta^\mu_{\nu}$ and $\bar e_a{}^\mu\bar e^b{}_\mu=\delta_a^{\,b}$.

Using the tetrad, we define the curved-spacetime Dirac matrices by
\begin{equation}
\bar\gamma^\mu
=
\bar e_a{}^\mu\gamma^a,
\label{15}
\end{equation}
where the flat-space gamma matrices satisfy the Clifford algebra $\{\gamma^a,\gamma^b\}=2\eta^{ab}\mathbf{1}.$ Using this relation together with $\bar G^{\mu\nu}=\bar e_a{}^\mu\bar e_b{}^\nu\eta^{ab}$, one obtains
\begin{equation}
\{\bar\gamma^\mu,\bar\gamma^\nu\}
=
2\bar G^{\mu\nu}\mathbf{1},
\label{16}
\end{equation}
as required \cite{Dirac1928,Fock1929,BirrellDavies1982,Wald1994}.

The spin connection compatible with the emergent metric is denoted by $\bar\omega_{\mu}{}^{ab}$ (antisymmetric in $a,b$). For a torsion-free Levi-Civita connection, $\bar\omega_{\mu}{}^{ab}$ is fixed by the tetrad postulate, \cite{Fock1929,BirrellDavies1982,Wald1994}
\begin{equation}
\partial_\mu\bar e^a{}_\nu
-
\bar\Gamma^\rho_{\mu\nu}\bar e^a{}_\rho
+
\bar\omega_\mu{}^a{}_b\bar e^b{}_\nu
=
0,
\label{17}
\end{equation}
where $\bar\Gamma^\rho_{\mu\nu}$ is the Levi-Civita connection built from $\bar G_{\mu\nu}$ \cite{Roy2026},
\begin{equation}
\bar\Gamma^\rho_{\mu\nu}
=
\frac{1}{2}\bar G^{\rho\sigma}
\left(
\partial_\mu\bar G_{\sigma\nu}
+
\partial_\nu\bar G_{\sigma\mu}
-
\partial_\sigma\bar G_{\mu\nu}
\right).
\label{18}
\end{equation}

The spinor covariant derivatives are \cite{Fock1929,BirrellDavies1982,Wald1994}
\begin{equation}
\bar\nabla_\mu\psi
=
\partial_\mu\psi
+
\bar\Omega_\mu\psi,
\label{19}
\end{equation}
and
\begin{equation}
\bar\nabla_\mu\bar\psi
=
\partial_\mu\bar\psi
-
\bar\psi\bar\Omega_\mu,
\label{20}
\end{equation}
with
\begin{equation}
\bar\Omega_\mu
=
\frac{1}{4}\,\bar\omega_{\mu ab}\gamma^{ab},
\qquad
\gamma^{ab}
=
\frac{1}{2}[\gamma^a,\gamma^b].
\label{21}
\end{equation}
In this construction, the Dirac field couples to the emergent geometry only through the spin connection term
$\bar\Omega_\mu=\tfrac14\,\bar\omega_{\mu ab}\gamma^{ab}$ appearing in the covariant derivative.
Since $\bar\omega_{\mu ab}$ is obtained from the tetrad $\bar e^a{}_\mu$, and the tetrad is fixed (up to local Lorentz transformations) by the emergent metric $\bar G_{\mu\nu}$, the full gravitational input in the fermion sector is completely specified once $\bar G_{\mu\nu}$ is determined by the underlying DBI scalar-field background.

\subsection{Dirac action and scalar-dependent
fermionic interaction}

We now introduce a massive Dirac spinor field $\psi$ propagating on the emergent spacetime with metric $\bar G_{\mu\nu}$. To model a direct interaction between the fermions and the DBI scalar background, we allow the fermion mass to depend on the scalar field through a Yukawa-type term \cite{Dirac1928,BirrellDavies1982,Wald1994}:
\begin{equation}
m_{\mathrm{eff}}(\phi)
=
m_0+g_D\phi,
\label{22}
\end{equation}
where $m_0$ is the bare mass and $g_D$ is the coupling constant (its mass dimension depends on the chosen normalization for $\phi$).

The generally covariant Dirac action on the emergent geometry is then taken to be \cite{Dirac1928,BirrellDavies1982,Wald1994}
\ben
S_D
=
\int d^4x\,\sqrt{-\bar G}
\bigg[
\frac{i}{2}
\bar\psi\,\bar\gamma^\mu
\overleftrightarrow{\bar\nabla}_\mu\psi
-
 m_{\mathrm{eff}}(\phi)\,\bar\psi\psi
\bigg],
\label{23}
\een
where $\bar\nabla_\mu$ is the spinor covariant derivative defined in Eqs.~(\ref{19})--(\ref{21}). We use the bidirectional derivative
\ben
\bar\psi\,\bar\gamma^\mu
\overleftrightarrow{\bar\nabla}_\mu\psi
={}&
\bar\psi\,\bar\gamma^\mu\,\bar\nabla_\mu\psi
-
(\bar\nabla_\mu\bar\psi)
\,\bar\gamma^\mu\psi,
\label{24}
\een
so that the kinetic term is manifestly real (Hermitian) after integrating by parts in curved spacetime.

The two contributions in Eq.~(\ref{23}) have a transparent interpretation: the first term gives the propagation of the spinor on the emergent geometry, while the second term encodes both the usual mass term and a direct scalar--fermion interaction. Indeed, inserting Eq.~(\ref{22}) into Eq.~(\ref{23}) isolates the interaction piece
\begin{equation}
S_{\mathrm{int}}
=
-g_D\int d^4x\,\sqrt{-\bar G}\;\phi\,\bar\psi\psi.
\label{25}
\end{equation}
Finally, because the emergent metric $\bar G_{\mu\nu}$ (and hence $\sqrt{-\bar G}$, $\bar\gamma^\mu$, and $\bar\nabla_\mu$) is itself determined by the DBI scalar configuration, the fermions also couple to $\phi$ indirectly through the geometry, in addition to the explicit Yukawa-type term above.

\subsection{Total action}

Combining the Einstein-Hilbert term, the DBI $k$-essence scalar sector, and the Dirac sector, the total action of the model can be written compactly as \cite{Wald1984,ArmendarizPicon2000,ArmendarizPicon2001,SilversteinTong2004,Alishahiha2004,BirrellDavies1982,Wald1994}
\begin{equation}
S_{\mathrm{total}}
=
S_{\mathrm{EH}}
+
S_\phi
+
S_D.
\label{26}
\end{equation}
In explicit form, this becomes
\ben
S_{\mathrm{total}}=
\int d^4x\,\sqrt{-g}
\bigg[
\frac{R}{2\kappa}-
V(\phi)\sqrt{1-2X}
\bigg]&&\n+
\int d^4x\,\sqrt{-\bar G}
\bigg[
\frac{i}{2}
\bar\psi\,\bar\gamma^\mu
\overleftrightarrow{\bar\nabla}_\mu\psi-(m_0+g_D\phi)\bar\psi\psi
\bigg],
\label{27}
\een
where $X\equiv -\tfrac12\,g^{\mu\nu}\nabla_\mu\phi\nabla_\nu\phi$ and the fermionic quantities $\bar\gamma^\mu$ and $\bar\nabla_\mu$ are constructed from the emergent metric.

The key ingredient linking the scalar and fermion sectors is the emergent geometry. In our DBI setup the covariant emergent metric is in Eq. \eqref{11}, so that the Dirac field propagates on $\bar G_{\mu\nu}$ rather than directly on the gravitational metric $g_{\mu\nu}$ \cite{GarrigaMukhanov1999,Babichev2008,Bekenstein1993}.

Equation~(\ref{27}) provides the starting point for deriving the coupled field equations. The fermionic contribution to the gravitational equations requires some care: when varying with respect to $g_{\mu\nu}$, the Dirac sector depends on $g_{\mu\nu}$ not only through its explicit appearance in the Einstein-Hilbert and scalar parts, but also implicitly through $\bar G_{\mu\nu}(g,\phi)$, its determinant $\sqrt{-\bar G}$, and the induced tetrad/spin connection entering $\bar\nabla_\mu$. As a result, the source term obtained from $\delta S_D/\delta g_{\mu\nu}$ is not, in general, identical to the standard Dirac stress tensor defined by varying with respect to $\bar G_{\mu\nu}$ alone.

In the next sections, we obtain the equations of motion by varying $S_{\mathrm{total}}$ with respect to the independent variables $g_{\mu\nu}$, $\phi$, $\psi$, and $\bar\psi$. This framework allows us to track both the direct Yukawa-type coupling $g_D\phi\bar\psi\psi$ and the indirect (geometric) coupling mediated by the DBI-induced emergent metric, which is essential for analyzing fermionic backreaction and spin-dependent corrections to gravitational focusing.

\section{Dirac equation and fermionic dynamics in DBI emergent spacetime}
\label{sec:Dirac_dynamics}

Having established the DBI $k$-essence emergent geometry and
the total action in the preceding section, we now investigate
the dynamics of the fermionic field in this effective
spacetime. Our primary objective is to derive the curved
spacetime Dirac equation, construct the associated
conserved fermionic current, and examine the semiclassical
propagation of localized Dirac wave packets. Particular
attention is devoted to the spinorial transport equations
and the corrections arising beyond the leading-order
geometrical-optics approximation.

The Dirac equation in curved spacetime is formulated
through the tetrad and spin connection associated with
the underlying metric \cite{Dirac1928,Fock1929}. In the
present construction, however, the fermionic field
experiences the emergent metric $\bar G_{\mu\nu}$,
whose geometrical structure is determined by the
DBI scalar field. Consequently, the corresponding
spin connection and covariant derivative inherit
an implicit dependence on the scalar-field
configuration. This feature provides the geometrical
basis for investigating the interaction between
fermionic spin, quantum propagation, and DBI
$k$-essence dynamics.

We adopt the standard Clifford algebra $\{\gamma^a,\gamma^b\}=2\eta^{ab}\mathbf{1}$. With the curved gamma matrices defined from the emergent tetrad by Eq.~(\ref{15}), it follows that they satisfy the curved-space Clifford algebra in Eq.~(\ref{16}) \cite{Dirac1928,Fock1929,BirrellDavies1982,Wald1994}. We restore $\hbar$ explicitly when performing the semiclassical expansion.

\subsection{Dirac equation in DBI emergent spacetime}

The fermionic dynamics follow from the covariant Dirac action introduced in Eq.~(\ref{23}), with scalar-dependent mass $m_{\mathrm{eff}}(\phi)$ given in Eq.~(\ref{22}) and covariant derivative defined in Eqs.~(\ref{19})--(\ref{21}). Restoring $\hbar$ in the kinetic term, we may write
\begin{equation}
S_D
=
\int d^4x\,\sqrt{-\bar G}
\left[
\frac{i\hbar}{2}
\bar\psi\,\bar\gamma^\mu
\overleftrightarrow{\bar\nabla}_\mu\psi
-
 m_{\mathrm{eff}}(\phi)\,\bar\psi\psi
\right].
\label{28}
\end{equation}

Varying Eq.~(\ref{28}) with respect to the independent field $\bar\psi$ gives
\ben
\delta_{\bar\psi}S_D
=
\int d^4x\,\sqrt{-\bar G}
& \bigg[
\frac{i\hbar}{2}
\delta\bar\psi\,\bar\gamma^\mu\bar\nabla_\mu\psi
-\frac{i\hbar}{2}
(\bar\nabla_\mu\delta\bar\psi)\,\bar\gamma^\mu\psi
&\n-m_{\mathrm{eff}}\,\delta\bar\psi\,\psi
\bigg].
\label{29}
\een
Integrating the second term by parts and discarding the boundary contribution, one uses the metric/tetrad compatibility of the emergent connection,
$\bar\nabla_\mu\bar\gamma^\nu=0$,
which follows from the tetrad postulate (Eq.~(\ref{17})) and ensures that derivatives do not act on $\bar\gamma^\mu$. One then finds
\begin{equation}
\delta_{\bar\psi}S_D
=
\int d^4x\,\sqrt{-\bar G}\;\delta\bar\psi
\left[
i\hbar\bar\gamma^\mu\bar\nabla_\mu
-m_{\mathrm{eff}}(\phi)
\right]\psi.
\label{30}
\end{equation}
Since $\delta\bar\psi$ is arbitrary, the Dirac equation on the DBI-induced emergent spacetime reads
\begin{equation}
\left[
i\hbar\bar\gamma^\mu\bar\nabla_\mu
-m_{\mathrm{eff}}(\phi)
\right]\psi=0.
\label{31}
\end{equation}
Similarly, variation with respect to $\psi$ yields the adjoint equation
\begin{equation}
i\hbar(\bar\nabla_\mu\bar\psi)\,\bar\gamma^\mu
+
m_{\mathrm{eff}}(\phi)\bar\psi=0.
\label{32}
\end{equation}
Equations~(\ref{31}) and (\ref{32}) are the Dirac equation and its adjoint for a massive spin-$\tfrac12$ field propagating on the DBI-induced emergent geometry $\bar G_{\mu\nu}$. They show that the scalar field $\phi$ affects the fermion dynamics (i) explicitly through the Yukawa-type effective mass $m_{\mathrm{eff}}(\phi)$ and (ii) implicitly through the emergent spin connection entering $\bar\nabla_\mu$, thereby controlling both local inertial properties and covariant transport of the spinor. Together, Eqs.~(\ref{31})-(\ref{32}) provide the starting point for deriving the conserved current and analyzing semiclassical spin transport in emergent spacetime.

\subsection{Conserved fermionic current}

A central consequence of the Dirac equations~(\ref{31})--(\ref{32}) is the existence of a covariantly conserved $U(1)$ vector current in the emergent geometry \cite{Dirac1928,BirrellDavies1982,Wald1994}. We define
\begin{equation}
J^\mu
=
\bar\psi\,\bar\gamma^\mu\psi.
\label{33}
\end{equation}
Taking the emergent covariant divergence and using the compatibility condition $\bar\nabla_\mu\bar\gamma^\nu=0$  and ultimately following from the tetrad postulate~(\ref{17})), one finds
\begin{equation}
\bar\nabla_\mu J^\mu
=
(\bar\nabla_\mu\bar\psi)\,\bar\gamma^\mu\psi
+
\bar\psi\,\bar\gamma^\mu\bar\nabla_\mu\psi.
\label{34}
\end{equation}
Now Eqs.~(\ref{31})--(\ref{32}) imply
$(\bar\nabla_\mu\bar\psi)\bar\gamma^\mu=(i/\hbar)\,m_{\mathrm{eff}}\bar\psi$ and
$\bar\gamma^\mu\bar\nabla_\mu\psi=-(i/\hbar)\,m_{\mathrm{eff}}\psi$, so that the two terms in Eq.~(\ref{34}) cancel identically, and
\begin{equation}
\bar\nabla_\mu J^\mu=0.
\label{35}
\end{equation}
This conservation law continues to hold even when $m_{\mathrm{eff}}=m_{\mathrm{eff}}(\phi)$ varies in spacetime, because it follows from the global phase symmetry $\psi\to e^{i\alpha}\psi$ of the fermionic action rather than from mass constancy \cite{BirrellDavies1982,Wald1994}.

Whenever $J^\mu$ is nonvanishing and timelike, it is natural to interpret it as defining a fermionic flow on the emergent spacetime. We introduce the associated density
\begin{equation}
\mathcal N
=
\sqrt{-\bar G_{\mu\nu}J^\mu J^\nu},
\label{36}
\end{equation}
and the normalized four-velocity
\begin{equation}
u^\mu
=
\frac{J^\mu}{\mathcal N},
\label{37}
\end{equation}
which satisfies
\begin{equation}
\bar G_{\mu\nu}u^\mu u^\nu=-1.
\label{38}
\end{equation}
Equation~(\ref{35}) is equivalently
\begin{equation}
\bar\nabla_\mu(\mathcal N u^\mu)=0.
\label{39}
\end{equation}
Defining the derivative along the flow and the expansion scalar by
\begin{equation}
\dot{\mathcal N}=u^\mu\bar\nabla_\mu\mathcal N,
\qquad
\theta=\bar\nabla_\mu u^\mu,
\label{40}
\end{equation}
we obtain the compact continuity equation
\begin{equation}
\dot{\mathcal N}+\mathcal N\theta=0.
\label{41}
\end{equation}
Physically, Eq.~(\ref{41}) is a covariant continuity equation for the fermionic flow: the derivative $\dot{\mathcal N}=u^\mu\bar\nabla_\mu\mathcal N$ measures how the comoving fermion density changes along the integral curves of $u^\mu$, while the expansion scalar $\theta=\bar\nabla_\mu u^\mu$ quantifies the local fractional rate at which neighboring flow lines in the congruence diverge ($\theta>0$) or converge ($\theta<0$). Thus, an expanding congruence dilutes the fermionic density, whereas a contracting congruence amplifies it, in precise analogy with particle-number conservation in relativistic fluid dynamics. This kinematic identity will enter directly in the Raychaudhuri analysis for the congruence defined by $u^\mu$, where $\theta$ obeys an evolution equation controlled by curvature and (in our case) fermionic/spin-induced source terms \cite{Raychaudhuri1955,Wald1984,MisnerThorneWheeler1973,Choudhury2024}.

\subsection{Fermionic bilinears and spin polarization}

Besides the conserved vector current $J^\mu$ defined in Eq.~(\ref{33}), a Dirac field admits a complete set of Lorentz-covariant bilinears that encode its local ``internal'' degrees of freedom (phase, chirality, and spin polarization) \cite{BjorkenDrell1964,ItzyksonZuber1980,PeskinSchroeder1995,Lounesto2001}. In the emergent spacetime, we work with the curved Dirac matrices $\bar\gamma^\mu$ introduced in Eq.~(\ref{15}), and the standard Dirac adjoint $\bar\psi\equiv\psi^{\dagger}\gamma^0$.

We define the scalar, pseudoscalar, axial-vector, and antisymmetric tensor bilinears by
\begin{equation}
\mathcal S\equiv\bar\psi\psi,
\label{42}
\end{equation}
\begin{equation}
\mathcal P\equiv i\bar\psi\gamma^5\psi,
\label{43}
\end{equation}
\begin{equation}
A^\mu\equiv\bar\psi\,\bar\gamma^\mu\gamma^5\psi,
\label{44}
\end{equation}
and
\begin{equation}
S^{\mu\nu}\equiv\frac{\hbar}{2}\,\bar\psi\,\sigma^{\mu\nu}\psi,
\label{45}
\end{equation}
where
\begin{equation}
\sigma^{\mu\nu}\equiv\frac{i}{2}\,[\bar\gamma^\mu,\bar\gamma^\nu].
\label{46}
\end{equation}
Here $\gamma^{5}$ denotes the chirality matrix defined in the local Lorentz frame,
\begin{equation}
\gamma^5\equiv i\gamma^0\gamma^1\gamma^2\gamma^3=\frac{i}{4!}\,\epsilon_{abcd}\,\gamma^a\gamma^b\gamma^c\gamma^d,
\label{47}
\end{equation}
with $\epsilon_{0123}=+1$ and the mostly-plus convention fixed by Eq.~(\ref{16}). We emphasize that $\gamma^{5}$ is defined using the flat gamma matrices $\gamma^{a}$, not the curved matrices $\bar\gamma^{\mu}$ of Eq.~(\ref{15}). The reason is that chirality is an intrinsic tangent-space notion: while $\bar\gamma^{\mu}=\bar e_{a}{}^{\mu}\gamma^{a}$ depends on the choice of tetrad, the product $i\gamma^{0}\gamma^{1}\gamma^{2}\gamma^{3}$ is the invariant pseudoscalar of the tangent-space Clifford algebra and therefore fixes the chirality projectors uniquely once the signature and orientation conventions are chosen.\\

Each bilinear has a standard physical interpretation. The scalar $\mathcal S$ is the local Lorentz scalar that appears in the mass/Yukawa term $m_{\mathrm{eff}}\bar\psi\psi$ in the action (Eq.~(\ref{23})); in a semiclassical regime it is therefore natural to view $\mathcal S$ as a measure of the local ``rest-density'' carried by the spinor. The pseudoscalar $\mathcal P$ is odd under parity and probes the relative phase between left- and right-handed components; it vanishes for parity eigenstates but becomes relevant when chiral structure matters (e.g., in the presence of parity-violating interactions) \cite{ItzyksonZuber1980,PeskinSchroeder1995}.

The axial current $A^\mu$ and the antisymmetric tensor $S^{\mu\nu}$ encode spin information. For a timelike current $J^\mu$ we introduced the normalized flow $u^\mu=J^\mu/\mathcal N$ in Eq.~(\ref{37}). In that case, $A^\mu$ can be used to define a polarization (spin) four-vector orthogonal to the flow,
\begin{equation}
\mathcal S_{\mathrm{pol}}^\mu\equiv\frac{\hbar}{2\mathcal N}\,A^\mu,\qquad \bar G_{\mu\nu}\,\mathcal S_{\mathrm{pol}}^\mu u^\nu=0,
\label{48}
\end{equation}
so that in the local rest frame of the wave packet the spatial components of $A^\mu$ reduce to the usual spin density \cite{BjorkenDrell1964,BirrellDavies1982,Wald1994}.

The tensor $S^{\mu\nu}$ is the relativistic spin-density (or polarization) tensor. Its purely spatial components correspond to intrinsic angular momentum density, while the mixed components are related to the local boost generators; together they provide the natural object that couples to rotations/boosts in the local Lorentz frame and, semiclassically, to curvature through spin-connection effects \cite{Audretsch1981,Oancea2023}.

For the wave-packet (semiclassical) description, we will denote the integrated spin of a localized packet by $\mathscr S^{\mu\nu}$ to avoid confusion with the pointwise bilinear $S^{\mu\nu}$. The former is the spin entering the pole-dipole (Mathisson-Papapetrou-Dixon) description of spinning bodies in curved spacetime \cite{Mathisson1937,Papapetrou1951,Dixon1970}. This distinction matters because a localized packet involves a nontrivial spatial profile and phase structure, so that its total angular momentum is not captured by the local value of Eq.~(\ref{45}) alone.

In the following semiclassical expansion, $\mathscr S^{\mu\nu}$ will be the key quantity governing spin transport and the spin-curvature force term responsible for deviations from geodesic motion \cite{Audretsch1981,Oancea2023,Wang2024}.

\subsection{Semiclassical WKB expansion of the Dirac field}

To study semiclassical (short-wavelength) propagation of the Dirac field on the emergent DBI geometry, we use a Wentzel-Kramers-Brillouin (WKB) expansion. The idea is to separate a rapidly varying phase from slowly varying spinor amplitudes, producing an $\hbar$-ordered hierarchy: at leading order one recovers geometrical optics (Hamilton-Jacobi/mass shell), while the next orders encode spin transport and spin-curvature corrections \cite{Audretsch1981,BirrellDavies1982,Wald1994,Oancea2023,Hammad2024}.

We take the standard WKB ansatz
\begin{equation}
\psi(x)=e^{iS(x)/\hbar}\sum_{n=0}^{\infty}\hbar^{n}a_n(x),
\label{49}
\end{equation}
where $S(x)$ is a real eikonal and the $a_n(x)$ are slowly varying spinors. It is convenient to define the wave covector (semiclassical momentum)
\begin{equation}
 p_\mu\equiv-\bar\nabla_\mu S=-\partial_\mu S,
 \label{50}
\end{equation}
so that positive-frequency modes in the local rest frame correspond to $p_\mu u^\mu<0$ for the mostly-plus signature fixed in Eq.~(\ref{16}).

Substituting Eq.~(\ref{49}) into the Dirac equation~(\ref{31}) gives, after factoring out $e^{iS/\hbar}$,
\ben
0=\big(\bar\gamma^\mu p_\mu-m_{\mathrm{eff}}\big)\sum_{n=0}^{\infty}\hbar^{n}a_n
+i\hbar\,\bar\gamma^\mu\sum_{n=0}^{\infty}\hbar^{n}\bar\nabla_\mu a_n.
\label{51}
\een
Collecting powers of $\hbar$ yields a hierarchy of transport-type equations for $a_n$.

\subsubsection{Leading-order WKB equation (geometrical optics)}

At order $\hbar^0$, Eq.~(\ref{51}) reduces to
\begin{equation}
\big(\bar\gamma^\mu p_\mu-m_{\mathrm{eff}}\big)a_0=0.
\label{52}
\end{equation}
This algebraic condition projects $a_0$ onto the local positive/negative energy subspaces associated with the covector $p_\mu$.

To extract the dispersion relation, we left-multiply Eq.~(\ref{52}) by $(\bar\gamma^\nu p_\nu+m_{\mathrm{eff}})$. Using the Clifford algebra $\{\bar\gamma^\mu,\bar\gamma^\nu\}=2\bar G^{\mu\nu}\mathbf 1$ (Eq.~(\ref{16})) and the symmetry of $p_\mu p_\nu$, the commutator term drops out and one finds
\begin{equation}
\big(\bar G^{\mu\nu}p_\mu p_\nu+m_{\mathrm{eff}}^2\big)a_0=0.
\label{53}
\end{equation}
Therefore, a nontrivial leading-order amplitude requires the Hamilton-Jacobi (mass-shell) condition
\begin{equation}
\bar G^{\mu\nu}p_\mu p_\nu+m_{\mathrm{eff}}^2(\phi)=0.
\label{54}
\end{equation}
Equivalently, $p_\mu p^\mu=-m_{\mathrm{eff}}^2$, showing that the rays associated with the Dirac wave packet are timelike with respect to the emergent metric $\bar G_{\mu\nu}$.

Physically, Eq.~(\ref{54}) says that, at leading WKB order, the spinor propagates like a massive point particle in the emergent geometry; spin only enters at subleading orders through transport equations for $a_0,a_1,\dots$ (spin precession and spin--curvature forces) \cite{Audretsch1981,Oancea2023}.

Finally, the mass appearing here is the scalar-dependent effective mass $m_{\mathrm{eff}}(\phi)$ generated by the Yukawa-type interaction in Eq.~(\ref{22}). The bare parameter $m_0$ is constant, while $m_{\mathrm{eff}}$ is the quantity that controls the local semiclassical dispersion relation and therefore the ray structure of the fermionic field.

\subsubsection{Hamiltonian formulation and leading-order trajectories}

The mass-shell (Hamilton--Jacobi) relation~(\ref{54}) admits the standard Hamiltonian formulation for a relativistic particle on $(\bar G_{\mu\nu},\bar\nabla)$ with position-dependent mass $m_{\mathrm{eff}}(\phi)$ \cite{Wald1984,BirrellDavies1982}. A convenient choice is
\begin{equation}
\mathcal H(x,p)\equiv\frac12\Big(\bar G^{\mu\nu}p_\mu p_\nu+m_{\mathrm{eff}}^2(\phi)\Big)=0,
\label{55}
\end{equation}
whose vanishing simply enforces the on-shell constraint.

The Hamilton equations then read (for an affine parameter $\lambda$)
\begin{align*}
\frac{dx^\mu}{d\lambda}&=\frac{\partial\mathcal H}{\partial p_\mu}=\bar G^{\mu\nu}p_\nu\equiv p^\mu,\\
\frac{dp_\mu}{d\lambda}&=-\frac{\partial\mathcal H}{\partial x^\mu}=-\frac12\,\partial_\mu\bar G^{\alpha\beta}\,p_\alpha p_\beta- m_{\mathrm{eff}}\,\partial_\mu m_{\mathrm{eff}}.
\end{align*}
The first equation shows that $p^\mu$ is tangent to the leading-order rays, i.e. to the centroid worldline of a localized WKB wave packet.

For a massive packet, it is natural to define the normalized ray four-velocity by $v^\mu\equiv p^\mu/m_{\mathrm{eff}}$, so that $v^\mu v_\mu=-1$ follows directly from Eq.~(\ref{54}). Here $v^\mu$ is the centroid velocity extracted from the eikonal; it should not be assumed to coincide beyond leading order with the Dirac-current velocity $u^\mu\equiv J^\mu/\mathcal N$ defined later in Eq.~(\ref{37}). Combining the Hamilton equations with metric compatibility, one can rewrite the momentum evolution in covariant form as
\begin{equation}
 p^\nu\bar\nabla_\nu p_\mu=-m_{\mathrm{eff}}\,\bar\nabla_\mu m_{\mathrm{eff}}= -\bar\nabla_\mu\!\left(\tfrac12 m_{\mathrm{eff}}^2\right).
 \label{56}
\end{equation}
This is the usual geodesic equation when the mass is constant; here it acquires a force term sourced by gradients of the scalar-dependent effective mass.

Writing $p^\mu=m_{\mathrm{eff}}v^\mu$ and introducing the four-acceleration $a^\mu\equiv v^\nu\bar\nabla_\nu v^\mu$ (with $\dot m_{\mathrm{eff}}\equiv v^\nu\bar\nabla_\nu m_{\mathrm{eff}}$), the part of the acceleration orthogonal to $v^\mu$ is most transparently expressed using the projector $\bar h_{\mu\nu}\equiv \bar G_{\mu\nu}+v_\mu v_\nu$:
\begin{equation}
 a^\mu_{\mathrm{mass}}=-\bar h^{\mu\nu}\,\bar\nabla_\nu\ln m_{\mathrm{eff}}.
\label{57}
\end{equation}
Equation~(\ref{57}) makes the physics clear: spatial variations of $m_{\mathrm{eff}}(\phi)$ deflect the leading-order semiclassical trajectory away from emergent-metric geodesics. In the limit $\bar\nabla_\mu m_{\mathrm{eff}}=0$, the force term vanishes and the rays reduce to timelike geodesics of $(\bar G_{\mu\nu},\bar\nabla)$ \cite{Wald1984,Audretsch1981}.

\subsubsection{First-order WKB transport equation}

At the next order, $O(\hbar)$, the WKB hierarchy follows by collecting the $\hbar^1$ terms in Eq.~(\ref{51}). Using the same leading operator as in Eq.~(\ref{52}), one finds
\begin{equation}
\big(\bar\gamma^\mu p_\mu-m_{\mathrm{eff}}\big)a_1=-i\,\bar\gamma^\mu\bar\nabla_\mu a_0.
\label{58}
\end{equation}
This equation determines the first correction $a_1$ in terms of the covariant variation of the leading amplitude $a_0$. Physically, it is the first place where the background geometry affects the spinor beyond the purely algebraic mass-shell condition: $\bar\nabla_\mu a_0$ contains the emergent spin connection and therefore encodes spin precession/transport along the ray congruence \cite{Audretsch1981,BirrellDavies1982,Wald1994,Oancea2023}.

A solvability (transport) condition is obtained by projecting Eq.~(\ref{58}) onto the left kernel of the leading operator. Writing the Dirac adjoint as $\bar a_0\equiv a_0^\dagger\gamma^0$, the leading equation implies $\bar a_0\,(\bar\gamma^\mu p_\mu-m_{\mathrm{eff}})=0$, and hence
\begin{equation}
\bar a_0\,\bar\gamma^\mu\bar\nabla_\mu a_0=0.
\label{59}
\end{equation}
Equation~(\ref{59}) is the projected first-order transport law for the leading polarization amplitude \cite{Audretsch1981,BirrellDavies1982,Wald1994,Oancea2023}. In the next subsection, we make this structure explicit by decomposing $a_0$ into a scalar amplitude and a normalized polarization spinor; this separates intensity transport from the genuinely spin-dependent (Berry-connection) effects \cite{Oancea2023}.

Finally, note that the covariant derivative acting on spinors is $\bar\nabla_\mu a_0=\partial_\mu a_0+\bar\Omega_\mu a_0$ with $\bar\Omega_\mu$ the emergent spin connection defined earlier in Eqs.~(\ref{19})--(\ref{21}).

\subsection{Spin-dependent semiclassical dynamics}

At leading WKB order, the fermionic phase $S$ is governed by the Hamilton--Jacobi relation~(\ref{54}), so the centroid of a localized wave packet follows the spin-independent ray congruence determined by $p_\mu=-\partial_\mu S$. Spin enters at the next order in $\hbar$, when the transport equation~(\ref{58}) is projected onto the local positive-energy subspace of the leading Dirac operator. This projection endows the two-dimensional polarization space with a nontrivial geometry, encoded in a Berry connection and its curvature \cite{Oancea2023,Audretsch1981}.

To separate intensity transport from polarization dynamics, we decompose the leading amplitude as
\begin{equation*}
 a_0(x)=\mathcal A(x)\,\zeta(x),\qquad \zeta^\dagger\zeta=1,
\end{equation*}
where $\mathcal A$ is a complex scalar amplitude and $\zeta$ is a normalized spinor valued in the local positive-energy subspace selected by Eq.~(\ref{52}). Denoting by $\Pi_+(x,p)$ the corresponding projector, we define the projected covariant derivative
\begin{equation*}
 \mathcal D_\mu\zeta\equiv \Pi_+\,\bar\nabla_\mu\zeta,
\end{equation*}
which includes the emergent spin connection through $\bar\nabla_\mu$ (cf.~Eqs.~(\ref{19})--(\ref{21})). The associated Berry connection on spacetime is
\begin{equation*}
 \mathcal B_\mu\equiv -i\,\zeta^\dagger\mathcal D_\mu\zeta,
\end{equation*}
and its curvature (field strength)
\begin{equation*}
 \mathcal F_{\mu\nu}\equiv 2\,\partial_{[\mu}\mathcal B_{\nu]}=2\,\bar\nabla_{[\mu}\mathcal B_{\nu]}.
\end{equation*}
These objects quantify the geometric phase accumulated by the spin polarization as the packet moves through the emergent geometry, and they are the natural ingredients controlling spin-dependent corrections to the ray dynamics.

For sufficiently localized packets, the same physics can be organized in a pole--dipole (multipole) expansion, leading to effective equations of Mathisson--Papapetrou--Dixon type \cite{Mathisson1937,Papapetrou1951,Dixon1970,Oancea2023}. Let $\mathscr S^{\mu\nu}$ be the integrated spin tensor of the packet and let $v^\mu$ be the centroid four-velocity introduced above (so that $\bar h_{\mu\nu}=\bar G_{\mu\nu}+v_\mu v_\nu$). To leading order in spin--curvature coupling one expects
\begin{equation}
 \frac{D p^\mu}{d\tau}
 =-
 \frac12\,\bar R^\mu{}_{\nu\alpha\beta}\,v^\nu\mathscr S^{\alpha\beta}
 -\bar h^{\mu\nu}\,\bar\nabla_\nu m_{\mathrm{eff}}
 +\cdots,
 \label{60}
\end{equation}
where $D/d\tau\equiv v^\nu\bar\nabla_\nu$, and $\bar R^\mu{}_{\nu\alpha\beta}$ is the Riemann tensor of the emergent metric $\bar G_{\mu\nu}$ (with connection $\bar\nabla$). The second term is precisely the scalar-gradient force already present in the spin-independent dynamics (cf.~Eq.~(\ref{57})). The spin tensor evolves according to
\begin{equation}
 \frac{D\mathscr S^{\mu\nu}}{d\tau}=2p^{[\mu}v^{\nu]}+\cdots.
 \label{61}
\end{equation}
To close the pole-dipole system one must supplement Eqs.~(\ref{60})--(\ref{61}) with a spin supplementary condition (SSC) that fixes the centroid. We adopt the Tulczyjew-Dixon choice \cite{Dixon1970,Oancea2023},
\begin{equation}
 p_\mu\mathscr S^{\mu\nu}=0,
 \label{62}
\end{equation}
which selects the covariant center of mass in the momentum rest frame (so that $\mathscr S^{\mu\nu}$ is purely spatial with respect to $p^\mu$).

Equations~(\ref{60})--(\ref{61}) then govern the motion of the wave-packet centroid at pole--dipole order. They should not be identified a priori with the exact evolution of the normalized Dirac-current congruence defined in Eq.~(\ref{37}); relating these notions of ``trajectory'' is an essential input for the spin-dependent Raychaudhuri analysis.

\subsection{DBI dependence of the fermionic spin connection}

The key feature of the DBI construction is that the spin connection entering the Dirac operator is built from the emergent metric $\bar G_{\mu\nu}$, not directly from the gravitational metric $g_{\mu\nu}$. Using the definition of $\bar G_{\mu\nu}$ in Eq.~(\ref{11}), the corresponding Levi-Civita connection $\bar\Gamma^\rho{}_{\mu\nu}$ can be expressed as a deformation of the background connection $\Gamma^\rho{}_{\mu\nu}$ \cite{Wienberg,Wienberg2008,Roy2026,Das2023,Babichev2008}.
\begin{equation}
\bar\Gamma^\rho_{\mu\nu}
=
\Gamma^\rho_{\mu\nu}
+
C^\rho{}_{\mu\nu},
\label{63}
\end{equation}
with the difference tensor
\begin{equation}
C^\rho{}_{\mu\nu}
=
\frac12\bar G^{\rho\sigma}
\left(
\nabla_\mu\bar G_{\sigma\nu}
+
\nabla_\nu\bar G_{\sigma\mu}
-
\nabla_\sigma\bar G_{\mu\nu}
\right)
\label{64}
\end{equation}
(where $\nabla$ is the Levi-Civita derivative of $g_{\mu\nu}$). Because $\bar G_{\mu\nu}$ depends on $\nabla_\mu\phi$, its derivative $\nabla_\lambda\bar G_{\mu\nu}$ contains $\nabla_\lambda\nabla_\mu\phi$, so $C^\rho{}_{\mu\nu}$, and hence the emergent spin connection $\bar\Omega_\mu$, is sensitive to second derivatives of the DBI scalar. Physically, spacetime variation of the scalar gradients induces additional inertial/rotational structure for spinors, providing a direct channel through which the DBI field affects semiclassical polarization transport.

The curvature seen by spinors is encoded in the commutator of the emergent spinor covariant derivatives \cite{Fock1929,BirrellDavies1982,Wald1994}:
\begin{equation}
[\bar\nabla_\mu,\bar\nabla_\nu]\psi
=
\frac14\bar R_{\mu\nu ab}\,\gamma^{ab}\psi,
\label{65}
\end{equation}
where $\bar R_{\mu\nu ab}$ is the Riemann tensor of $\bar G_{\mu\nu}$ expressed in the tetrad basis. Physically, this relation states that parallel-transporting a spinor around an infinitesimal loop produces a local Lorentz rotation controlled by the emergent curvature. Hence, the DBI scalar affects spin-dependent propagation in two complementary ways: through $\bar\Omega_\mu$ (which governs polarization transport along the trajectory) and through $\bar R_{\mu\nu\rho\sigma}$ (which controls spin-curvature couplings/forces).\\

This section established the Dirac dynamics on the DBI emergent spacetime $(\bar G_{\mu\nu},\bar\nabla)$ and the associated conserved current. In the semiclassical (WKB) regime, the leading eikonal $S$ defines the wave covector $p_\mu=-\partial_\mu S$, and the rays satisfy the Hamilton-Jacobi (mass-shell) constraint already derived in Eq.~(\ref{54}). Spin-dependent effects first enter at $O(\hbar)$ through the transport equation~(\ref{58}), where the emergent spin connection governs polarization transport.

At this level, two physical mechanisms control deviations from geodesic propagation in the emergent geometry: (i) a spin-independent deflection sourced by gradients of the effective mass $m_{\mathrm{eff}}(\phi)$ (cf.~Eq.~(\ref{57})), and (ii) genuine spin--curvature couplings governed by the emergent Riemann tensor (see Eq.~(\ref{65})).

In the next section, we turn to the exact kinematics of the fermionic flow defined by the conserved Dirac current, introducing its normalized four-velocity (Eq.~(\ref{37})) and the associated expansion, shear, vorticity, and acceleration. These geometrical data provide the input needed to derive the spin-dependent (quantum) Raychaudhuri equation in the DBI emergent spacetime.

\section{Fermionic current, spin dynamics and generalized Raychaudhuri equation}
\label{sec:generalized_raychaudhuri}

In this section, we study the kinematics of the fermionic flow defined by
(the timelike part of) the conserved Dirac current in the DBI emergent spacetime.
Our goal is to obtain the evolution equation for the expansion of this flow and
to make explicit where the emergent curvature, the scalar--dependent effective
mass, and semiclassical spin effects can enter.
Throughout, indices are raised and lowered with the emergent metric
$\bar G_{\mu\nu}$ (and covariant derivatives are taken with $\bar\nabla$), unless noted otherwise.

A useful conceptual distinction is that there are \emph{two} natural notions of ``fermionic trajectories": (i) the exact congruence generated by the local Dirac
current, and (ii) the effective worldline of a localized semiclassical wave packet.
At leading WKB order these can coincide, but beyond leading order polarization- and
spin-dependent corrections can shift the packet centroid relative to the exact
current flow.

The normalized Dirac-current congruence and its associated continuity relation have already been established in Sec.~\ref{sec:Dirac_dynamics}. In particular, the vector current definition and its emergent covariant conservation are given in Eqs.~(\ref{33})--(\ref{35}). Whenever $J^\mu$ is timelike, it determines the invariant current density $\mathcal N$ and the unit tangent field $u^\mu$ through Eqs.~(\ref{36})--(\ref{38}), and current conservation is equivalently written as Eq.~(\ref{39}). Introducing the derivative along the flow and the expansion scalar as in Eq.~(\ref{40}), one obtains the comoving continuity equation Eq.~(\ref{41}), which shows that $\theta>0$ corresponds to local dilution (divergence) of the flow while $\theta<0$ corresponds to local focusing (convergence).

\subsection{Kinematic decomposition}

To separate longitudinal and transverse deformations of the flow, we introduce
the projector onto the instantaneous rest space orthogonal to $u^\mu$:
\begin{equation}
\bar h_{\mu\nu}\equiv\bar G_{\mu\nu}+u_\mu u_\nu,
\qquad
\bar h^\mu{}_{\nu}=\delta^\mu{}_{\nu}+u^\mu u_{\nu},
\label{66}
\end{equation}
with $\bar h_{\mu\nu}u^\nu=0$ and $\bar h^\mu{}_{\alpha}\bar h^\alpha{}_{\nu}=\bar h^\mu{}_{\nu}$.

The covariant derivative of the velocity field admits the standard irreducible split
\begin{equation}
\bar\nabla_\nu u_\mu
=\frac{1}{3}\theta\bar h_{\mu\nu}
+\sigma_{\mu\nu}
+\omega_{\mu\nu}
-u_\nu a_\mu,
\label{67}
\end{equation}
where
\begin{equation}
a_\mu\equiv u^\nu\bar\nabla_\nu u_\mu
\label{68}
\end{equation}
measures the non-geodesicity of the current flow in the emergent geometry.
The shear tensor $\sigma_{\mu\nu}$ describes shape distortions at fixed volume,
while the vorticity tensor $\omega_{\mu\nu}$ measures local rotation of the congruence:
\begin{equation}
\sigma_{\mu\nu}
=\bar h_\mu{}^\alpha\bar h_\nu{}^\beta\,\bar\nabla_{(\beta}u_{\alpha)}
-\frac{1}{3}\theta\bar h_{\mu\nu},
\label{69}
\end{equation}
\begin{equation}
\omega_{\mu\nu}
=\bar h_\mu{}^\alpha\bar h_\nu{}^\beta\,\bar\nabla_{[\beta}u_{\alpha]}.
\label{70}
\end{equation}
With these definitions, one has
$\sigma_{\mu\nu}=\sigma_{\nu\mu}$, $\sigma^\mu{}_{\mu}=0$, $\sigma_{\mu\nu}u^\nu=0$; $\omega_{\mu\nu}=-\omega_{\nu\mu}$, $\omega_{\mu\nu}u^\nu=0$; and $a_\mu u^\mu=0$. The orthogonality $a_\mu u^\mu=0$ follows directly from differentiating the normalization condition in Eq.~(\ref{38}).

Equation~\eqref{67} is purely kinematical: it holds for any
timelike congruence in $(\bar G_{\mu\nu},\bar\nabla)$, without assuming geodesic motion,
hypersurface orthogonality, or vanishing vorticity.

\subsection{Exact generalized Raychaudhuri equation}

We now derive the evolution equation for the expansion scalar $\theta$ (Raychaudhuri's equation) for the normalized timelike congruence $u^\mu$, allowing for non-geodesic flow through the four-acceleration $a^\mu$ \cite{Raychaudhuri1955,Wald1984,MisnerThorneWheeler1973}; related fermionic generalizations in other settings are discussed in Ref.~\cite{Choudhury2024}. Starting from the definition $\theta=\bar\nabla_\mu u^\mu$ in Eq.~(\ref{40}) and differentiating along the flow, $\dot\theta\equiv u^\mu\bar\nabla_\mu\theta$, we write
\begin{equation}
\dot\theta
=u^\mu\bar\nabla_\mu(\bar\nabla_\nu u^\nu).
\label{71}
\end{equation}
Using the commutator identity for covariant derivatives together with the normalization $u^\mu u_\mu=-1$ (Eq.~(\ref{38})), one can rearrange this as
\begin{equation}
\dot\theta
=\bar\nabla_\mu a^\mu
-(\bar\nabla_\nu u^\mu)(\bar\nabla_\mu u^\nu)
-\bar R_{\mu\nu}u^\mu u^\nu,
\label{72}
\end{equation}
where our curvature convention is
\begin{equation}
[\bar\nabla_\mu,\bar\nabla_\nu]V^\rho
=\bar R^\rho{}_{\sigma\mu\nu}V^\sigma,
\qquad
\bar R_{\mu\nu}
=\bar R^\rho{}_{\mu\rho\nu}.
\label{73}
\end{equation}

To evaluate the quadratic term in Eq.~\eqref{72}, we substitute the kinematic decomposition of $\bar\nabla_\nu u_\mu$ given in Eq.~(\ref{67}). Using the orthogonality conditions $\sigma_{\mu\nu}u^\nu=0$, $\omega_{\mu\nu}u^\nu=0$, and $a_\mu u^\mu=0$, one finds
\begin{equation}
(\bar\nabla_\nu u^\mu)(\bar\nabla_\mu u^\nu)
=\frac{1}{3}\theta^2
+\sigma_{\mu\nu}\sigma^{\mu\nu}
-\omega_{\mu\nu}\omega^{\mu\nu}.
\label{74}
\end{equation}
Substituting Eq.~\eqref{74} into Eq.~\eqref{72} yields the exact generalized Raychaudhuri equation
\begin{equation}
\begin{aligned}
\dot\theta={}&
-\frac{1}{3}\theta^2
-\sigma_{\mu\nu}\sigma^{\mu\nu}
+\omega_{\mu\nu}\omega^{\mu\nu}
\\
&-\bar R_{\mu\nu}u^\mu u^\nu
+\bar\nabla_\mu a^\mu.
\end{aligned}
\label{75}
\end{equation}

Equation~\eqref{75} is a purely \emph{geometric} identity: it follows from the definition of $\theta$, the kinematic decomposition (Eq.~(\ref{67})), and the curvature of the connection compatible with $\bar G_{\mu\nu}$, without invoking any gravitational field equations or model-dependent dynamics \cite{Raychaudhuri1955,Wald1984,Poisson2004,MisnerThorneWheeler1973,Ganguly2025}. In other words, once a timelike congruence $u^\mu$ and a metric (here the emergent metric) are specified, the evolution of the expansion is fixed by differential geometry.

A commonly used form of Raychaudhuri's equation is obtained by specializing to a \emph{geodesic} and \emph{hypersurface-orthogonal} congruence. Those additional assumptions set $a^\mu=0$ and $\omega_{\mu\nu}=0$, so Eq.~\eqref{75} reduces to
\begin{equation}
\dot\theta
=-\frac{1}{3}\theta^2
-\sigma_{\mu\nu}\sigma^{\mu\nu}
-\bar R_{\mu\nu}u^\mu u^\nu,
\label{76}
\end{equation}
which is the form most directly used in the focusing theorem literature \cite{HawkingEllis1973,Wald1984,MisnerThorneWheeler1973,Das2023}.

In our application, neither simplification is guaranteed. First, the Dirac-current flow in the DBI emergent spacetime need not be geodesic, so the acceleration-divergence term $\bar\nabla_\mu a^\mu$ must be retained. Second, the congruence can carry intrinsic rotation: the vorticity contribution $\omega_{\mu\nu}\omega^{\mu\nu}$ vanishes only if hypersurface orthogonality is established independently (equivalently, if the Frobenius integrability condition holds) \cite{Wald1984,Poisson2004}. These two terms are precisely what differentiates our exact congruence-based Raychaudhuri equation from the commonly quoted geodesic/irrotational special case; in later sections, the microscopic Dirac/DBI dynamics determine when and how $a^\mu$ and $\omega_{\mu\nu}$ are sourced.

\subsection{Leading-WKB acceleration and the scalar-gradient force}

We next determine the acceleration that appears at leading semiclassical (WKB) order. The WKB setup, including the eikonal ansatz, the definition of the semiclassical momentum $p_\mu$, the mass-shell (Hamilton--Jacobi) constraint, and its Hamiltonian formulation were derived already in Sec.~\ref{sec:Dirac_dynamics}; see Eqs.~(\ref{49})--(\ref{57}).

The key point for the Raychaudhuri analysis is the following geometric fact: whenever the effective mass $m_{\mathrm{eff}}(\phi)$ varies in spacetime, the leading-order rays of a localized Dirac wave packet are generically \emph{not} geodesics of the emergent metric $\bar G_{\mu\nu}$. Instead, gradients of $m_{\mathrm{eff}}$ act as an external force in the emergent geometry. The resulting transverse (orthogonally projected) acceleration is the mass-gradient force derived in Sec.~\ref{sec:Dirac_dynamics}, Eq.~(\ref{57}). Here the projector $\bar h^{\mu}{}_{\nu}$ enforces that only spatial components in the local rest space contribute, so the force changes the \emph{direction} of the motion rather than its timelike normalization.

In the DBI/Yukawa realization used here, $m_{\mathrm{eff}}(\phi)=m_0+g_D\phi$ (cf.~Eq.~(\ref{22})), so the force is sourced directly by the scalar gradient: regions where $\phi$ changes more rapidly produce a larger deflection away from geodesic motion. Since both $\bar\nabla_\mu$ and $\nabla_\mu$ act identically on scalars, one may write this gradient with either connection.

For later use in the focusing equation, it is helpful to express the divergence of the mass-gradient acceleration. Defining
\begin{equation}
q_\mu\equiv\bar\nabla_\mu\ln m_{\rm eff},
\qquad
\dot{\ln m}_{\rm eff}\equiv u^\mu q_\mu,
\label{77}
\end{equation}
and using $\bar h_{\mu\nu}=\bar G_{\mu\nu}+u_\mu u_\nu$ (Eq.~(\ref{66})) to decompose $q_\mu$ into parts orthogonal/parallel to $u^\mu$, the leading-WKB mass-gradient acceleration may be written as
\begin{equation}
a_\mu^{(0)}=-q_\mu-u_\mu\dot{\ln m}_{\rm eff}.
\label{78}
\end{equation}
Taking the divergence gives
\begin{align}
\bar\nabla_\mu a^{(0)\mu}
={}&-\bar\Box\ln m_{\rm eff}
-\theta\dot{\ln m}_{\rm eff}
-u^\mu\bar\nabla_\mu\!
\left(\dot{\ln m}_{\rm eff}\right),
\label{79}
\end{align}
which is an elementary consequence of the definitions of $q_\mu$ and $\dot{\ln m}_{\rm eff}$ together with standard congruence kinematics (see, e.g., Refs.~\cite{Wald1984,Poisson2004}). Physically, Eq.~\eqref{79} shows how a space/time dependent fermion mass feeds into Raychaudhuri's equation through the term $\bar\nabla_\mu a^\mu$: Laplacian-type variations of $m_{\mathrm{eff}}$ (the $\bar\Box\ln m_{\rm eff}$ term) and along-flow changes of the mass (the last two terms) act as kinematical sources that can either enhance focusing or promote defocusing, depending on their sign along the congruence.

\subsection{Spin-curvature coupling in the wave-packet approximation}

The leading WKB analysis governs the spin-independent Hamilton-Jacobi rays. At the next semiclassical orders, however, the packet carries spin polarization, and its centroid no longer follows the purely spinless trajectory: spin precession and spin-curvature couplings induce additional, $\hbar-$suppressed corrections.

For a sufficiently localized wave packet, these effects can be organized in a pole--dipole (multipole) expansion. The resulting effective dynamics are of Mathisson-Papapetrou-Dixon (MPD) type \cite{Mathisson1937,Papapetrou1951,Dixon1970,Poisson2004,Oancea2023}. In the notation established in Sec.~\ref{sec:Dirac_dynamics}, the pole-dipole momentum and spin evolution equations, together with the Tulczyjew-Dixon spin supplementary condition (SSC) that fixes the centroid, are given in Eqs.~(\ref{60})--(\ref{62}).

Here it is important to keep the two notions of ``trajectory'' conceptually distinct. The MPD system describes the motion of a chosen \emph{centroid} of the packet (an averaged, extended-body notion), with centroid velocity denoted by $v^\mu$ in Sec.~\ref{sec:Dirac_dynamics}. By contrast, the congruence velocity $u^\mu=J^\mu/\mathcal N$ used in the Raychaudhuri analysis is a pointwise field built directly from the Dirac current. The two coincide at leading WKB order but can differ once polarization-dependent corrections are included.

To isolate the leading spin-curvature force, we work to first order in the spin tensor $\mathscr S^{\mu\nu}$ and use the leading relation $p^\mu\simeq m_{\mathrm{eff}}v^\mu$. Dividing the curvature-coupling term in the MPD momentum equation (Eq.~(\ref{60})) by $m_{\mathrm{eff}}$ identifies the spin-induced contribution to the centroid acceleration,
\begin{equation}
 a_{\rm spin}^\mu
 =-\frac{1}{2m_{\rm eff}}
 \bar R^\mu{}_{\nu\alpha\beta}
 v^\nu\mathscr S^{\alpha\beta}.
 \label{80}
\end{equation}
The total packet (centroid) acceleration at pole-dipole order is therefore
\begin{equation}
 a_{\rm packet}^\mu
 =a_{(0)}^\mu+a_{\rm spin}^\mu+\cdots,
 \label{81}
\end{equation}
where $a_{(0)}^\mu$ is the spin-independent mass-gradient acceleration is already obtained at leading order (Eq.~(\ref{57})), and the ellipsis denotes higher multipoles and higher-order WKB/finite-size corrections.

Since $\mathscr S^{\mu\nu}=\mathcal O(\hbar)$ for a spin-$\tfrac12$ packet, Eq.~\eqref{80} represents a genuine semiclassical correction to the leading ray dynamics: it is absent in the strict geometrical-optics limit but becomes relevant when the packet resolves curvature on scales comparable to its polarization structure.

Finally, one should be careful about what the MPD framework is actually describing. The MPD equations govern the motion of a chosen \emph{centroid} of an extended wave packet, i.e., a worldline extracted from suitable spatial averages of the packet's stress-energy and spin densities. By construction, this centroid velocity $v^\mu$ need not coincide, point by point, with the normalized Dirac-current field $u^\mu=J^\mu/\mathcal N$ that defines the congruence used in our Raychaudhuri analysis. They agree in the strict leading-order (spin-independent) limit, but beyond that order the relation between $v^\mu$ and $u^\mu$ can receive polarization-dependent and finite-wavelength corrections.

For this reason, the spin-curvature acceleration in Eq.~\eqref{80} should be imported into a \emph{current-based} Raychaudhuri equation only after one has explicitly matched the centroid dynamics to the current congruence at the desired WKB order. Without such a matching, one would be mixing two different notions of ``acceleration'': an averaged, extended-body effect tied to the packet centroid, and the exact local kinematics of the pointwise current flow that enters the geometric Raychaudhuri identity.

\subsection{Spin-dependent contribution to the focusing equation}

Within the localized wave-packet (pole--dipole) approximation, we
identify the effective congruence velocity with the packet centroid
velocity at the order retained. We may then write
\begin{equation}
a^\mu=a_{(0)}^\mu+a_{\rm spin}^\mu
+\mathcal O(\hbar^2,\text{higher multipoles}),
\label{82}
\end{equation}
where the order notation assumes a regular semiclassical expansion,
so that the integrated spin tensor satisfies
$\mathscr S^{\mu\nu}=\mathcal O(\hbar)$. The leading spin-dependent
piece $a_{\rm spin}^\mu$ is the usual spin-curvature force appearing
in MPD dynamics
\cite{Mathisson1937,Papapetrou1951,Dixon1970,Poisson2004}.

In Raychaudhuri's equation, non-geodesic effects enter through the
acceleration divergence,
\begin{equation}
\bar\nabla_\mu a^\mu
=\bar\nabla_\mu a_{(0)}^\mu
+\bar\nabla_\mu a_{\rm spin}^\mu+\cdots.
\label{83}
\end{equation}
Using Eq.~\eqref{80}, we obtain
\begin{equation}
\bar\nabla_\mu a_{\rm spin}^\mu
=-\frac{1}{2}
\bar\nabla_\mu\left[
\frac{1}{m_{\rm eff}}
\bar R^\mu{}_{\nu\alpha\beta}
 u^\nu\mathscr S^{\alpha\beta}
\right].
\label{84}
\end{equation}
A notational comment is in order. In the MPD (wave-packet) equation \eqref{80} the spin--curvature force is written in terms of the \emph{centroid} four-velocity $v^\mu$, defined from the semiclassical momentum as $v^\mu=p^\mu/m_{\rm eff}$. By contrast, Raychaudhuri's equation is an exact kinematical identity for the \emph{current congruence} generated by the unit vector field $u^\mu\equiv J^\mu/\mathcal N$. These are, in principle, distinct notions of ``velocity'': $v^\mu$ tracks an averaged worldline of an extended packet, while $u^\mu$ is a local field defined pointwise by the Dirac current. In the localized leading-WKB/pole-dipole matching adopted here we identify them at the order retained, $v^\mu=u^\mu+\mathcal O(\hbar)$, so writing $u^\nu$ in Eq.~\eqref{84} is consistent; any $v^\mu\!\neq\!u^\mu$ effects would enter only through higher-order (polarization-dependent, finite-wavelength) corrections beyond our truncation.

Equation~\eqref{84} is the spin-curvature
contribution to the focusing term $\bar\nabla_\mu a^\mu$: what matters
for $\dot\theta$ is the \emph{divergence} of the spin-force, i.e., how
that force varies across neighboring worldlines within the packet.

Expanding the covariant derivative yields
\begin{align}
\bar\nabla_\mu a_{\rm spin}^\mu
=-\frac{1}{2m_{\rm eff}}\Big[
&(\bar\nabla_\mu\bar R^\mu{}_{\nu\alpha\beta})
 u^\nu\mathscr S^{\alpha\beta}
\nonumber\\
&+\bar R^\mu{}_{\nu\alpha\beta}
(\bar\nabla_\mu u^\nu)\mathscr S^{\alpha\beta}
\nonumber\\
&+\bar R^\mu{}_{\nu\alpha\beta}
 u^\nu\bar\nabla_\mu\mathscr S^{\alpha\beta}
\nonumber\\
&-\bar R^\mu{}_{\nu\alpha\beta}
 u^\nu\mathscr S^{\alpha\beta}\,\bar\nabla_\mu\ln m_{\rm eff}
\Big],
\label{85}
\end{align}
which shows explicitly that spin-dependent focusing is controlled not
only by the emergent curvature but also by (i) curvature gradients
(which may be reorganized using the contracted Bianchi identity
\cite{Wald1984}), (ii) the congruence kinematics $\bar\nabla_\mu u^\nu$,
(iii) spin transport $\bar\nabla_\mu\mathscr S^{\alpha\beta}$, and
(iv) gradients of the scalar-dependent effective mass
$m_{\rm eff}(\phi)$.

Combining the preceding results, \emph{the packet-level generalized
Raychaudhuri equation}, to the stated approximation, is
\begin{equation}
\begin{aligned}
\dot\theta={}&
-\frac{1}{3}\theta^2
-\sigma_{\mu\nu}\sigma^{\mu\nu}
+\omega_{\mu\nu}\omega^{\mu\nu}
-\bar R_{\mu\nu}u^\mu u^\nu
\\
&+\bar\nabla_\mu a_{(0)}^\mu
+\bar\nabla_\mu a_{\rm spin}^\mu
+\cdots .
\end{aligned}
\label{86}
\end{equation}
The spin-dependent piece $\bar\nabla_\mu a_{\rm spin}^\mu$ should be read with some care: it is meaningful only in the localized wave-packet (pole--dipole/MPD) picture, where one replaces the full quantum field by an effective ``particle'' carrying an integrated spin tensor and following a centroid worldline. In our DBI setup, this interpretation is even more model-specific than in ordinary GR, because the congruence kinematics and the curvature term $\bar R_{\mu\nu}u^\mu u^\nu$ are built from the \emph{emergent} metric $\bar G_{\mu\nu}$ seen by the fermions, rather than from the gravitational metric $g_{\mu\nu}$. In other words, Eq.~\eqref{86} is a focusing law for matter flow in the emergent geometry generated by the scalar sector, and the spin-force correction is an additional semiclassical input only after one has decided to approximate that flow by a packet centroid.

For the exact, pointwise Dirac-current congruence, there is no separate MPD spin-force: one should still use Eq.~\eqref{86}, but with $a^\mu$ computed directly from the local current dynamics. In practice, the packet-level form \eqref{86} is useful as an \emph{effective} tool: it lets one (i) diagnose when the emergent geometry tends to focus or defocus fermionic worldlines, (ii) estimate how scalar-induced mass gradients and curvature drive departures from geodesic motion, and (iii) parameterize leading polarization/spin corrections to focusing in regimes where a localized semiclassical description of the fermions is adequate.

\subsection{DBI emergent curvature and its contribution to focusing}

The curvature term appearing in Eq.~\eqref{86} is built from the Ricci tensor $\bar R_{\mu\nu}$ of the \emph{emergent} metric $\bar G_{\mu\nu}$, rather than from the Ricci tensor $R_{\mu\nu}$ of the gravitational metric $g_{\mu\nu}$. This is not a matter of notation: in the DBI construction the fermionic current and its congruence kinematics are defined using $(\bar G_{\mu\nu},\bar\nabla)$, so the quantity that controls focusing/defocusing in Raychaudhuri's equation is the emergent curvature seen by the fermions.

The emergent metric (and its inverse/determinant) were defined earlier in Eqs.~(\ref{10})--(\ref{12}). Since $\bar G_{\mu\nu}$ depends on the scalar gradients, the Levi--Civita connection compatible with $\bar G_{\mu\nu}$ differs from the one compatible with $g_{\mu\nu}$. Writing $\bar\Gamma^\rho{}_{\mu\nu}=\Gamma^\rho{}_{\mu\nu}+C^\rho{}_{\mu\nu}$, the difference tensor $C^\rho{}_{\mu\nu}$ is given already in Eq.~(\ref{64}). Because it is built from $\nabla\bar G$, it is sensitive to second derivatives of $\phi$; physically, spacetime variation of the DBI scalar gradient deforms the local inertial structure experienced by the fermionic flow in the emergent geometry.

The corresponding Ricci tensors are related by the standard connection-difference identity (see, e.g., Refs.~\cite{Wald1984,Poisson2004}):
\begin{align}
\bar R_{\mu\nu}
={}&R_{\mu\nu}
+\nabla_\rho C^\rho{}_{\nu\mu}
-\nabla_\nu C^\rho{}_{\rho\mu}
\nonumber\\
&+C^\rho{}_{\rho\lambda}C^\lambda{}_{\nu\mu}
-C^\rho{}_{\nu\lambda}C^\lambda{}_{\rho\mu},
\label{87}
\end{align}
which makes explicit that ``emergent gravity'' corrections are fixed geometrically once $\phi$ (hence $\bar G_{\mu\nu}$) is specified. Contracting with the congruence velocity gives
\begin{align}
\bar R_{\mu\nu}u^\mu u^\nu
={}&R_{\mu\nu}u^\mu u^\nu
\nonumber\\
&+u^\mu u^\nu\Big[
\nabla_\rho C^\rho{}_{\nu\mu}
-\nabla_\nu C^\rho{}_{\rho\mu}
+ C^\rho{}_{\rho\lambda}C^\lambda{}_{\nu\mu}
\nonumber\\
&- C^\rho{}_{\nu\lambda}C^\lambda{}_{\rho\mu}
\Big],
\label{88}
\end{align}
so the curvature driving focusing in the fermionic Raychaudhuri equation can be viewed as the usual gravitational contraction $R_{\mu\nu}u^\mu u^\nu$ plus scalar-induced corrections generated by the disformal deformation from $g_{\mu\nu}$ to $\bar G_{\mu\nu}$ \cite{Bekenstein1993}. In particular, the DBI contribution is not an extra phenomenological term added by hand: it is completely encoded in the difference between $\bar R_{\mu\nu}$ and $R_{\mu\nu}$ determined by the connection shift in Eq.~(\ref{64}).

\subsection{Cosmological specialization of the current congruence}

This subsection serves two purposes. First, it provides a clean ``background'' limit in which the current congruence is as symmetric as possible, so that the kinematical quantities entering Raychaudhuri's equation can be evaluated explicitly. Second, it acts as a nontrivial consistency check: in an exactly homogeneous and isotropic emergent FLRW geometry, Raychaudhuri's identity must reduce to a tautology once the symmetry-imposed kinematics are inserted \cite{Wald1984,Poisson2004}.

We take a spatially flat FLRW gravitational background and a homogeneous DBI scalar,
\begin{equation}
ds_g^2=-dt^2+a^2(t)\delta_{ij}dx^i dx^j,
\qquad
\phi=\phi(t).
\label{89}
\end{equation}
Using the emergent metric definition (cf. Eqs.~(\ref{10})--(\ref{12})), the fermions propagate on the disformally related line element \cite{Bekenstein1993,GarrigaMukhanov1999,Babichev2008}
\begin{equation}
d\bar s^2
=-(1-\dot\phi^2)dt^2
+a^2(t)\delta_{ij}dx^i dx^j,
\label{90}
\end{equation}
which is Lorentzian provided $1-\dot\phi^2>0$. It is convenient to trade the gravitational time $t$ for the emergent proper time $\bar t$ defined by $d\bar t=\sqrt{1-\dot\phi^2}\,dt$, so that the expansion of comoving worldlines is governed by the emergent Hubble rate
\begin{equation}
\bar H\equiv\frac{1}{a}\frac{da}{d\bar t}
=\frac{H}{\sqrt{1-\dot\phi^2}},
\qquad
H=\frac{\dot a}{a},
\label{91}
\end{equation}
highlighting that the same scale factor $a$ is ``seen'' through a different clock in the emergent geometry. In the language of emergent/``tilted'' geometry emphasized in Ref.~\cite{Roy2026}, the DBI scalar selects a preferred timelike direction through $\nabla_\mu\phi$ and thereby disformally reshapes the causal structure experienced by propagating matter: comoving worldlines that are purely temporal with respect to $g_{\mu\nu}$ are not, in general, parametrized by the same proper time as measured by $\bar G_{\mu\nu}$. The rescaling $d\bar t=\sqrt{1-\dot\phi^{2}}\,dt$ is the homogeneous manifestation of this tilt, and it is the reason why the cosmological expansion rate relevant for fermionic transport and focusing is $\bar H$ rather than the gravitational $H$.

For the comoving, normalized current congruence one has $u^\mu=(1,0,0,0)$ in coordinates $(\bar t,x^i)$. By homogeneity and isotropy the shear, vorticity, and acceleration vanish, $\sigma_{\mu\nu}=0$, $\omega_{\mu\nu}=0$, and $a^\mu=0$, while the expansion reduces to
\begin{equation}
\theta=\bar\nabla_\mu u^\mu=3\bar H.
\label{92}
\end{equation}
Moreover, for a spatially flat emergent FLRW metric one finds $\bar R_{\mu\nu}u^\mu u^\nu=-3\big(d\bar H/d\bar t+\bar H^2\big)$ \cite{Wald1984,Poisson2004}. Substituting these symmetry-restricted expressions into Eq.~\eqref{86} collapses the latter to an identity, as it must: in this maximally symmetric limit Raychaudhuri's equation contains no additional dynamical content beyond the geometry itself.

Finally, the current conservation law reduces to $d\mathcal N/d\bar t+3\bar H\mathcal N=0$, with solution
\begin{equation}
\mathcal N(\bar t)=\frac{\mathcal N_0}{a^3(\bar t)}.
\label{93}
\end{equation}
This simply states that the invariant fermion number density dilutes as the inverse emergent spatial volume.

Importantly, this homogeneous/isotropic specialization is not the regime where spin effects can be isolated. Even though the continuity result in Eq.~(\ref{93}) has the same \,\emph{form}\, as in the usual FLRW treatment (a conserved density diluting as $a^{-3}$), its interpretation here is tied to the \emph{emergent/tilted} geometry: both the normalization of the current and the notion of ``comoving volume'' are defined with respect to $\bar G_{\mu\nu}$ and the emergent proper time $\bar t$, not with respect to $g_{\mu\nu}$ and $t$. In an exactly isotropic background there is no preferred spatial direction, so a macroscopic spin polarization cannot single out an axis and any genuinely anisotropic spin-induced acceleration is forbidden unless additional structure is introduced. To probe spin-dependent focusing one must therefore go beyond the exact FLRW limit (e.g., include perturbations, consider anisotropic backgrounds, or work with localized wave packets).

\subsection{Focusing condition and interpretation}

The packet-level Raychaudhuri equation \eqref{86} makes transparent which
geometrical ingredients control the evolution of the expansion
$\theta\equiv\bar\nabla_\mu u^\mu$ of the normalized Dirac-current congruence.
The first line of \eqref{86} contains the familiar kinematical structure for a
timelike congruence \cite{Raychaudhuri1955,Wald1984,Poisson2004}:
(i) the nonlinear ``self--interaction'' term $-\tfrac13\theta^2$, which drives
runaway contraction once $\theta$ becomes negative;
(ii) the shear term $-\sigma_{\mu\nu}\sigma^{\mu\nu}\le 0$, which always enhances
focusing by converting anisotropic distortion into contraction; and
(iii) the vorticity term $+\omega_{\mu\nu}\omega^{\mu\nu}\ge 0$, which tends to
oppose focusing by preventing the congruence from hypersurface
orthogonality. The remaining geometric piece on that line is the emergent
curvature contraction $-\bar R_{\mu\nu}u^\mu u^\nu$, built from the Ricci tensor
of the DBI characteristic metric $\bar G_{\mu\nu}$ rather than from the
Einstein-frame metric $g_{\mu\nu}$.

To connect with the standard focusing theorem, impose the usual
hypersurface-orthogonal and geodesic restrictions in the emergent geometry,
$\omega_{\mu\nu}=0$ and $a^\mu=0$. Under these assumptions the generalized
identity collapses to the standard form given in Eq.~(\ref{76}). If, moreover, the
emergent ``convergence condition'' $\bar R_{\mu\nu}u^\mu u^\nu\ge 0$ holds, then
Eq.~(76) implies the comparison inequality $\dot\theta\le -\tfrac13\theta^2$.
For initially converging data $\theta(\tau_0)=\theta_0<0$, this guarantees
focusing (a blow-up of $\theta$ to $-\infty$) within a proper-time interval
$\Delta\tau\le 3/|\theta_0|$, provided the congruence remains regular up to that
time \cite{Wald1984,HawkingEllis1973, Das2023}.

In our DBI--Dirac system, however, neither geodesicity nor the convergence
condition can be assumed a priori. The acceleration divergence in Eq.~(\ref{86})
receives a scalar-gradient contribution already at leading WKB order (\ref{79}), and,
in the localized wave-packet/MPD picture, an additional spin-curvature force
contribution (\ref{84}). Both enter focusing through
$\bar\nabla_\mu a^\mu$ and can either enhance or counteract the purely
geometrical terms. Independently, because $\bar R_{\mu\nu}$ is the Ricci tensor
of the emergent metric, the sign of $\bar R_{\mu\nu}u^\mu u^\nu$ is controlled by
the coupled scalar--gravity dynamics and need not track the usual Einstein-frame
energy conditions.

Consequently, ``defocusing'' (or delayed focusing) in this setting cannot be
attributed solely to the presence of spin-$\tfrac12$ matter or to the DBI form
of the scalar Lagrangian. It is a dynamical question that requires evaluating
\emph{the full right-hand side of} \eqref{86} on a concrete solution of the
coupled field equations. This observation motivates the backreaction and
cosmological analysis developed in the subsequent sections.

The analysis above fixes the kinematical input needed for backreaction: the
fermionic congruence evolves according to the emergent Raychaudhuri equation,
with non-geodesic contributions sourced by mass gradients (leading WKB) and,
when a localized pole--dipole description is appropriate, by a spin--curvature
force. We now turn to the coupled field equations that determine these sources
self-consistently.

\section{Fermionic backreaction and coupled gravitational field equations}
\label{sec:fermionic_backreaction}

In this section, we derive the coupled gravitational and scalar-field
equations arising from the DBI--Dirac system. The fermionic field is
minimally coupled to the DBI emergent metric $\bar G_{\mu\nu}$, whereas the
gravitational dynamics is governed by the Einstein--Hilbert action constructed
from $g_{\mu\nu}$. Consequently, the fermionic contribution to the gravitational
energy-momentum tensor must be obtained by varying the Dirac action with
respect to the gravitational metric, including its implicit dependence through
the emergent geometry.

\paragraph{Notation for covariant derivatives:}
Because the model involves two metrics, we also use two Levi--Civita
connections. Throughout this section, $\nabla$ denotes the derivative compatible
with the gravitational metric $g_{\mu\nu}$, while $\bar\nabla$ denotes the
derivative compatible with the emergent metric $\bar G_{\mu\nu}$. For scalars one
has $\nabla_\mu\phi=\bar\nabla_\mu\phi=\partial_\mu\phi$, but divergences and
second derivatives of tensors depend on which connection is used. In
particular, $\bar\nabla$ is the natural derivative in identities obtained by
varying the Dirac action (since its measure is $\sqrt{-\bar G}$), whereas
$\nabla$ is the natural derivative in the Einstein equation and in conservation
laws written with respect to $g_{\mu\nu}$.

We first derive the classical variational equations and subsequently formulate
their semiclassical counterparts by replacing the fermionic bilinears with
appropriately renormalized expectation values.

\subsection{Total action and variational definitions}

We take the coupled DBI--Dirac system to be defined by the total action
introduced earlier in Eq.~(\ref{27}). The scalar sector is a DBI-type $k$-essence
model \cite{SilversteinTong2004,Alishahiha2004}, with $X$ as in Eq.~(\ref{1}) and
the DBI choice as in Eq.~(\ref{4}). The fermion sector is a massive Dirac field
propagating on the \emph{emergent} geometry $\bar G_{\mu\nu}$ (Eqs.~(\ref{10})--(\ref{12}))
rather than directly on $g_{\mu\nu}$ \cite{GarrigaMukhanov1999,Babichev2008,Bekenstein1993},
with scalar-dependent mass $m_{\rm eff}(\phi)$ (Eq.~(\ref{22})).

A key technical point for backreaction is that the Dirac action depends on the
\emph{gravitational} metric $g_{\mu\nu}$ only implicitly, through the disformal
relation $\bar G_{\mu\nu}(g,\phi)$ (Eq.~(\ref{11})) and the associated objects
$\sqrt{-\bar G}$, $\bar\gamma^\mu$, and $\bar\nabla_\mu$ \cite{Bekenstein1993}.
The ratio of the volume elements will appear repeatedly; using Eq.~(\ref{12}) we
write $\sqrt{-\bar G}/\sqrt{-g}=\sqrt{1-2X}\equiv\mathcal C$, with $\mathcal C>0$ in the
hyperbolic/Lorentzian regime.

The energy-momentum tensor associated with the fermionic action, when the
latter is regarded as a functional of the emergent metric, is defined by
\begin{equation}
\bar T_{\mu\nu}^{(D)}
=-\frac{2}{\sqrt{-\bar G}}
\frac{\delta S_D}{\delta\bar G^{\mu\nu}}
=\frac{2}{\sqrt{-\bar G}}
\frac{\delta S_D}{\delta\bar G_{\mu\nu}}.
\label{94}
\end{equation}
(Indices on $\bar T_{\mu\nu}^{(D)}$ are raised/lowered with $\bar G_{\mu\nu}$.)
As usual for spinor matter, the metric variation is understood to include the
induced variation of the tetrad and spin connection, with $\psi$ and $\bar\psi$
held fixed in the variational prescription \cite{BirrellDavies1982,Wald1994}.

For the symmetrized Dirac action, the corresponding on-shell Hilbert tensor may
be written in the standard form \cite{BirrellDavies1982,Wald1994}
\begin{equation}
\bar T_{\mu\nu}^{(D)}
=\frac{i\hbar}{4}
\left[
\bar\psi\bar\gamma_\mu
\overleftrightarrow{\bar\nabla}_{\nu}\psi
+
\bar\psi\bar\gamma_\nu
\overleftrightarrow{\bar\nabla}_{\mu}\psi
\right],
\label{95}
\end{equation}
where $\bar\psi\bar\gamma_\mu\overleftrightarrow{\bar\nabla}_{\nu}\psi\equiv
\bar\psi\bar\gamma_\mu\bar\nabla_\nu\psi-(\bar\nabla_\nu\bar\psi)\bar\gamma_\mu\psi$.
The expression in Eq.~\eqref{95} is an on-shell representation; the variational
definition Eq.~\eqref{94} is the primary definition used below.

\subsection{Variation with respect to the gravitational metric}

We now determine the fermionic source that appears in the Einstein equation
constructed from the \emph{gravitational} metric $g_{\mu\nu}$. Even though the
Dirac field is minimally coupled to $\bar G_{\mu\nu}$, the fermionic action
still depends on $g_{\mu\nu}$ implicitly because the emergent metric is a
functional $\bar G_{\mu\nu}(g,\phi)$ (Eq.~(\ref{11})) \cite{Bekenstein1993}.
This is the origin of the distinction between the ``emergent'' stress tensor
$\bar T_{\mu\nu}^{(D)}$ and the tensor that actually sources the
$g_{\mu\nu}$-Einstein equation.

At fixed $\phi$, the disformal relation implies $\delta\bar G_{\alpha\beta}=\delta g_{\alpha\beta}$,
so varying $S_D$ and rewriting the result in terms of $\delta g^{\mu\nu}$ gives a
source proportional to the emergent Hilbert tensor (94), but with indices
converted using $g_{\mu\nu}$. Defining
$T_{\mu\nu}^{(D,g)}\equiv-(2/\sqrt{-g})\,\delta S_D/\delta g^{\mu\nu}$, one finds that
$T_{\mu\nu}^{(D,g)}$ differs from $\bar T_{\mu\nu}^{(D)}$ by (i) the ratio of
volume measures and (ii) the fact that the variation carries $g$-indices rather
than $\bar G$-indices (see, e.g., Refs.~\cite{Wald1984,Poisson2004} for the
general variational framework).
Using $\sqrt{-\bar G}/\sqrt{-g}=\mathcal C$ from Eq.~(\ref{12}), we arrive at
\begin{equation}
T_{\mu\nu}^{(D,g)}
=\mathcal C\,
g_{\mu\alpha}g_{\nu\beta}
\bar T_{(D)}^{\alpha\beta}.
\label{96}
\end{equation}
This is the fermionic source entering the Einstein equation
constructed from the gravitational metric $g_{\mu\nu}$.

It is useful to emphasize that $T_{\mu\nu}^{(D,g)}$ and $\bar T_{\mu\nu}^{(D)}$
are not identical: $T_{\mu\nu}^{(D,g)}$ is the object obtained by varying the
Dirac action with respect to the gravitational metric $g_{\mu\nu}$ (hence it is
the tensor that sources the Einstein equation for $g_{\mu\nu}$), whereas
$\bar T_{\mu\nu}^{(D)}$ is defined by variation with respect to the emergent
metric $\bar G_{\mu\nu}$. The volume-factor $\mathcal C$ and the index
conversion in Eq.~\eqref{96} are therefore
essential.


\subsection{Einstein field equations with fermionic backreaction}

The scalar-field energy-momentum tensor needed here was already derived in the
introductory setup: its variational definition is Eq.~(\ref{5}), the general
$k$-essence form is Eq.~(\ref{6}) (see also
Refs.~\cite{Wald1984,Poisson2004,GarrigaMukhanov1999,Babichev2008}), and for the
DBI choice (\ref{4}) it reduces to the explicit expression in Eq.~(\ref{7})
\cite{SilversteinTong2004,Alishahiha2004}.

Varying the total action (\ref{27}) with respect to $g^{\mu\nu}$ and discarding the
standard boundary term in the Einstein--Hilbert variation yields the classical
Einstein equation \cite{Wald1984,Poisson2004}. To avoid confusion with the
emergent metric $\bar G_{\mu\nu}$, we denote the Einstein tensor constructed from
$g_{\mu\nu}$ by $\mathcal G_{\mu\nu}\equiv G_{\mu\nu}[g]$:
\begin{equation}
\mathcal G_{\mu\nu}=\kappa\left[T_{\mu\nu}^{(\phi)}+T_{\mu\nu}^{(D,g)}\right].
\label{97}
\end{equation}
Here $T_{\mu\nu}^{(\phi)}$ is the DBI scalar stress tensor (Eq.~(\ref{7})), while
$T_{\mu\nu}^{(D,g)}$ is the fermionic source obtained by varying $S_D$ with respect
to $g_{\mu\nu}$ and is related to the emergent Dirac Hilbert tensor by Eq.~(\ref{96}).
Substituting these explicit forms gives
\begin{align}
\mathcal G_{\mu\nu}
=\kappa\Bigg[
&\frac{V(\phi)}{\sqrt{1-2X}}\,\nabla_\mu\phi\nabla_\nu\phi
- V(\phi)\sqrt{1-2X}\,g_{\mu\nu}
\nonumber\\
&+\sqrt{1-2X}\,g_{\mu\alpha}g_{\nu\beta}\,\bar T_{(D)}^{\alpha\beta}
\Bigg],
\label{98}
\end{align}
which is the gravitational field equation for the present DBI--Dirac model.

\subsection{Variation with respect to the DBI scalar field}

The scalar-field equation requires particular care because the Dirac sector
depends on $\phi$ both explicitly through $m_{\rm eff}(\phi)$ (Eq.~(\ref{22})) and
implicitly through the emergent metric $\bar G_{\mu\nu}(g,\phi)$ (Eq.~(\ref{11}))
\cite{Bekenstein1993}.

We first vary the DBI scalar action $S_\phi=\int\!\sqrt{-g}\,P(X,\phi)$. At fixed
$g_{\mu\nu}$, one has $\delta X=-\nabla^\mu\phi\,\nabla_\mu\delta\phi$, so after one
integration by parts the variation can be written as
\begin{equation}
\delta S_\phi
=\int d^4x\sqrt{-g}
\left[
\nabla_\mu(P_X\nabla^\mu\phi)
+P_\phi
\right]\delta\phi.
\label{99}
\end{equation}

We now consider the variation of the fermionic action. Using the emergent-metric
relation in Eq.~(\ref{11}), its scalar variation is
\begin{align}
\delta\bar G_{\mu\nu}
={}&-\nabla_\mu\delta\phi\,\nabla_\nu\phi
-\nabla_\mu\phi\,\nabla_\nu\delta\phi
\nonumber\\
={}&-2\nabla_{(\mu}\phi\,\nabla_{\nu)}\delta\phi.
\label{100}
\end{align}
The effective mass varies as
\begin{equation}
\delta m_{\rm eff}=g_D\delta\phi.
\label{101}
\end{equation}
Using the variational definition of $\bar T_{\mu\nu}^{(D)}$ in Eq.~(\ref{94}) and the metric
variation (\ref{100}), the Dirac action varies as
\begin{align}
\delta S_D
=\int d^4x\sqrt{-\bar G}
\Big[
&\bar\nabla_\nu\left(\bar T_{(D)}^{\mu\nu}\nabla_\mu\phi\right)
- g_D\bar\psi\psi
\Big]\delta\phi.
\label{102}
\end{align}

We define the fermionic scalar source by
\begin{equation}
\mathcal J_\phi^{(D)}
\equiv
\frac{1}{\sqrt{-g}}
\frac{\delta S_D}{\delta\phi}.
\label{103}
\end{equation}
Using Eq.~\eqref{102} together with
$\sqrt{-\bar G}/\sqrt{-g}=\mathcal C$ from Eq.~(\ref{12}), this source becomes
\begin{equation}
\mathcal J_\phi^{(D)}
=\mathcal C\left[\bar\nabla_\nu\left(\bar T_{(D)}^{\mu\nu}\nabla_\mu\phi\right)-g_D\bar\psi\psi\right].
\label{104}
\end{equation}
The term $-\mathcal C\,g_D\bar\psi\psi$ is the explicit Yukawa source, while the
$\bar\nabla_\nu(\bar T_{(D)}^{\mu\nu}\nabla_\mu\phi)$ term encodes the indirect
coupling induced by the $\phi$-dependence of the emergent geometry
\cite{Bekenstein1993}.

Combining Eq.~\eqref{99} with
Eq.~\eqref{104}, stationarity of the total action
implies the scalar equation of motion
\begin{equation}
\nabla_\mu(P_X\nabla^\mu\phi)+P_\phi=-\mathcal J_\phi^{(D)}.
\label{105}
\end{equation}

For the DBI choice (\ref{4}), i.e., $P_X=V(\phi)/\sqrt{1-2X}$ and
$P_\phi=-V_{,\phi}\sqrt{1-2X}$ \cite{SilversteinTong2004,Alishahiha2004}, we obtain
\begin{equation}
\nabla_\mu\left[
\frac{V(\phi)}{\sqrt{1-2X}}
\nabla^\mu\phi
\right]
-V_{,\phi}\sqrt{1-2X}
=-\mathcal J_\phi^{(D)}.
\label{106}
\end{equation}
Equations~\eqref{98} and
\eqref{106} constitute the
coupled gravitational and scalar-field equations of the model.

\subsection{Semiclassical formulation}

In the semiclassical approximation, one treats $g_{\mu\nu}$ and $\phi$ as
classical mean fields, while the fermionic sector is quantized and evaluated in
some chosen state. The gravitational backreaction of the Dirac field then enters
through renormalized expectation values \cite{BirrellDavies1982,Wald1994}.

In particular, the classical Einstein equation \eqref{97}
is replaced by
\begin{equation}
\mathcal G_{\mu\nu}=\kappa\left[T_{\mu\nu}^{(\phi)}+\left\langle\widehat T_{\mu\nu}^{(D,g)}\right\rangle_{\rm ren}\right],
\label{107}
\end{equation}
where $\mathcal G_{\mu\nu}\equiv G_{\mu\nu}[g]$ and the renormalized source
$\langle\widehat T_{\mu\nu}^{(D,g)}\rangle_{\rm ren}$ is defined by the same
variational prescription as its classical counterpart.

Similarly, the scalar equation \eqref{105}
becomes
\begin{equation}
\nabla_\mu(P_X\nabla^\mu\phi)+P_\phi=-\left\langle\widehat{\mathcal J}_\phi^{(D)}\right\rangle_{\rm ren}.
\label{108}
\end{equation}
At the operator level, the source is obtained by taking the renormalized
expectation value of the classical expression (\ref{104}), i.e.,
\begin{align}
\left\langle\widehat{\mathcal J}_\phi^{(D)}\right\rangle_{\rm ren}
=\mathcal C\Bigg[
&\bar\nabla_\nu\left(\left\langle\widehat{\bar T}_{(D)}^{\mu\nu}\right\rangle_{\rm ren}\,\nabla_\mu\phi\right)
- g_D\left\langle\widehat{\bar\psi}\widehat\psi\right\rangle_{\rm ren}
\Bigg],
\label{109}
\end{align}
provided the renormalization prescription preserves the underlying variational
identity. More generally, the source should be defined by variation of the
renormalized effective action, including the required local counterterms
\cite{BirrellDavies1982,Wald1994}.

In practice, the renormalized expectation values are not obtained by simply
``putting hats'' on the classical formulas: one must specify a covariant
regularization/renormalization scheme (e.g., point-splitting or adiabatic
subtraction), the quantum state of the fermionic field, and the finite
gravitational counterterms. These inputs are essential for a well-posed
semiclassical backreaction problem \cite{BirrellDavies1982,Wald1994}.

\subsection{Covariant conservation and energy exchange}

The consistency of the coupled equations can be checked using the contracted
Bianchi identity for the gravitational metric $g_{\mu\nu}$,
\begin{equation}
\nabla^\mu \mathcal G_{\mu\nu}=0,
\label{110}
\end{equation}
(see, e.g., Refs.~\cite{Wald1984,Poisson2004}).

For a $k$-essence scalar with stress tensor given by Eq.~(\ref{6}), one has the
standard identity (a direct consequence of diffeomorphism invariance of the
scalar action) \cite{Wald1984,Poisson2004,GarrigaMukhanov1999,Babichev2008}
\begin{equation}
\nabla^\mu T_{\mu\nu}^{(\phi)}=\left[\nabla_\mu(P_X\nabla^\mu\phi)+P_\phi\right]\nabla_\nu\phi.
\label{111}
\end{equation}
Using the scalar equation of motion (\ref{105}), this becomes
\begin{equation}
\nabla^\mu T_{\mu\nu}^{(\phi)}=-\mathcal J_\phi^{(D)}\,\nabla_\nu\phi,
\label{112}
\end{equation}
showing that the scalar sector is not conserved by itself once it is coupled to
fermions through the source $\mathcal J_\phi^{(D)}$ (Eq.~(\ref{104})).

Conversely, diffeomorphism invariance of the Dirac action implies (on the Dirac
equations of motion) the complementary balance law \cite{Wald1984,BirrellDavies1982,Wald1994}
\begin{equation}
\nabla^\mu T_{\mu\nu}^{(D,g)}=\mathcal J_\phi^{(D)}\,\nabla_\nu\phi.
\label{113}
\end{equation}
Adding Eqs.~\eqref{112} and
\eqref{113}, one obtains total covariant conservation,
\begin{equation}
\nabla^\mu\left[T_{\mu\nu}^{(\phi)}+T_{\mu\nu}^{(D,g)}\right]=0,
\label{114}
\end{equation}
so energy-momentum is exchanged between the scalar and fermionic sectors while
the total stress tensor remains conserved with respect to $\nabla$.

In the semiclassical theory the same argument yields
\begin{equation}
\nabla^\mu\left[T_{\mu\nu}^{(\phi)}+\left\langle\widehat T_{\mu\nu}^{(D,g)}\right\rangle_{\rm ren}\right]=0,
\label{115}
\end{equation}
provided the renormalized effective action (including counterterms) is treated
consistently \cite{BirrellDavies1982,Wald1994}.

\subsection{Homogeneous cosmological reduction}

This subsection is needed to connect the fully covariant coupled system to the standard cosmological setting where the dynamics reduces to ordinary differential equations in cosmic time. In particular, it (i) identifies the ``gravitational'' energy densities and pressures that source the Friedmann equations, (ii) makes explicit how the emergent-metric fermions exchange energy with the DBI background through the source $\langle\widehat{\mathcal J}_\phi^{(D)}\rangle_{\rm ren}$, and (iii) provides the starting point for the focusing/defocusing analysis in later sections.

We specialize to the spatially flat Friedmann--Lema\^{i}tre--Robertson--Walker (FLRW) background and a homogeneous DBI scalar already introduced in Eq.~(\ref{89}) \cite{Wienberg,Wienberg2008}. We write $H\equiv \dot a/a$ for the Hubble parameter of the gravitational metric $g_{\mu\nu}$.

For a homogeneous field, the kinetic invariant $X$ defined in Eq.~\eqref{1} reduces to $X=\dot\phi^{\,2}/2$ (as noted below Eq.~\eqref{1}), and the DBI hyperbolicity/Lorentzian condition $1-2X>0$ (discussed after Eq.~\eqref{13}) becomes $1-\dot\phi^{\,2}>0$.

The corresponding emergent FLRW line element seen by the fermions, obtained from Eq.~\eqref{11}, was already written in Eq.~(\ref{90}). Thus, in a homogeneous cosmology the DBI background rescales the lapse for the emergent sector, while leaving the spatial slices unchanged.

Interpreting the DBI scalar as an effective perfect fluid (standard for $k$-essence \cite{GarrigaMukhanov1999,Babichev2008}), one may use
$\rho_\phi=2XP_X-P$ and $p_\phi=P$. With the DBI choice in Eq.~\eqref{4} this gives
\ben
 \rho_\phi=\frac{V(\phi)}{\sqrt{1-\dot\phi^{\,2}}},
 \qquad
 &p_\phi=-V(\phi)\sqrt{1-\dot\phi^{\,2}},
&\n\rho_\phi+p_\phi=\frac{V(\phi)\dot\phi^{\,2}}{\sqrt{1-\dot\phi^{\,2}}}.
 \label{116}
\een
The combination $\rho_\phi+p_\phi$ controls how efficiently expansion dilutes the scalar energy density; it vanishes in the quasi-de~Sitter limit $\dot\phi^2\to 0$ and grows as the field approaches its DBI ``speed limit.''

For an isotropic fermionic state, we define the effective (gravitational-metric) fermion density and pressure by
\begin{equation}
 \rho_D\equiv\left\langle\widehat T_{00}^{(D,g)}\right\rangle_{\rm ren},
 \qquad
 \left\langle\widehat T_{ij}^{(D,g)}\right\rangle_{\rm ren}=p_D\,a^2(t)\delta_{ij}.
 \label{117}
\end{equation}
These are the quantities that enter the semiclassical Einstein equations for $g_{\mu\nu}$. They should not be confused with energy density/pressure defined using the emergent metric (cf.~Eq.~(\ref{90})), since the two notions differ when $\dot\phi\neq 0$.

The $00$ component of the semiclassical Einstein equation gives the first Friedmann equation \cite{Wienberg,Wienberg2008}:
\begin{equation}
 3H^2
=\kappa\left(\rho_\phi+\rho_D\right)
 =\kappa\left[
 \frac{V(\phi)}{\sqrt{1-\dot\phi^{\,2}}}
 +\rho_D
 \right].
\label{118}
\end{equation}
\noindent\textit{Remark on $H$ versus $\bar H$.} Equation~\eqref{118} is obtained from the semiclassical Einstein equation for the gravitational metric $g_{\mu\nu}$, so the expansion rate appearing here is $H=\dot a/a$ (with derivatives taken with respect to the gravitational cosmic time $t$). In contrast, fermions propagate in the emergent FLRW geometry Eq.~(\ref{90}), for which it is natural to use the emergent proper time $\bar t$ and the corresponding Hubble parameter $\bar H$ defined in Eq.~(\ref{91}). We will therefore use $H$ in the Friedmann/continuity equations for $g_{\mu\nu}$, and $\bar H$ when discussing fermionic kinematics and focusing in the emergent spacetime.

Combining the spatial components with Eq.~\eqref{118} yields the Raychaudhuri (acceleration) form
\ben
 -2\dot H
=\kappa\left[\left(\rho_\phi+p_\phi\right)+\left(\rho_D+p_D\right)\right]
 &\n=\kappa\left[
 \frac{V(\phi)\dot\phi^{\,2}}{\sqrt{1-\dot\phi^{\,2}}}
 +\rho_D+p_D
 \right].
\label{119}
\een
The usual ``second Friedmann equation'' is algebraically equivalent to Eqs.~\eqref{118} and \eqref{119} and will not be written separately.

The homogeneous scalar equation follows from Eq.~\eqref{106}. Using
$\nabla_\mu(P_X\nabla^\mu\phi)=-(1/a^3)\,d\bigl(a^3P_X\dot\phi\bigr)/dt$, we obtain
\begin{equation}
 \frac{1}{a^3}\frac{d}{dt}\!
 \left[
 \frac{a^3V(\phi)\dot\phi}{\sqrt{1-\dot\phi^{\,2}}}
 \right]
 +V_{,\phi}\sqrt{1-\dot\phi^{\,2}}
 =\left\langle\widehat{\mathcal J}_\phi^{(D)}\right\rangle_{\rm ren}.
\label{120}
\end{equation}
Physically, the right-hand side acts as a (renormalized) source that transfers energy-momentum between the emergent-metric fermions and the DBI background.

Finally, the total continuity equation follows from Eq.~\eqref{115}:
\begin{equation}
 \dot\rho_\phi+3H(\rho_\phi+p_\phi)
 +\dot\rho_D+3H(\rho_D+p_D)=0.
\label{121}
\end{equation}
Using Eq.~\eqref{120}, the exchange can be written in the standard interacting-fluid form,
\begin{align}
 \dot\rho_\phi+3H(\rho_\phi+p_\phi)
 &=-\left\langle\widehat{\mathcal J}_\phi^{(D)}\right\rangle_{\rm ren}\dot\phi,
 \label{122}
 \\
 \dot\rho_D+3H(\rho_D+p_D)
 &=\left\langle\widehat{\mathcal J}_\phi^{(D)}\right\rangle_{\rm ren}\dot\phi.
 \label{123}
\end{align}
The source term therefore quantifies the rate at which the fermionic sector gains (or loses) gravitational energy at the expense of the DBI scalar background.

\subsection{Implications for gravitational focusing}

This subsection explains why solving the coupled semiclassical system is not merely bookkeeping: it provides the curvature input needed to decide, via Raychaudhuri's equation \cite{Raychaudhuri1955,Wald1984,Poisson2004}, whether a fermionic congruence focuses ($\theta\to-\infty$) or can be driven toward defocusing in the DBI-induced emergent spacetime.

The field equations determine the Ricci tensor of the gravitational metric $g_{\mu\nu}$ sourced by the DBI scalar and the (gravitationally defined) Dirac stress tensor. Using Einstein's equation in trace-reversed form, one may write
\begin{equation}
R_{\mu\nu}
=\kappa\left[
T_{\mu\nu}^{(\phi)}+T_{\mu\nu}^{(D,g)}
-\frac{1}{2}g_{\mu\nu}\left(T^{(\phi)}+T^{(D,g)}\right)
\right],
\label{124}
\end{equation}
where $T_{\mu\nu}^{(\phi)}$ is the scalar stress tensor defined in Eq.~(\ref{6}) (and specialized to DBI in Eq.~(\ref{7})), while $T_{\mu\nu}^{(D,g)}$ is the gravitationally defined Dirac source introduced in Eq.~(\ref{96}). Accordingly, $T^{(\phi)}\equiv g^{\mu\nu}T_{\mu\nu}^{(\phi)}$ and $T^{(D,g)}\equiv g^{\mu\nu}T_{\mu\nu}^{(D,g)}$. In the semiclassical approximation, the fermionic contribution is replaced by $\big\langle\widehat T_{\mu\nu}^{(D,g)}\big\rangle_{\rm ren}$ \cite{BirrellDavies1982,Wald1994}.

However, the focusing/defocusing condition derived in Sec.~\ref{sec:generalized_raychaudhuri} is governed by the emergent Ricci contraction $\bar R_{\mu\nu}u^\mu u^\nu$, not by $R_{\mu\nu}u^\mu u^\nu$. The two curvatures differ because the fermions propagate on the disformally related emergent geometry $\bar G_{\mu\nu}$, and the relationship between $\bar R_{\mu\nu}$ and $R_{\mu\nu}$ is fixed by the connection-difference identity in Eq.~\eqref{87}. Consequently, fermionic backreaction can influence emergent focusing in two logically distinct ways: (i) indirectly through its contribution to $\langle\widehat T_{\mu\nu}^{(D,g)}\rangle_{\rm ren}$ in Eq.~\eqref{124}, which alters the gravitational curvature, and (ii) directly through the DBI-induced mismatch between gravitational and emergent curvature encoded in Eq.~\eqref{87}.

At this stage, we make no claim of singularity avoidance. Demonstrating robust defocusing requires specifying a quantum fermionic state, computing the renormalized expectation values, and solving the coupled background equations so that the emergent curvature and the acceleration/spin-dependent terms in Raychaudhuri's equation can be evaluated self-consistently.\\

\section{Cosmological reduction and background dynamics}
\label{sec:cosmological_reduction}

We now specialize the semiclassical system derived in Sec.~\ref{sec:fermionic_backreaction} to a spatially homogeneous and isotropic background. The purpose of this section is to obtain the background evolution equations for $a(t)$, the DBI field $\phi(t)$, and the fermionic sector, while keeping track of the fact that the Dirac field propagates on the \emph{emergent} (disformal) metric $\bar G_{\mu\nu}$ rather than on the gravitational metric $g_{\mu\nu}$ \cite{Bekenstein1993,GarrigaMukhanov1999,Babichev2008,SilversteinTong2004,Alishahiha2004}.

The key bookkeeping point is therefore the following: the Einstein equations are written in terms of $g_{\mu\nu}$, but the natural fermionic energy density/pressure are defined with respect to $\bar G_{\mu\nu}$. Any contribution of the fermions to the gravitational Friedmann equations must be expressed as a stress tensor in the $g$-frame, obtained from the emergent-frame quantities (this map was derived in Sec.~\ref{sec:fermionic_backreaction}).

\subsection{Homogeneous and isotropic background: two clocks}

We assume a spatially flat FLRW gravitational background and a homogeneous scalar field as in Eq.~\eqref{89}. With the sign conventions fixed by Eq.~(\ref{1}), homogeneity implies $2X=\dot\phi^2$, so the DBI/hyperbolicity condition $1-2X>0$ (cf. the discussion around Eqs.~\eqref{10}--\eqref{13}) becomes simply $1-\dot\phi^2>0$. For compactness, we introduce the DBI factor
\begin{equation}
 \mathcal C(t)\equiv\sqrt{1-\dot\phi^2}=\sqrt{1-2X},
 \label{125}
\end{equation}
which will be used repeatedly below.

Using the emergent metric definition in Eq.~\eqref{11}, the homogeneous background induces the disformal FLRW line element (Eq.~\eqref{90}). This makes it explicit that the same scale factor $a$ is associated with two inequivalent notions of proper time: the gravitational cosmic time $t$ used in $ds_g^2$, and the emergent proper time $\bar t$ defined in Eq.~\eqref{90}. Correspondingly, the expansion rate relevant for fermionic transport (and for the emergent Raychaudhuri analysis of Sec.~\ref{sec:generalized_raychaudhuri}) is the emergent Hubble parameter $\bar H$ defined in Eq.~\eqref{91}, rather than the gravitational $H\equiv\dot a/a$.

For later use, one may also read off from Eq.~\eqref{91} that emergent-time derivatives are related to $t$-derivatives by $\frac{d}{d\bar t}=\big(1-\dot\phi^2\big)^{-1/2}\frac{d}{dt}$.

\subsection{DBI scalar energy density and pressure}

The DBI equation of state follows directly from the stress tensor already obtained in Sec.~\ref{sec:framework} (Eqs.~\eqref{6}--\eqref{7}), together with the homogeneous ansatz in Eq.~\eqref{89} (so that $2X=\dot\phi^2$ by Eq.~(\ref{1})). The resulting homogeneous energy density $\rho_\phi$, pressure $p_\phi$, and enthalpy density $\rho_\phi+p_\phi$ are summarized in Eq.~\eqref{116}.
The corresponding equation-of-state parameter,
\begin{equation}
 w_\phi\equiv\frac{p_\phi}{\rho_\phi}=-(1-\dot\phi^2)=-(1-2X),
 \label{126}
\end{equation}
shows explicitly how the DBI ``speed limit'' encoded in $1-\dot\phi^2>0$ (cf. the Lorentzian/hyperbolicity condition discussed around Eqs.~\eqref{10}--\eqref{13}) controls the background dynamics: for $\dot\phi^2\ll1$ one has $w_\phi\simeq-1$, while increasing $\dot\phi^2$ makes the pressure less negative, in agreement with the standard DBI cosmology picture \cite{SilversteinTong2004,Alishahiha2004}.

\subsection{Fermionic energy density and pressure in the emergent geometry}

We now characterize the homogeneous fermionic sector in a way that makes the two-metric nature of the problem explicit. Since the Dirac field propagates on the emergent FLRW geometry (Eq.~\eqref{90}), it is natural to parameterize the renormalized expectation value of its emergent-frame stress tensor by the perfect-fluid form
\begin{equation}
\left\langle\widehat{\bar T}_{\mu\nu}^{(D)}\right\rangle_{\rm ren}
=(\bar\rho_D+\bar p_D)\bar u_\mu\bar u_\nu+\bar p_D\bar G_{\mu\nu},
\label{127}
\end{equation}
where $\bar\rho_D$ and $\bar p_D$ are the fermionic energy density and isotropic pressure measured by comoving observers in the emergent geometry. For the homogeneous metric in Eq.~\eqref{90}, the comoving unit four-velocity is aligned with the emergent proper time, so that $\bar u^\mu$ is fixed by the normalization condition $\bar G_{\mu\nu}\bar u^\mu\bar u^\nu=-1$.

However, the quantities that source the Einstein equation for $g_{\mu\nu}$ are not $\bar\rho_D$ and $\bar p_D$ themselves. As shown by the metric-variation analysis in Sec.~\ref{sec:fermionic_backreaction}, the gravitationally defined Dirac source is related to the emergent Hilbert tensor by Eq.~\eqref{96}, which involves both the ratio of volume elements (Eq.~\eqref{12}) and an index conversion with $g_{\mu\nu}$. In a homogeneous background, Eq.~\eqref{12} gives $\sqrt{-\bar G}/\sqrt{-g}=\mathcal C(t)$ (cf. Eq.~\eqref{125}), so the map between the emergent-frame and gravitational-frame fluid variables becomes
\begin{equation}
 \rho_D=\frac{\bar\rho_D}{\mathcal C},
 \label{128}
\end{equation}
\begin{equation}
 p_D=\mathcal C\,\bar p_D.
 \label{129}
\end{equation}
These relations are central in cosmology: the Friedmann equations must be written in terms of $\rho_D$ and $p_D$ (the sources in the $g$-frame), even though microscopic fermionic physics, and hence the definition of $\bar\rho_D$ and $\bar p_D$, is most naturally formulated in the emergent frame. The mismatch vanishes only in the trivial limit $\dot\phi\to 0$, where the two metrics coincide and the two ``clocks'' agree.

\subsection{Friedmann equations with fermionic backreaction}

The background dynamics are governed by the semiclassical Einstein equation already derived in Eq.~\eqref{107}, with the fermionic source understood as the $g$-frame tensor defined by the variational prescription of Sec.~\ref{sec:fermionic_backreaction} (Eq.~\eqref{96}). For the flat FLRW geometry in Eq.~\eqref{89}, the nontrivial components of the gravitational Einstein tensor $\mathcal G_{\mu\nu}\equiv G_{\mu\nu}[g]$ take their standard form \cite{Wald1984,Poisson2004}, leading to the usual pair of Friedmann equations.

Using the scalar background fluid variables summarized in Eq.~\eqref{116} and the emergent-to-gravitational map (Eqs.~\eqref{127}--\eqref{128}), the first Friedmann equation becomes
\begin{equation}
3H^2=\kappa\left(\rho_\phi+\rho_D\right)=\frac{\kappa}{\mathcal C}\left[V(\phi)+\bar\rho_D\right],
\label{130}
\end{equation}
where $\mathcal C(t)$ is defined in Eq.~\eqref{125}. 

The second Friedmann equation may be written as
\begin{equation}
2\dot H+3H^2=-\kappa\left(p_\phi+p_D\right)=\kappa\,\mathcal C\left[V(\phi)-\bar p_D\right].
\label{131}
\end{equation}

Subtracting the two equations yields the more transparent form
\ben
-2\dot H=\kappa\left[(\rho_\phi+p_\phi)+(\rho_D+p_D)\right]&\n=\kappa\left[\frac{V(\phi)\dot\phi^2}{\mathcal C}+\frac{\bar\rho_D}{\mathcal C}+\mathcal C\,\bar p_D\right],
\label{132}
\een
showing explicitly that $\dot H$ is controlled by the total enthalpy density. Note that Eqs.~\eqref{130}--\eqref{131} are written in terms of the gravitational Hubble rate $H\equiv\dot a/a$ (a $t$-derivative), because they follow from the Einstein tensor built from $g_{\mu\nu}$. One may equivalently rewrite them in terms of the emergent Hubble rate $\bar H$ using Eq.~\eqref{91} ($H=\mathcal C\,\bar H$), but this is only a change of time variable and does not alter which stress tensor sources the gravitational field equations.

Finally, the acceleration equation takes the standard form
\begin{equation}
\frac{\ddot a}{a}=-\frac{\kappa}{6}\left[\rho_\phi+3p_\phi+\rho_D+3p_D\right],
\label{133}
\end{equation}
so the condition for accelerated expansion ($\ddot a>0$) is equivalently
\begin{equation}
\rho_\phi+3p_\phi+\rho_D+3p_D<0.
\label{134}
\end{equation}
In other words, the fermions ``live'' on the emergent geometry: their notion of energy density and pressure, $(\bar\rho_D,\bar p_D)$, is defined with respect to the emergent proper time and the emergent comoving volume element associated with Eq.~\eqref{90}. Gravity, however, is governed by the Einstein equation for the gravitational metric $g_{\mu\nu}$, Eq.~\eqref{107}. What appears on the right-hand side of Eq.~\eqref{107} is therefore not the emergent-frame stress tensor itself, but its $g$-frame image $(\rho_D,p_D)$ obtained through the variational map (cf. Eq.~\eqref{96}). The condition for accelerated expansion, $\ddot a>0$, is a statement about the curvature of the gravitational FLRW metric and must consequently be evaluated using $(\rho_D,p_D)$, even though $(\bar\rho_D,\bar p_D)$ are the quantities most directly connected to the fermionic microphysics.\\

\subsection{Homogeneous Dirac equation in the emergent FLRW geometry}

We now specialize the covariant Dirac system derived in
Eqs.~(\ref{31})--(\ref{32}) to the homogeneous and isotropic emergent FLRW
geometry. In the background of Eq.~(\ref{90}) it is convenient to write the
emergent line element in lapse--scale-factor form,
$ d\bar s^2=-\mathcal C^{2}(t)dt^{2}+a^{2}(t)\delta_{ij}dx^{i}dx^{j}$,
where the emergent lapse (DBI factor) $\mathcal C(t)$ was defined in
Eq.~(\ref{125}). The associated emergent proper time satisfies
$d\bar t=\mathcal C\,dt$, and the corresponding expansion rate is
$\bar H\equiv \frac{1}{a}\frac{da}{d\bar t}$, as in Eq.~(\ref{91}).

A convenient diagonal tetrad for $\bar G_{\mu\nu}$ is
\begin{equation}
\bar e^a{}_\mu
=\operatorname{diag}(\mathcal C,a,a,a),
\qquad
\bar e_a{}^\mu
=\operatorname{diag}\left(\frac{1}{\mathcal C},
\frac{1}{a},\frac{1}{a},\frac{1}{a}\right),
\label{135}
\end{equation}
so the curved gamma matrices defined in Eq.~(\ref{15}) reduce to
\begin{equation}
\bar\gamma^0=\frac{1}{\mathcal C}\gamma^0,
\qquad
\bar\gamma^i=\frac{1}{a}\gamma^i,
\label{136}
\end{equation}
with the tangent-space Clifford algebra fixed in Sec.~\ref{sec:framework} (see
also Eq.~(\ref{16})).

With this tetrad, the emergent spin connection gives
\begin{equation}
\bar\gamma^\mu\bar\nabla_\mu
=
\frac{\gamma^0}{\mathcal C}\left(\partial_t+\frac{3}{2}\frac{\dot a}{a}\right)
+\frac{\gamma^i}{a}\partial_i
=\gamma^0\left(\partial_{\bar t}+\frac{3}{2}\bar H\right)+\frac{\gamma^i}{a}\partial_i,
\label{137}
\end{equation}
which makes explicit that the ``Hubble friction'' term is governed by the
emergent expansion rate $\bar H$ (Eq.~(\ref{91})).

For a homogeneous spinor, $\partial_i\psi=0$, the Dirac equation (\ref{31}) becomes
\begin{equation}
\frac{i\hbar\gamma^0}{\mathcal C}\left(\dot\psi+\frac{3H}{2}\psi\right)-m_{\rm eff}(\phi)\psi=0,
\label{138}
\end{equation}
or, equivalently, in emergent proper time,
\begin{equation}
 i\hbar\gamma^0\left(\frac{d\psi}{d\bar t}+\frac{3\bar H}{2}\,\psi\right)-m_{\rm eff}(\phi)\psi=0.
\label{139}
\end{equation}
Here $H\equiv \dot a/a$ is the gravitational-time Hubble parameter introduced in
Sec.~\ref{sec:framework}, related to $\bar H$ by Eq.~(\ref{91}).

The adjoint equation follows from Eq.~(\ref{32}). For a homogeneous state it reads
\begin{equation}
\frac{i\hbar}{\mathcal C}\left(\dot{\bar\psi}+\frac{3H}{2}\bar\psi\right)\gamma^0+m_{\rm eff}(\phi)\bar\psi=0.
\label{140}
\end{equation}

These two equations imply a simple dilution law for the scalar bilinear
\begin{equation}
S(t)\equiv\bar\psi\psi.
\label{141}
\end{equation}
Indeed, differentiating $S$ and using
Eqs.~\eqref{138} and
\eqref{140} shows that the mass terms cancel,
leaving
\begin{equation}
\dot S+3HS=0
\qquad\Leftrightarrow\qquad
\frac{dS}{d\bar t}+3\bar H S=0.
\label{142}
\end{equation}
Hence the comoving scalar density redshifts as
\begin{equation}
S(t)=\frac{S_0}{a^3(t)}.
\label{143}
\end{equation}

The same $a^{-3}$ scaling is the homogeneous limit of the covariant current
conservation law \eqref{35} for $J^\mu=\bar\psi\,\bar\gamma^\mu\psi$
(Eq.~(\ref{33})) \cite{Dirac1928,BirrellDavies1982,Wald1994}:
\begin{equation}
\bar\nabla_\mu J^\mu
=\frac{1}{\mathcal C a^3}\frac{d}{dt}\left(\mathcal C a^3J^0\right)=0\, \Rightarrow\qquad
\mathcal C a^3J^0=\text{constant}.
\label{144}
\end{equation}
For the normalized comoving density defined in Eq.~(\ref{36}), one has
$J^0=\mathcal N/\mathcal C$, so Eq.~\eqref{144} implies
$a^3\mathcal N=\text{constant}$ and hence $\mathcal N\propto a^{-3}$. This is
precisely the homogeneous/isotropic dilution law already obtained in
Eq.~(\ref{93}).

This result is the cosmological reduction of the emergent current conservation
law $\bar\nabla_\mu J^\mu=0$ (Eq.~(\ref{35})), which follows from the global
$U(1)$ symmetry of the Dirac action and remains valid for a time-dependent
effective mass $m_{\rm eff}(\phi)$ \cite{Dirac1928,BirrellDavies1982,Wald1994}.
The only new feature relative to the standard FLRW case is that the conserved
charge is naturally weighted by the emergent lapse/volume element,
$\sqrt{-\bar G}=\mathcal C a^3$, leading to the lapse-weighted conservation law
\eqref{144} in the disformal geometry \cite{Bekenstein1993,GarrigaMukhanov1999,Babichev2008}.

If the DBI field is inhomogeneous, $\phi=\phi(t,\mathbf{x})$, then $\mathcal C=\mathcal C(t,\mathbf{x})$ and generically $J^i\neq 0$, so spatial transport and gradients enter $\bar\nabla_\mu J^\mu=0$ and no simple $a^{-3}$ law need hold locally; we do not pursue that regime here.

\subsection{Classical homogeneous-spinor limit}

This subsection provides a simple ``dust'' benchmark for the coupled
DBI--fermion system: we take the Dirac field to be a \emph{classical},
spatially homogeneous configuration and evaluate its on-shell stress
tensor in the emergent geometry. The result makes transparent (i) what
part of the cosmological dynamics is already present at the classical
level, and (ii) which effects in later sections are genuinely
\emph{semiclassical} (i.e., properties of the renormalized quantum
expectation value rather than of a classical spinor field).

For a classical Dirac field propagating on the emergent metric $\bar G_{\mu\nu}$,
the on-shell symmetric Hilbert tensor is given in Eq.~\eqref{95} (see also
\cite{BirrellDavies1982,Wald1994}).
For a spatially homogeneous spinor, all spatial-derivative contributions
in $\bar\nabla_\mu\psi$ vanish. Using the homogeneous Dirac equations
\eqref{138} and \eqref{140}, the emergent-frame energy density and isotropic
pressure reduce to
\begin{equation}
\bar\rho_D=m_{\rm eff}(\phi)\,S,\qquad \bar p_D=0,
\label{145}
\end{equation}
with $S\equiv\bar\psi\psi$ as in Eq.~\eqref{141}. Equation
\eqref{145} is therefore the emergent-FLRW
statement that a homogeneous \emph{classical} Dirac field behaves as
pressureless matter.

To insert this into the gravitational Friedmann equations one must
convert emergent fluid variables to $g$-frame sources using the map
derived in Eqs.~\eqref{128}--\eqref{129}. Since $\bar p_D=0$ implies
$p_D=0$, and using the homogeneous dilution law $S=S_0/a^3$
(Eq.~\eqref{143}), we obtain
\begin{equation}
\rho_D(t)=\frac{\bar\rho_D}{\mathcal C}
=\frac{m_{\rm eff}(\phi)S_0}{a^3(t)\,\mathcal C(t)}
=\frac{m_{\rm eff}(\phi)S_0}{a^3(t)\,\sqrt{1-\dot\phi^2}},
\qquad p_D=0.
\label{146}
\end{equation}
The factor $\mathcal C^{-1}$ (with $\mathcal C$ defined in Eq.~\eqref{125})
is purely kinematical: it originates from the emergent-to-gravitational
conversion of the stress tensor. Physically, it reflects the fact that
``comoving fermion number'' dilutes as $a^{-3}$ with respect to the
emergent volume element, whereas the gravitational energy density is the
quantity that must be measured per unit \emph{gravitational} proper
volume.

Specializing the general Friedmann system (Eqs.~\eqref{130}--\eqref{132})
to the classical homogeneous-spinor limit, i.e. inserting
Eq.~\eqref{145} (so that $\bar p_D=0$ and
$\bar\rho_D=m_{\rm eff}S_0/a^3$), yields
\begin{equation}
3H^2
=\frac{\kappa}{\mathcal C}
\left[
V(\phi)+\frac{m_{\rm eff}(\phi)S_0}{a^3}
\right],
\label{147}
\end{equation}
\begin{equation}
2\dot H+3H^2=\kappa\,\mathcal C\,V(\phi),
\label{148}
\end{equation}
and, equivalently,
\begin{equation}
-2\dot H
=\frac{\kappa}{\mathcal C}
\left[
V(\phi)\dot\phi^2+\frac{m_{\rm eff}(\phi)S_0}{a^3}
\right].
\label{149}
\end{equation}

Finally, a caution is in order: a single homogeneous spinor configuration
is not automatically isotropic, so the off-diagonal Einstein constraints
must also be satisfied. Equations \eqref{145}
--\eqref{149} therefore apply either for spinor
configurations that obey the isotropy constraints, or for an effectively
isotropic fermionic ensemble.

\subsection{Homogeneous scalar source and the DBI field equation}

This subsection translates the general backreaction formula for the scalar
source into a form usable in the homogeneous FLRW system. Concretely, it
provides the explicit fermionic contribution to the DBI field equation in
terms of the emergent-frame fluid variables $\bar\rho_D$ and the Yukawa
bilinear $\langle\widehat{\bar\psi}\widehat\psi\rangle_{\rm ren}$. This step
is necessary because the scalar couples to the fermions in two distinct
ways: directly through the scalar-dependent mass $m_{\rm eff}(\phi)$
(Eq.~\eqref{22}), and indirectly through the $\phi$-dependence of the emergent
metric that enters the covariant derivative $\bar\nabla$.

We start from the general (covariant) scalar source derived in
Sec.~\ref{sec:fermionic_backreaction},
\begin{equation}
\mathcal J_\phi^{(D)}
=-\mathcal C\left[
 g_D\bar\psi\psi
 +\bar\nabla_\nu\!\left(\bar T_{(D)}^{\mu\nu}\,\nabla_\mu\phi\right)
\right],
\label{150}
\end{equation}
where $\mathcal C\equiv\sqrt{1-\dot\phi^2}$ is defined in Eq.~\eqref{125}.
For a homogeneous scalar, $\nabla_\mu\phi=(\dot\phi,0,0,0)$, and for an
isotropic emergent fermionic state the renormalized stress tensor takes the
perfect-fluid form of Eq.~\eqref{127}, implying
$\langle\widehat{\bar T}{}^{00}_{(D)}\rangle_{\rm ren}=\bar\rho_D/\mathcal C^2$
and $\langle\widehat{\bar T}{}^{0i}_{(D)}\rangle_{\rm ren}=0$.

It is convenient to define
\begin{equation}
A^\nu\equiv\left\langle\widehat{\bar T}{}^{\mu\nu}_{(D)}\right\rangle_{\rm ren}\nabla_\mu\phi,
\label{151}
\end{equation}
so that only $A^0$ is nonzero and is given by
$A^0=\bar\rho_D\dot\phi/\mathcal C^2$.
Using the standard FLRW divergence formula in the emergent geometry
(cf. Eq.~\eqref{144} and, e.g., \cite{Wald1984,Poisson2004}),
$\bar\nabla_\nu A^\nu=(\mathcal C a^3)^{-1}\partial_t(\mathcal C a^3 A^0)$,
one obtains the compact result
\begin{equation}
\bar\nabla_\nu A^\nu
=\frac{1}{\mathcal C a^3}\frac{d}{dt}
\left(\frac{a^3\bar\rho_D\dot\phi}{\mathcal C}\right).
\label{152}
\end{equation}
Substituting Eq.~\eqref{152} into
Eq.~\eqref{150} gives the renormalized homogeneous
fermionic source,
\begin{equation}
\left\langle\widehat{\mathcal J}_\phi^{(D)}\right\rangle_{\rm ren}
=-\mathcal C\,g_D\left\langle\widehat{\bar\psi}\widehat\psi\right\rangle_{\rm ren}
-\frac{1}{a^3}\frac{d}{dt}\left(\frac{a^3\bar\rho_D\dot\phi}{\mathcal C}\right),
\label{153}
\end{equation}
where $\bar\rho_D$ is the renormalized energy density measured by comoving
observers in the emergent geometry.

The homogeneous scalar field equation obtained from the total action (the
FLRW specialization of Eq.~\eqref{105}) is
\begin{equation}
\frac{1}{a^3}\frac{d}{dt}\left(a^3P_X\dot\phi\right)-P_\phi
=\left\langle\widehat{\mathcal J}_\phi^{(D)}\right\rangle_{\rm ren}.
\label{154}
\end{equation}
Specializing to the DBI choice $P(X,\phi)=-V(\phi)\sqrt{1-2X}$
(Eq.~\eqref{4}) and using $2X=\dot\phi^2$, we have
$P_X=V(\phi)/\mathcal C$ and $P_\phi=-V_{,\phi}\mathcal C$, hence
\begin{equation}
\frac{1}{a^3}\frac{d}{dt}\left(\frac{a^3V(\phi)\dot\phi}{\mathcal C}\right)
+V_{,\phi}\mathcal C
=\left\langle\widehat{\mathcal J}_\phi^{(D)}\right\rangle_{\rm ren}.
\label{155}
\end{equation}
Combining Eqs.~\eqref{155} and
\eqref{153} yields the coupled homogeneous
DBI-fermion equation,
\begin{align}
\frac{1}{a^3}\frac{d}{dt}\left(\frac{a^3V(\phi)\dot\phi}{\mathcal C}\right)
+V_{,\phi}\mathcal C
={}&-\mathcal C\,g_D\left\langle\widehat{\bar\psi}\widehat\psi\right\rangle_{\rm ren}
\nonumber\\
&-\frac{1}{a^3}\frac{d}{dt}\left(\frac{a^3\bar\rho_D\dot\phi}{\mathcal C}\right).
\label{156}
\end{align}
The first term on the right-hand side is the explicit Yukawa force coming
from $m_{\rm eff}(\phi)$, while the second term is an induced contribution
coming from the $\phi$-dependence of the emergent geometry (it vanishes only
when $\dot\phi\to 0$, so that $\mathcal C\to 1$ and the two metrics coincide).

In the homogeneous classical-spinor limit one may set
$\bar\rho_D=m_{\rm eff}(\phi)S$ (Eq.~\eqref{145})
and $\langle\widehat{\bar\psi}\widehat\psi\rangle_{\rm ren}\to S$, with
$S=S_0/a^3$ (Eq.~\eqref{143}). Using $\dot m_{\rm eff}=g_D\dot\phi$
from Eq.~\eqref{22}, Eq.~\eqref{156} can be recast
into the implicit form
\begin{equation}
\frac{1}{a^3}\frac{d}{dt}\left(\frac{a^3V\dot\phi}{\mathcal C}\right)
+V_{,\phi}\mathcal C
=-\frac{g_DS}{\mathcal C}-\frac{m_{\rm eff}(\phi)S}{\mathcal C^3}\,\ddot\phi.
\label{157}
\end{equation}
The appearance of $\ddot\phi$ on the right-hand side is the homogeneous
reflection of the fact that the fermions propagate on the emergent metric,
which itself depends on the scalar-field gradients.

\subsection{Energy exchange between the DBI scalar and fermions}

This subsection makes the backreaction interpretation of
Eq.~\eqref{156} explicit in terms of energy
transfer. It provides the continuity equations that are useful both for
physical interpretation (``who gives energy to whom'') and as consistency
checks when solving the coupled background system.

Because the scalar and Dirac sectors interact, only the \emph{total}
stress tensor is covariantly conserved with respect to the gravitational
metric (see, e.g., \cite{Wald1984,Poisson2004}),
\begin{equation}
\nabla^\mu\!
\left[T_{\mu\nu}^{(\phi)}+\left\langle\widehat T_{\mu\nu}^{(D,g)}\right\rangle_{\rm ren}\right]=0.
\label{158}
\end{equation}
For a homogeneous and isotropic background, the $\nu=0$ component reduces to
\begin{equation}
\dot\rho_\phi+3H(\rho_\phi+p_\phi)+\dot\rho_D+3H(\rho_D+p_D)=0,
\label{159}
\end{equation}
which is the standard FLRW energy-balance law for two interacting fluids.

Using the homogeneous scalar equation of motion (Eq.~\eqref{105}, or
equivalently Eq.~\eqref{156}), one can rewrite the
scalar contribution to Eq.~\eqref{159} as
\begin{equation}
\dot\rho_\phi+3H(\rho_\phi+p_\phi)
=-\left\langle\widehat{\mathcal J}_\phi^{(D)}\right\rangle_{\rm ren}\,\dot\phi,
\label{160}
\end{equation}
so that the fermionic sector satisfies the complementary equation
\begin{equation}
\dot\rho_D+3H(\rho_D+p_D)
=\left\langle\widehat{\mathcal J}_\phi^{(D)}\right\rangle_{\rm ren}\,\dot\phi.
\label{161}
\end{equation}
Equations \eqref{160}--\eqref{161}
show that the scalar-dependent mass and the $\phi$-dependence of the emergent
geometry mediate an exchange of energy between the DBI scalar and the
fermions, while preserving total conservation.

Finally, when the fermionic stress tensor is most naturally specified in the
emergent frame, it is convenient to rewrite
Eq.~\eqref{161} using the emergent-to-gravitational
map (Eqs.~\eqref{128}--\eqref{129}), i.e.
$\rho_D=\bar\rho_D/\mathcal C$ and $p_D=\mathcal C\,\bar p_D$, which yields
\begin{equation}
\frac{d}{dt}\left(\frac{\bar\rho_D}{\mathcal C}\right)
+3H\left(\frac{\bar\rho_D}{\mathcal C}+\mathcal C\,\bar p_D\right)
=\left\langle\widehat{\mathcal J}_\phi^{(D)}\right\rangle_{\rm ren}\,\dot\phi.
\label{162}
\end{equation}
This is the appropriate energy-balance equation for the fermionic sector
when its renormalized stress tensor is parameterized by the emergent-frame
fluid variables $\bar\rho_D$ and $\bar p_D$.

\subsection{Limiting cases and consistency checks}

The coupled background system admits several useful limits that provide
consistency checks.

\paragraph{Vanishing fermionic backreaction:}
Setting
$\bar\rho_D=\bar p_D=0$ and $\langle\widehat{\mathcal J}_\phi^{(D)}\rangle_{\rm ren}=0$
removes the fermionic sector. Equation~\eqref{130} then reduces to
$3H^2=\kappa V(\phi)/\mathcal C$, while the scalar equation
\eqref{156} becomes the standard homogeneous DBI equation,
\begin{equation}
\frac{1}{a^3}\frac{d}{dt}\left(\frac{a^3V\dot\phi}{\mathcal C}\right)+V_{,\phi}\,\mathcal C=0.
\label{163}
\end{equation}

\paragraph{Canonical (slow-velocity) limit:}
For $\dot\phi^2\ll1$, one has $\mathcal C\simeq 1-\dot\phi^2/2$ (cf.
Eq.~\eqref{125}), and the DBI Lagrangian approaches the canonical form,
$P=-V+(1/2)V\dot\phi^2+\mathcal O(\dot\phi^4)$. Consequently,
$\rho_\phi\simeq V+(1/2)V\dot\phi^2$ and
$p_\phi\simeq -V+(1/2)V\dot\phi^2$ (Eq.~\eqref{116}). In the strict
limit $\dot\phi\to 0$ one finds $\mathcal C\to 1$, so the emergent metric
approaches the gravitational metric (Eq.~\eqref{90}) and the frame map
implies $\rho_D\to\bar\rho_D$ and $p_D\to\bar p_D$
(Eqs.~\eqref{128}--\eqref{129}).

\paragraph{Constant scalar field:}
If $\dot\phi=0$ then $\mathcal C=1$ and the two metrics coincide
(Eq.~\eqref{90}). Equations~\eqref{130} and \eqref{131} reduce to
$3H^2=\kappa\,[V(\phi)+\bar\rho_D]$ and
$2\dot H+3H^2=\kappa\,[V(\phi)-\bar p_D]$, respectively. However, the
constant-$\phi$ configuration is a solution only if the scalar equation
\eqref{108} is also satisfied, which requires
\begin{equation}
V_{,\phi}=\left\langle\widehat{\mathcal J}_\phi^{(D)}\right\rangle_{\rm ren}.
\label{164}
\end{equation}
Hence, in the presence of fermionic backreaction, $\dot\phi=0$ is not
automatic but must be supported by the renormalized source.\\

\section{Gravitational focusing and singularity avoidance}
\label{sec:gravitational_focusing}

This section is essential because the standard routes to cosmological singularities are, at their core, focusing statements: under suitable energy/curvature conditions, timelike congruences develop caustics, and (with additional global assumptions) spacetime becomes geodesically incomplete \cite{Raychaudhuri1955,HawkingEllis1973,Wald1984}. In our DBI setting the matter flow singled out by the fermions is the Dirac-current congruence (constructed in Sec.~\ref{sec:Dirac_dynamics}), which is normalized and transported with respect to the \emph{emergent} metric $\bar G_{\mu\nu}$ rather than the gravitational metric $g_{\mu\nu}$. Singularity avoidance (e.g., a bounce) therefore hinges on whether the emergent congruence focuses or instead defocuses due to DBI/fermionic effects.

We combine the generalized Raychaudhuri identity derived in Sec.~\ref{sec:generalized_raychaudhuri} (Eq.~\eqref{75}) with the homogeneous cosmological reduction in Sec.~\ref{sec:cosmological_reduction}, keeping the roles of $g_{\mu\nu}$ (Einstein dynamics) and $\bar G_{\mu\nu}$ (fermion propagation) distinct.

\subsection{Focusing of the Dirac-current congruence}

Whenever $J^\mu$ is nonzero and timelike with respect to $\bar G_{\mu\nu}$, we work with the normalized Dirac-current velocity field $u^\mu$ and density $\mathcal N$ defined in Sec.~\ref{sec:Dirac_dynamics}, Eqs.~\eqref{36}--\eqref{38}.
The kinematics entering Raychaudhuri's equation are the expansion $\theta\equiv\bar\nabla_\mu u^\mu$, the acceleration $a^\mu\equiv u^\nu\bar\nabla_\nu u^\mu$, and the along-flow derivative $\dot\theta\equiv u^\mu\bar\nabla_\mu\theta$.

The exact evolution of $\theta$ is fixed by geometry through Eq.~\eqref{75}. The interpretation is straightforward: shear always contributes to focusing ($\sigma_{\mu\nu}\sigma^{\mu\nu}\ge 0$), vorticity counteracts it, and the two model-sensitive channels are the emergent Ricci contraction $\bar R_{\mu\nu}u^\mu u^\nu$ and the nongeodesic term $\bar\nabla_\mu a^\mu$. In particular, whenever the Dirac-current flow is nongeodesic in $\bar G_{\mu\nu}$ (for instance due to a spacetime-dependent $m_{\rm eff}$, whose effect enters precisely through $\bar\nabla_\mu a^\mu$; cf.~Eqs.~\eqref{78}--\eqref{79}), the acceleration-divergence term can compete with curvature-induced focusing and may lead to local defocusing.

In the geodesic, hypersurface-orthogonal limit ($a^\mu=0$ and $\omega_{\mu\nu}=0$), Eq.~\eqref{75} reduces to Eq.~\eqref{76}. If, in addition, the emergent timelike convergence condition $\bar R_{\mu\nu}u^\mu u^\nu\ge 0$ holds, then $\dot\theta\le -(1/3)\theta^2$, and an initially converging bundle ($\theta_0<0$) reaches a caustic within proper time $\tau-\tau_0\le 3/|\theta_0|$.

Finally, caustic formation for this particular congruence is a local statement in the emergent geometry and does not, by itself, prove curvature blow-up or geodesic incompleteness of $(\mathcal M,g_{\mu\nu})$. Establishing (or avoiding) a cosmological singularity therefore requires combining the congruence analysis with the global background evolution, to which we turn next.

\subsection{Emergent curvature in the homogeneous cosmological background}

This subsection is essential because it converts the focusing term $\bar R_{\mu\nu}u^\mu u^\nu$ in Raychaudhuri's equation into explicit background quantities. This makes it possible to decide, in a homogeneous cosmology, whether the emergent Dirac-current congruence is driven toward focusing or defocusing, and to check regularity of the emergent geometry using curvature invariants.

We work with the spatially flat FLRW gravitational background and homogeneous DBI scalar introduced in Sec.~\ref{sec:cosmological_reduction}; see Eq.~(\ref{89}). The associated emergent line element is Eq.~(\ref{90}), with lapse $\mathcal C(t)$ given already in Eq.~\eqref{125}. In particular, $d\bar t=\mathcal C\,dt$ and the emergent Hubble rate satisfies Eq.~(\ref{91}), i.e. $\bar H=H/\mathcal C$.

For the comoving, normalized congruence, one has $\sigma_{\mu\nu}=\omega_{\mu\nu}=0$ and $a^\mu=0$, while the expansion is $\theta=3\bar H$ (Eq.~(\ref{92})). The only nontrivial input to the focusing condition is therefore the emergent Ricci contraction. Using the standard spatially flat FLRW identity (see, e.g., Refs.~\cite{Wald1984,Poisson2004}),
\begin{equation}
\bar R_{\mu\nu}u^\mu u^\nu=-3\left(\frac{d\bar H}{d\bar t}+\bar H^2\right),
\label{165}
\end{equation}
and the chain rule $d/d\bar t=(1/\mathcal C)\,d/dt$ together with $\bar H=H/\mathcal C$, we obtain
\begin{equation}
\frac{d\bar H}{d\bar t}=\frac{1}{\mathcal C}\frac{d}{dt}\left(\frac{H}{\mathcal C}\right)=\frac{\dot H}{\mathcal C^2}-\frac{H\dot{\mathcal C}}{\mathcal C^3},
\label{166}
\end{equation}
so that
\begin{equation}
\bar R_{\mu\nu}u^\mu u^\nu
=-\frac{3}{\mathcal C^2}\left(\dot H+H^2-\frac{H\dot{\mathcal C}}{\mathcal C}\right).
\label{167}
\end{equation}

For later regularity checks it is also useful to record the emergent Ricci scalar ($\bar{R}$) and Kretschmann invariant ($\bar{K}$) for the same background. Using the standard spatially flat FLRW relations (again, see Refs.~\cite{Wald1984,Poisson2004}) $\bar R=6\big(d\bar H/d\bar t+2\bar H^2\big)$ and $\bar K=12\big[\big(d\bar H/d\bar t+\bar H^2\big)^2+\bar H^4\big]$, one finds
\begin{equation}
\bar R
=\frac{6}{\mathcal C^2}\left(\dot H+2H^2-\frac{H\dot{\mathcal C}}{\mathcal C}\right),
\label{168}
\end{equation}
\begin{equation}
\bar K
=\frac{12}{\mathcal C^4}\left[\left(\dot H+H^2-\frac{H\dot{\mathcal C}}{\mathcal C}\right)^2+H^4\right].
\label{169}
\end{equation}
Equations~\eqref{167}--\eqref{169} are the curvature inputs we will use to diagnose focusing/defocusing and the absence (or presence) of emergent curvature blow-up.\\

\subsection{Gravitational and emergent curvature contributions}

In Raychaudhuri's equation the focusing/defocusing term is controlled by the curvature contraction $\bar R_{\mu\nu}u^\mu u^\nu$ built from the \emph{emergent} metric $\bar G_{\mu\nu}$, whereas the semiclassical Einstein equations determine the curvature of the \emph{gravitational} metric $g_{\mu\nu}$. The purpose of this subsection is to relate these two quantities cleanly, without mixing the two geometries.

\paragraph{Gravitational contribution:}
The field equation for $g_{\mu\nu}$ was obtained in Sec.~\ref{sec:fermionic_backreaction}, Eq.~(\ref{97}). Using the identity $G_{\mu\nu}[g]=R_{\mu\nu}[g]-\tfrac12 g_{\mu\nu}R[g]$ and taking the trace in the standard way \cite{Wald1984,Poisson2004}, one may solve for the gravitational Ricci tensor in terms of the total stress tensor. Writing the traces as $T^{(\phi)}\equiv g^{\mu\nu}T_{\mu\nu}^{(\phi)}$ and $T^{(D,g)}\equiv g^{\mu\nu}T_{\mu\nu}^{(D,g)}$, this gives
\begin{equation}
R_{\mu\nu}
=\kappa\left[
T_{\mu\nu}^{(\phi)}+T_{\mu\nu}^{(D,g)}-
\frac{1}{2}g_{\mu\nu}\left(T^{(\phi)}+T^{(D,g)}\right)
\right].
\label{170}
\end{equation}
Equation~\eqref{170} isolates the contribution to $R_{\mu\nu}[g]$ coming from (i) the DBI scalar sector and (ii) the fermionic source that couples to $g_{\mu\nu}$.

\paragraph{Emergent (DBI-induced) geometric contribution:}
The emergent Levi-Civita connection $\bar\Gamma^\rho{}_{\mu\nu}$ differs from the gravitational one $\Gamma^\rho{}_{\mu\nu}$ by the difference tensor $C^\rho{}_{\mu\nu}$. We introduced this decomposition already in Eqs.~(\ref{63})--(\ref{64}), where $C^\rho{}_{\mu\nu}$ is built from $\nabla_\lambda\bar G_{\mu\nu}$ with $\nabla$ the covariant derivative compatible with $g_{\mu\nu}$ \cite{Wald1984,Poisson2004}.

The resulting relation between the Ricci tensors (and its contraction along the congruence) was derived earlier in Eqs.~(\ref{87})--(\ref{88}) \cite{Wald1984,Poisson2004}. We will use the contracted form, Eq.~(\ref{88}), to express the focusing curvature $\bar R_{\mu\nu}u^\mu u^\nu$ as the gravitational piece $R_{\mu\nu}u^\mu u^\nu$ plus DBI-induced geometric corrections controlled by $C^\rho{}_{\mu\nu}$. The gravitational piece is in turn fixed by matter through Eq.~\eqref{170}.

Substituting Eq.~\eqref{170} into Eq.~(\ref{88}) leads to the useful decomposition
\begin{align}
\bar R_{\mu\nu}u^\mu u^\nu
={}&\kappa\left[T_{\mu\nu}^{(\phi)}+T_{\mu\nu}^{(D,g)}\right]u^\mu u^\nu
\nonumber\\
&-\frac{\kappa}{2}\left(T^{(\phi)}+T^{(D,g)}\right)\,g_{\mu\nu}u^\mu u^\nu
\nonumber\\
&+\Delta_{\mu\nu}^{(C)}u^\mu u^\nu,
\label{171}
\end{align}
where we defined
\begin{align}
\Delta_{\mu\nu}^{(C)}
\equiv{}&\nabla_\rho C^\rho{}_{\nu\mu}-\nabla_\nu C^\rho{}_{\rho\mu}
\nonumber\\
&+C^\rho{}_{\rho\lambda}C^\lambda{}_{\nu\mu}-C^\rho{}_{\nu\lambda}C^\lambda{}_{\rho\mu}.
\label{172}
\end{align}
Because $u^\mu$ is unit with respect to $\bar G_{\mu\nu}$ rather than $g_{\mu\nu}$, the factor $g_{\mu\nu}u^\mu u^\nu$ appearing in Eq.~\eqref{171} is \emph{not} fixed to $-1$ and must be kept explicit.

Equation~\eqref{171} makes the physics transparent: focusing is driven by (i) the matter sources that curve $g_{\mu\nu}$ and (ii) an additional, purely geometric contribution $\Delta^{(C)}_{\mu\nu}$ that measures the mismatch between the emergent and gravitational connections induced by the DBI background.

\subsection{Focusing equation in the homogeneous background}

In an exactly homogeneous and isotropic emergent FLRW geometry, the comoving current congruence has vanishing shear, vorticity, and acceleration, while its expansion is fixed purely by the emergent Hubble rate: $\sigma_{\mu\nu}=\omega_{\mu\nu}=0$, $a^\mu=0$, and $\theta=3\bar H$ (Eq.~(\ref{92})). Since $\bar H=H/\mathcal C$ (Eq.~(\ref{91})) with $\mathcal C(t)=\sqrt{1-\dot\phi^2}$ (Eq.~\eqref{125}), this is equivalent to $\theta=3H/\mathcal C$.

Raychaudhuri's equation for the emergent congruence is Eq.~\eqref{86} \cite{Wald1984,Poisson2004}. In the present FLRW limit, inserting $\theta=3\bar H$ together with the standard emergent curvature identity Eq.~(\ref{165}) (or equivalently Eq.~(\ref{167})) collapses Raychaudhuri's equation to an identity, as it must: in a maximally symmetric background it carries no independent dynamical content beyond the geometry.

\paragraph{Emergent Ricci convergence in terms of background sources:}
For later use it is convenient to rewrite the focusing curvature $\bar R_{\mu\nu}u^\mu u^\nu$ in terms of the homogeneous matter variables. Starting from the geometric expression Eq.~(\ref{167}), one eliminates $H^2$ and $\dot H$ using the Friedmann equations derived in Sec.~\ref{sec:cosmological_reduction}, Eqs.~(\ref{130})--(\ref{131}) \cite{Wald1984,Poisson2004}. In particular, combining Eqs.~(\ref{130}) and (\ref{131}) gives
\begin{equation}
-2\dot H=\frac{\kappa}{\mathcal C}\Big[V(\phi)\dot\phi^2+\bar\rho_D+\mathcal C^2\bar p_D\Big],
\label{173}
\end{equation}
while Eq.~(\ref{130}) yields $3H^2=\kappa\,\big[V(\phi)+\bar\rho_D\big]/\mathcal C$.
Substituting these into Eq.~(\ref{167}) gives the emergent timelike Ricci convergence scalar in source form,
\begin{equation}
\bar R_{\mu\nu}u^\mu u^\nu
=\frac{\kappa}{2\mathcal C^3}\Big[V(\phi)\big(3\dot\phi^2-2\big)+\bar\rho_D+3\mathcal C^2\bar p_D\Big]
+\frac{3H\dot{\mathcal C}}{\mathcal C^3}.
\label{174}
\end{equation}
The first bracketed term is the ``matter'' contribution (DBI scalar plus fermionic fluid variables in the emergent frame), while the last term is a purely kinematical correction reflecting the time dependence of the disformal lapse $\mathcal C(t)$, i.e. the fact that the emergent and gravitational clocks do not coincide.

If preferred, $\dot{\mathcal C}$ can be rewritten in terms of the scalar acceleration by differentiating the definition of $\mathcal C$ in Eq.~\eqref{125}.
\begin{equation}
\dot{\mathcal C}=-\frac{\dot\phi\ddot\phi}{\mathcal C},
\label{175}
\end{equation}
so that the last term in Eq.~\eqref{174} becomes $-3H\dot\phi\ddot\phi/\mathcal C^4$. The quantity $\ddot\phi$ is fixed by the coupled scalar equation of motion obtained in Sec.~\ref{sec:cosmological_reduction}, so the DBI-induced contribution to focusing is dynamically tied to the fermionic backreaction.\\

\subsection{Conditions for a cosmological bounce}

We now ask whether the gravitational FLRW spacetime can undergo a \emph{regular} (nonsingular) bounce. In a spatially flat FLRW universe, a bounce at $t=t_b$ means that the scale factor reaches a finite, nonzero minimum. Equivalently, the Hubble rate must vanish and increase through the bounce,
\begin{equation}
H(t_b)=0,\qquad \dot H(t_b)>0,\qquad 0<a(t_b)<\infty,
\label{176}
\end{equation}
so that the universe transitions from contraction ($H<0$) to expansion ($H>0$) with finite geometry (see, e.g., Refs.~\cite{NovelloBergliaffa2008,Cai2014,BrandenbergerPeter2017}).

The background constraints follow directly from the Friedmann system derived in Sec.~\ref{sec:cosmological_reduction}. Evaluating the first Friedmann equation, Eq.~\eqref{130}, at the bounce ($H_b=0$) yields
\begin{equation}
\bar\rho_{D}(t_b)=-V(\phi_b),
\label{177}
\end{equation}
where $\phi_b\equiv\phi(t_b)$. Thus, in our model the emergent-frame fermionic energy density must cancel the DBI potential energy at the turning point of $a(t)$.

Next, the second Friedmann equation, Eq.~\eqref{131}, implies at $H_b=0$
\begin{equation}
\dot H_b=\frac{\kappa\,\mathcal C_b}{2}\left[V_b-\bar p_{D,b}\right],
\label{178}
\end{equation}
with $\mathcal C_b\equiv\mathcal C(t_b)>0$ (cf.~Eq.~\eqref{125}). The bounce condition $\dot H_b>0$ therefore requires
\begin{equation}
\bar p_{D,b}<V_b.
\label{179}
\end{equation}

Equations~\eqref{177} and \eqref{179} are the necessary background conditions for a flat FLRW bounce in the present semiclassical system, to be supplemented by the scalar field equation and the fermionic evolution equation.

Finally, to connect with the concrete choice used in our applications, take a quadratic DBI potential
$V(\phi)=\tfrac12 m^2\phi^2$ (with $m^2>0$), so that $V(\phi)\ge 0$ for real $\phi$. In this case, the branch $V_b<0$ is excluded, and Eq.~\eqref{177} reduces to a definite requirement at the bounce, $\bar\rho_{D,b}=-V_b\le 0,$ with $\bar\rho_{D,b}<0$ unless $\phi_b=0$ (in which case $V_b=0$ and the fermionic contribution must vanish at the turning point). Physically, the Friedmann constraint at $H_b=0$ forces an exact cancellation between the positive potential energy stored in the DBI sector and the renormalized fermionic energy density in the emergent frame. This is precisely the type of cancellation that is impossible for classical, positive-energy perfect fluids in GR, but can occur in semiclassical gravity because renormalized stress tensors can violate the classical energy conditions (see, e.g., Refs.~\cite{BirrellDavies1982,Wald1994}).

However, such negative contributions are not arbitrary: quantum energy inequalities bound the magnitude and duration of negative energy densities for physically admissible states \cite{Ford1991,Fewster2012}. Therefore, in our quadratic-potential case, one must verify that the chosen quantum state and renormalization prescription yield renormalized emergent-frame expectation values satisfying \emph{simultaneously} at $t=t_b$
\begin{equation}
\bar\rho_{D,b}=-V_b=-\tfrac12 m^2\phi_b^2,\qquad \bar p_{D,b}<V_b=\tfrac12 m^2\phi_b^2,
\label{180}
\end{equation}
i.e., by an explicit computation of $\bar\rho_D$ and $\bar p_D$ in that state. Note that this cannot be decided from the classical homogeneous-spinor benchmark (Eq.~\eqref{145}), for which $\bar p_D=0$ and $\bar\rho_D=m_{\rm eff}S$; a bounce with $V_b>0$ then requires a genuinely semiclassical (state-dependent) negative renormalized energy density rather than the classical dust behavior \cite{BirrellDavies1982,Wald1994}.

\subsection{Null-energy condition and defocusing}

A convenient way to phrase the bounce requirement is in terms of the \emph{effective} null-energy condition (NEC) seen by the gravitational metric $g_{\mu\nu}$. In a flat FLRW background, the quantity that controls $\dot H$ is the total enthalpy density $\rho_{\rm tot}+p_{\rm tot}$, where $\rho_{\rm tot}=\rho_\phi+\rho_D,\quad p_{\rm tot}=p_\phi+p_D.$ Combining the emergent-to-gravitational map (Eqs.~\eqref{128}--\eqref{129}) with the DBI background fluid variables (Eq.~\eqref{116}), one may write the total enthalpy directly as
\begin{equation}
\rho_{\rm tot}+p_{\rm tot}
=\frac{1}{\mathcal C}\Big[V(\phi)\dot\phi^2+\bar\rho_D+\mathcal C^2\bar p_D\Big],
\label{181}
\end{equation}
where $\mathcal C>0$ (Eq.~\eqref{125}). Equation~\eqref{181} is equivalent to the ``enthalpy form'' of the Friedmann system already given in Eq.~\eqref{132}.

Using Eq.~\eqref{132}, the second Friedmann equation can be written in the standard FLRW form \cite{Wald1984,Wienberg,HawkingEllis1973}
\begin{equation}
\dot H=-\frac{\kappa}{2}\,\big(\rho_{\rm tot}+p_{\rm tot}\big).
\label{182}
\end{equation}
Therefore, a gravitational bounce with $\dot H_b>0$ necessarily requires
\begin{equation}
\big(\rho_{\rm tot}+p_{\rm tot}\big)_b<0,
\label{183}
\end{equation}
i.e., a violation of the \emph{effective} NEC for the total gravitational source.

At the bounce, $H_b=0$ and Eq.~\eqref{177} enforces $\bar\rho_{D,b}=-V_b$, so Eq.~\eqref{181} reduces to
\begin{equation}
\big(\rho_{\rm tot}+p_{\rm tot}\big)_b=\mathcal C_b\,(\bar p_{D,b}-V_b),
\label{184}
\end{equation}
which is exactly the pressure condition $\bar p_{D,b}<V_b$ obtained in the previous subsection.

Finally, it is worth emphasizing what this statement does \emph{not} imply. The NEC condition above refers to the sources in the Einstein equation for the \emph{gravitational} metric $g_{\mu\nu}$. By contrast, focusing/defocusing of fermionic worldlines in the emergent geometry is governed by the emergent timelike convergence term $\bar R_{\mu\nu}u^\mu u^\nu$ (and, in our setup, receives additional contributions from the DBI-induced connection structure). Consequently, a violation of the gravitational NEC at the bounce does not, by itself, fix the sign of the emergent Ricci contraction at all times.

\subsection{Emergent focusing at the bounce}

Because the emergent and gravitational clocks are related by $d\bar t=\mathcal C\,dt$ (Eq.~\eqref{125}), the corresponding Hubble rates satisfy $\bar H=H/\mathcal C$ (Eq.~\eqref{91}). Hence, $H_b=0$ immediately implies
\begin{equation}
\bar H_b=0,
\label{185}
\end{equation}
and the comoving emergent expansion $\theta=3\bar H$ (Eq.~\eqref{92}) also vanishes at the bounce $\theta_b=0.$

Differentiating Eq.~\eqref{91} and evaluating at $H_b=0$ gives
\begin{equation}
\left.\frac{d\bar H}{d\bar t}\right|_b=\frac{\dot H_b}{\mathcal C_b^2}.
\label{186}
\end{equation}
Therefore a regular gravitational bounce ($\dot H_b>0$) is also a local minimum of $a$ with respect to the emergent proper time.

Since $\theta=3\bar H$, it follows that
\begin{equation}
\dot\theta_b=\frac{3\dot H_b}{\mathcal C_b^2}>0.
\label{187}
\end{equation}
For the homogeneous and isotropic comoving congruence ($\sigma_{\mu\nu}=\omega_{\mu\nu}=a^\mu=0$), Raychaudhuri's equation (Eq.~\eqref{86}) then yields \cite{Raychaudhuri1955,HawkingEllis1973,Wald1984}
\begin{equation}
\bar R_{\mu\nu}u^\mu u^\nu\big|_b=-\dot\theta_b=-\frac{3\dot H_b}{\mathcal C_b^2}<0,
\label{188}
\end{equation}
Equation~(\ref{188}) shows that a regular gravitational bounce implies local \emph{defocusing} of the comoving congruence in the emergent geometry. At $t=t_b$ one has $\theta_b=0$ and, by FLRW symmetry, $\sigma_{\mu\nu}=\omega_{\mu\nu}=a^\mu=0$, so Raychaudhuri's equation reduces to $\dot\theta_b=-\bar R_{\mu\nu}u^\mu u^\nu|_b$. Since a bounce requires $\dot H_b>0$, Eq.~(\ref{187}) gives $\dot\theta_b>0$ and therefore $\bar R_{\mu\nu}u^\mu u^\nu|_b<0$. Geometrically, neighboring emergent-comoving worldlines are driven apart at the bounce rather than focused together.

Using the bounce relation for $\dot H_b$ (Eq.~\eqref{178}), Eq.~(\ref{188}) can be written directly in terms of sources as
\begin{equation}
\bar R_{\mu\nu}u^\mu u^\nu\big|_b=-\frac{3\kappa}{2\mathcal C_b}\left[V_b-\bar p_{D,b}\right].
\label{189}
\end{equation}
Equation~(\ref{189}) makes explicit that, in the present model, defocusing at the bounce is controlled by the competition between the DBI potential energy $V_b$ and the emergent-frame fermionic pressure $\bar p_{D,b}$: the inequality $\bar p_{D,b}<V_b$ that yields $\dot H_b>0$ is precisely what makes the right-hand side negative.

\subsection{Regularity of curvature invariants at the bounce}

A nonsingular bounce requires not only $a_b\in(0,\infty)$ and $\dot H_b>0$, but also finite curvature invariants. For the gravitational FLRW metric one has the standard relations $R=6(\dot H+2H^2)$ and $K\equiv R_{\mu\nu\rho\sigma}R^{\mu\nu\rho\sigma}=12\big[(\dot H+H^2)^2+H^4\big]$ \cite{Wald1984,Poisson2004}. Evaluated at $H_b=0$ this gives $R_b=6\dot H_b,$ $K_b=12\dot H_b^2,$ so gravitational regularity at the bounce requires $|\dot H_b|<\infty$.

In the emergent geometry, the same invariants inherit additional factors of the DBI lapse $\mathcal C$ (Eqs.~\eqref{168} and \eqref{169}), so at $t=t_b$,
\begin{equation}
\bar R_b=\frac{6\dot H_b}{\mathcal C_b^2},
\label{190}
\end{equation}
\begin{equation}
\bar K_b=\frac{12\dot H_b^2}{\mathcal C_b^4}.
\label{191}
\end{equation}
Thus, finite curvature in the gravitational frame does not automatically guarantee finite curvature in the emergent frame: one must also stay away from the DBI ``limiting speed'' where $\mathcal C\to 0$.

A minimal set of regularity requirements at the bounce is therefore
\begin{equation}
0<a_b<\infty,\qquad |\dot H_b|<\infty,\qquad 0<\mathcal C_b<\infty,
\label{192}
\end{equation}
with $\mathcal C_b^2=1-\dot\phi_b^2$ (Eq.~\eqref{125}). In particular, the limiting value $\dot\phi_b^2\to 1$ drives $\sqrt{-\bar G}=\mathcal C\,a^3\to 0$ and renders the emergent metric degenerate. For discussing a finite interval around the bounce it is convenient to assume the stronger bound
\begin{equation}
\mathcal C(t)\ge \mathcal C_{\min}>0,
\label{193}
\end{equation}
which, together with bounded $H$ and $\dot H$, ensures that both sets of invariants remain controlled.

\subsection{Local expansion around the bounce}

Near $t=t_b$ the scale factor admits a Taylor expansion. Using $H_b=0$ and $\ddot a_b/a_b=\dot H_b$ (from $H\equiv \dot a/a$), one finds
\begin{equation}
a(t)=a_b\left[1+\frac{\dot H_b}{2}(t-t_b)^2+\mathcal O\big((t-t_b)^3\big)\right],
\label{194}
\end{equation}
so $\dot H_b>0$ indeed corresponds to a local minimum. The leading behavior of the Hubble rates is then
\begin{equation}
H(t)=\dot H_b(t-t_b)+\mathcal O\big((t-t_b)^2\big),
\label{195}
\end{equation}
\begin{equation}
\bar H(t)=\frac{\dot H_b}{\mathcal C_b}(t-t_b)+\mathcal O\big((t-t_b)^2\big),
\label{196}
\end{equation}
assuming $\mathcal C(t)$ is smooth and nonvanishing at $t_b$. Equivalently, in emergent proper time $\bar t$ (Eq.~\eqref{125}),
\begin{equation}
a(\bar t)=a_b\left[1+\frac{\dot H_b}{2\mathcal C_b^2}(\bar t-\bar t_b)^2+\mathcal O\big((\bar t-\bar t_b)^3\big)\right],
\label{197}
\end{equation}
confirming that a regular gravitational bounce with $\mathcal C_b>0$ is also a local bounce in the emergent clock.

\subsection{Fermionic contribution to the bounce conditions}

The bounce constraints derived above can be stated directly in terms of the renormalized emergent-frame fermionic fluid variables. At $t=t_b$, Eq.~\eqref{177} fixes the required energy density, $\bar\rho_{D,b}=-V_b$, while Eqs.~\eqref{178}--\eqref{179} show that the sign of $\dot H_b$ is controlled by the difference $V_b-\bar p_{D,b}$. Thus, fermionic backreaction does not by itself guarantee a bounce: the renormalized pair $(\bar\rho_D,\bar p_D)$ must satisfy the bounce equalities/inequalities in the chosen state.

This is already visible in the classical homogeneous-spinor benchmark (Eq.~\eqref{145}), where $\bar p_D=0$ and $\bar\rho_D=m_{\rm eff}S$ so that, for $V_b>0$, one would need $m_{\rm eff}(\phi_b)S_b=-V_b$. Whether such a classical configuration exists depends on the allowed bilinear $S$ and on the isotropy constraints discussed in Sec.~\ref{sec:cosmological_reduction}.

For a general quantum state, however, $\bar\rho_D$ and $\bar p_D$ are renormalized expectation values and can differ qualitatively from the classical dust form due to vacuum polarization and particle production \cite{BirrellDavies1982,Wald1994}. In the homogeneous background they may be defined as
\begin{equation}
\bar\rho_D=\frac{\langle\widehat{\bar T}^{(D)}_{00}\rangle_{\rm ren}}{\mathcal C^2},
\qquad
\bar p_D=\frac{\delta^{ij}\langle\widehat{\bar T}^{(D)}_{ij}\rangle_{\rm ren}}{3a^2},
\label{198}
\end{equation}
and demonstrating a bounce requires evaluating these quantities for a specified quantum state and renormalization prescription.

\subsection{Spin-curvature contribution to gravitational focusing}

We briefly comment on how fermionic spin can enter focusing beyond the homogeneous-fluid description. The exact Raychaudhuri equation derived in Sec.~\ref{sec:generalized_raychaudhuri} governs the expansion of the normalized Dirac-current congruence. By contrast, the Mathisson--Papapetrou--Dixon (MPD) approximation describes the motion of a localized semiclassical wave packet and introduces an explicit spin--curvature force \cite{Mathisson1937,Papapetrou1951,Dixon1970}.

At pole--dipole order and to leading order in the spin, the MPD dynamics imply that the centroid acceleration can be written as a spin-independent piece sourced by gradients of the effective mass and a spin--curvature correction (Eqs.~(\ref{81}) and (\ref{80})). For focusing, what matters is not the force itself but how it varies across neighboring worldlines: the relevant contribution to Raychaudhuri's equation enters through the divergence $\bar\nabla_\mu a^\mu$, with the spin-dependent part given in Eq.~(\ref{84}). Since $\mathscr S^{\mu\nu}=\mathcal O(\hbar)$ for a spin-$\tfrac12$ packet, this term represents a genuine semiclassical correction whose sign depends on the packet polarization and the local curvature structure (see Eq.~\eqref{85} for the expanded form).

The sign of $\bar\nabla_\mu a_{\rm spin}^\mu$ is not fixed, so spin can either enhance or reduce focusing depending on curvature gradients, spin transport, and the packet's polarization and motion. In an exactly homogeneous and isotropic quantum state there is no preferred spatial spin direction, so any net spin polarization must vanish (or be arranged into an isotropic ensemble). For this reason the homogeneous background equations used above do not contain an independent spin--curvature term; spin effects require perturbations or a localized wave-packet treatment.

\subsection{Conditions for singularity avoidance}

A local bounce ($H_b=0$ and $\dot H_b>0$) is only a local statement. To claim singularity avoidance one must check that the full solution remains regular on the time interval of interest (and, for completeness, address global causal geodesics) \cite{HawkingEllis1973,Wald1984}.
As a convenient sufficient condition, we impose a uniform lower bound on the DBI lapse $\mathcal C(t)$ (Eq.~\eqref{125}) as in $\mathcal C(t)\ge \mathcal C_{\min}>0$ (Eq. \eqref{193}).

In practice, the minimal requirements are:
(i) $a(t)$ stays finite and positive; 
(ii) the gravitational FLRW invariants remain finite (equivalently, $H$ and $\dot H$ remain bounded) \cite{Wald1984,Poisson2004};
(iii) the emergent geometry stays Lorentzian and nondegenerate, enforced by the DBI lapse bound in Eq.~\eqref{193}. This excludes the limiting-speed regime $\mathcal C\to 0$ where $\sqrt{-\bar G}=\mathcal C\,a^3$ vanishes;
(iv) the emergent curvature invariants remain finite, which can be monitored directly using Eqs.~\eqref{168}--\eqref{169};
(v) the emergent proper time
\begin{equation}
\bar t(t)=\int^t \mathcal C(t')\,dt'
\label{199}
\end{equation}
remains well-behaved over the interval; and
(vi) the renormalized fermionic expectation values entering the semiclassical equations remain finite,
\begin{equation}
\left|\langle\widehat T_{\mu\nu}^{(D,g)}\rangle_{\rm ren}\right|<\infty,
\qquad
\left|\langle\widehat{\bar\psi}\widehat\psi\rangle_{\rm ren}\right|<\infty.
\label{200}
\end{equation}

\subsection{Comparison of the classical DBI and fermionically backreacted regimes}

It is useful to contrast two limits.

\paragraph{ DBI scalar without fermionic backreaction:}
Setting $\bar\rho_D=\bar p_D=0$ and $\langle\widehat{\mathcal J}_\phi^{(D)}\rangle_{\rm ren}=0$, the Friedmann constraint reduces to Eq.~\eqref{130} with $\bar\rho_D=0$, i.e. $3H^2=\kappa V(\phi)/\mathcal C$. For $V(\phi)>0$ and $\mathcal C>0$ this forbids $H=0$ at a regular point, so a spatially flat bounce is impossible in this DBI-only limit.

\paragraph{ DBI scalar with fermionic backreaction:}
With fermions included, Eq.~\eqref{130} allows $H_b=0$ provided the renormalized energy density satisfies Eq.~\eqref{177}, $\bar\rho_{D,b}=-V_b$. The bounce further requires Eq.~\eqref{179}, $\bar p_{D,b}<V_b$ (equivalently $\dot H_b>0$ via Eq.~\eqref{178}). Thus fermionic backreaction can open the possibility of a flat bounce at the level of the field equations, but whether it is realized is a dynamical and state-dependent question.

The difference between these two regimes is important: the DBI scalar alone with a positive potential gives a positive energy density, whereas fermionic backreaction can modify the total energy density and enthalpy. Whether this modification produces a regular bounce is a dynamical question that must be answered by solving the coupled equations.\\

\section{Renormalized fermionic backreaction in emergent FLRW}
\label{sec:ren_backreaction}

To construct an explicit semiclassical bouncing solution one must compute the renormalized fermionic sources $\bar\rho_D$ and $\bar p_D$ in the emergent FLRW geometry (Eq.~\eqref{90}) for a specified quantum state, and then solve the coupled background system with these sources.

\subsection{Mode expansion of the Dirac field}
\label{sec:dirac_modes}

Using the emergent proper time $\bar t$ (Eq.~\eqref{91}), the emergent line element is
\begin{equation}
 d\bar s^2=-d\bar t^2+a^2(\bar t)\,d\vec x^{\,2}.
\label{201}
\end{equation}
Introduce the rescaled spinor $\chi\equiv a^{3/2}\psi$. Indeed, in a standard FLRW tetrad the Dirac equation for $\psi$ contains the spin-connection (``Hubble friction'') term $\tfrac{3}{2}H\,\gamma^{0}$ \cite{BirrellDavies1982,Wald1994,Pollock2010,Hammad2024}, schematically
\begin{equation}
\left[i\gamma^{0}\left(\partial_{\bar t}+\tfrac{3}{2}H\right)+i\frac{\gamma^{i}k_i}{a(\bar t)}-m_{\rm eff}(\phi)\right]\psi_{\vec k}(\bar t)=0.
\label{202}
\end{equation}
With $\chi=a^{3/2}\psi$ one has $\left(\partial_{\bar t}+\tfrac{3}{2}H\right)\psi=a^{-3/2}\partial_{\bar t}\chi$, for $a(\bar{t})>0$, so the friction term cancels and the mode equation becomes
\begin{equation}
\left[i\gamma^{0}\partial_{\bar t}+i\frac{\gamma^{i}k_i}{a(\bar t)}-m_{\rm eff}(\phi)\right] \chi_{\vec k}(\bar t)=0,
\label{203}
\end{equation}
where $m_{\rm eff}(\phi)$ is defined in Eq.~\eqref{22}. Expanding in helicity eigenstates, the mode functions can be written in terms of two complex amplitudes, $h_k^{I}(\bar t)$ and $h_k^{II}(\bar t)$, which satisfy the coupled system
\begin{align}
\dot h_k^{I}&=-i\,m_{\rm eff}\,h_k^{I}-i\,\frac{k}{a}\,h_k^{II},\nonumber\\
\dot h_k^{II}&=+i\,m_{\rm eff}\,h_k^{II}-i\,\frac{k}{a}\,h_k^{I},
\label{204}
\end{align}
together with the normalization $|h_k^{I}|^2+|h_k^{II}|^2=1$ (dots denote $d/d\bar t$).

Equation~\eqref{204} encodes the time evolution of each comoving Fourier mode of the Dirac field in the \emph{emergent} FLRW geometry \eqref{201} with respect to the emergent proper time $\bar t$. In a helicity basis, the rescaled Dirac mode spinor is parameterized by two complex amplitudes $h_k^{I}(\bar t)$ and $h_k^{II}(\bar t)$, which correspond to the two independent time-dependent spinor components. The expansion enters through the redshifting physical momentum $k/a(\bar t)$, which mixes these components, while the effective mass $m_{\rm eff}(\phi)$ induces opposite phase rotations for $h_k^{I}$ and $h_k^{II}$. This time-dependent mixing is the origin of Bogoliubov mode mixing and fermionic particle production in nonstationary (here, emergent FLRW) backgrounds, and it is what ultimately sources the renormalized energy density and pressure via mode sums. The normalization $|h_k^{I}|^2+|h_k^{II}|^2=1$ expresses conservation of the Dirac inner product (equivalently, unitarity of the mode evolution / preservation of the canonical anticommutation relations) for real $m_{\rm eff}$ \cite{BirrellDavies1982,Wald1994,Pollock2010}.\\

\subsection{Bare energy density and pressure}
\label{sec:bare_rho_p}

For a homogeneous and isotropic quantum state (cf.\ Eq.~\eqref{201}), the renormalized Dirac stress tensor in the \emph{emergent} FLRW frame takes the perfect-fluid form (Eq.~\eqref{127}). Therefore, it suffices to compute the emergent-frame energy density $\bar\rho_D$ and pressure $\bar p_D$. In terms of the helicity mode functions $h_k^{I}(\bar t)$ and $h_k^{II}(\bar t)$ one obtains the formally divergent (bare) mode-sum expressions
\begin{align}
\bar\rho_D^{\rm (bare)}(\bar t)
&=\frac{2}{(2\pi)^3}\int d^3k\,\Bigg[
m_{\rm eff}\big(|h_k^{I}|^2-|h_k^{II}|^2\big)
\nonumber\\ +2\,\frac{k}{a}\,\Re\!\big(h_k^{I}h_k^{II*}\big)
\Bigg],
\label{205}\\
\bar p_D^{\rm (bare)}(\bar t)
&=\frac{2}{3(2\pi)^3}\int d^3k\,\Bigg[
2\,\frac{k}{a}\,\Re\!\big(h_k^{I}h_k^{II*}\big)
\Bigg],
\label{206}
\end{align}
where the overall factor $2$ accounts for the two helicities and $\Re(\cdots)$ denotes the real part.
The term proportional to $m_{\rm eff}$ in $\bar\rho_D^{\rm (bare)}$ is the mass contribution, involving the difference
$|h_k^{I}|^2-|h_k^{II}|^2$, while the terms proportional to $k/a$ represent the kinetic (momentum) contribution and depend on the interference product $h_k^{I}h_k^{II*}$. In contrast, the pressure receives contributions only from the kinetic term, as expected for an isotropic perfect fluid.

\subsection{Adiabatic renormalization}
\label{sec:adiabatic_renorm}

The mode integrals for the emergent-frame energy density and pressure, Eqs.~\eqref{205}--\eqref{206} (with the mode dynamics fixed by Eq.~\eqref{204} in the emergent FLRW geometry \eqref{201}), are ultraviolet divergent and must be renormalized. A practical and widely used scheme in FLRW spacetimes is \emph{adiabatic regularization} \cite{BirrellDavies1982,Wald1994,Landete2013,Landete2014,delRio2017}, which implements renormalization directly at the level of the mode sums. The main reason for using it here is that in spatially homogeneous backgrounds it provides an explicitly covariant, local subtraction prescription that (i) removes the UV divergences mode by mode, (ii) preserves the symmetry of the background (homogeneity/isotropy), and (iii) yields a conserved renormalized stress tensor that can be fed consistently into the semiclassical Friedmann equations \cite{BirrellDavies1982,Wald1994,Landete2013,Landete2014}.

The basic idea is to isolate the state-independent short-distance (high-$k$) contributions that mimic flat-space vacuum fluctuations, but now in a slowly varying background. Concretely, one constructs an \emph{adiabatic} expansion of the fermionic mode functions in powers of time derivatives of the background quantities, here the scale factor $a(\bar t)$ and the effective mass $m_{\rm eff}(\bar t)$. This is closely related to (and often informally called) a WKB expansion: both are asymptotic ``slow-variation'' expansions built from the instantaneous frequency and its time derivatives \cite{BirrellDavies1982,Wald1994,Landete2013,Landete2014}. In our usage, \emph{WKB} refers to the semiclassical expansion used earlier to obtain spin-dependent propagation, whereas \emph{adiabatic} refers to using an analogous derivative expansion specifically as a \emph{renormalization} tool, i.e. to generate the subtraction terms that reproduce the universal high-$k$ behavior of the stress-tensor mode sums \cite{Landete2013,Landete2014,delRio2017}. The corresponding zeroth-order (instantaneous) notion of positive frequency is governed by the time-dependent frequency
\begin{equation}
\omega_k(\bar t)=\sqrt{\left(\frac{k}{a(\bar t)}\right)^2+m_{\rm eff}^2(\bar t)},
\label{207}
\end{equation}
which is the natural generalization of the Minkowski dispersion relation with the physical momentum $k/a(\bar t)$ and a time-dependent mass.

Adiabatic regularization then defines the renormalized observables by subtracting, mode by mode, the adiabatic contributions to the energy density and pressure that reproduce the ultraviolet behavior of the bare expressions. For the stress tensor in four spacetime dimensions, one must subtract through \emph{fourth adiabatic order} to remove all UV divergences (and to obtain a conserved, local renormalized stress tensor) \cite{Landete2013,Landete2014,delRio2017}. This yields
\ben
\bar\rho_D(\bar t)=\bar\rho_D^{\rm (bare)}(\bar t)-\bar\rho_D^{\rm (ad,0-4)}(\bar t),
\nonumber\\
\bar p_D(\bar t)=\bar p_D^{\rm (bare)}(\bar t)-\bar p_D^{\rm (ad,0-4)}(\bar t).
\label{208}
\een
In Eq.~\eqref{208}, the label ${(ad,0\text{--}4)}$ means that the subtraction term is the \emph{sum of the adiabatic contributions from zeroth up to fourth adiabatic order}:
\begin{equation}
\bar\rho_D^{\rm (ad,0\text{--}4)}(\bar t)
=\sum_{n=0}^{4}\bar\rho_D^{\rm (ad,n)}(\bar t),
\qquad
\bar p_D^{\rm (ad,0\text{--}4)}(\bar t)
=\sum_{n=0}^{4}\bar p_D^{\rm (ad,n)}(\bar t).
\label{209}
\end{equation}
Here ``adiabatic order'' is the number of $\bar t$-derivatives of the background entering the WKB/adiabatic expansion built from $a(\bar t)$ and $m_{\rm eff}(\bar t)$: zeroth order has no derivatives, first order has one (e.g.\ $\dot a$, $\dot m_{\rm eff}$), second order has two (e.g.\ $\ddot a$, $(\dot a)^2$, $\ddot m_{\rm eff}$, $\dot a\,\dot m_{\rm eff}$), and so on.

The subtraction is carried out through \emph{fourth} adiabatic order because, in $3+1$ dimensions, renormalization of the stress tensor (hence $\bar\rho_D$ and $\bar p_D$) requires removing all UV divergent pieces, and these are entirely contained in the adiabatic expansion up to order $4$ \cite{Landete2013,Landete2014}.

\subsection{Closing the semiclassical system and bounce construction}
\label{sec:closing_system}

Once the quantum state is fixed (for instance by imposing an adiabatic vacuum at some initial time in the contracting phase), the mode system \eqref{204} together with the adiabatic subtraction prescription \eqref{208} determines the renormalized fermionic sources $\bar\rho_D(\bar t)$ and $\bar p_D(\bar t)$. These sources drive the semiclassical background through the Friedmann equations \eqref{130}--\eqref{131}, the Dirac contribution to the scalar source $\langle\widehat{\mathcal J}_\phi^{(D)}\rangle_{\rm ren}$ in \eqref{153}, and the continuity equation \eqref{162}. A self-consistent bounce is obtained by solving this coupled system and then verifying that the bounce and regularity conditions \eqref{176}, \eqref{177}, \eqref{179}, and \eqref{192}--\eqref{193} are satisfied over a finite interval around the bounce.

\section{Cosmological perturbations and stability across the bounce}
\label{sec:perturbations_stability}

Once a self-consistent bouncing background is constructed, physical viability still hinges on the behavior of fluctuations about that background. In a contracting phase even tiny inhomogeneities and anisotropies can grow, and near the bounce the effective theory can develop instabilities (ghosts, gradient instabilities, or strong coupling) that would invalidate the semiclassical solution. Therefore, one must check that scalar and tensor perturbations remain well-behaved across the full evolution—contraction, bounce, and subsequent expansion—so that the background is an attractor and the resulting spectra can be meaningfully compared with observations.

\subsection{Scalar perturbations}
\label{sec:scalar_pert}

For the DBI scalar (a $P(X,\phi)$ theory), the comoving curvature perturbation $\mathcal R$ is described by the quadratic action \cite{GarrigaMukhanov1999}
\begin{equation}
S^{(2)}_{\mathcal R}=\frac12\int d\eta\,d^3x\;z^2\left[(\mathcal R')^2-c_s^2(\nabla\mathcal R)^2\right],
\label{211}
\end{equation}
where $\eta$ is the conformal time associated with the gravitational metric $g_{\mu\nu}$, a prime denotes $d/d\eta$, and $c_s^2$ is the scalar sound speed (see Eq.~\eqref{13}). We use this ``gravitational'' conformal time because $\mathcal R$ is defined as the gauge-invariant curvature perturbation of the spacetime geometry sourced by $g_{\mu\nu}$, and its quadratic action follows from expanding the Einstein-DBI scalar system around the FLRW background. The disformal/emergent clock $\bar t$ (and the associated conformal time $\bar\eta$, defined by $d\bar\eta \equiv d\bar t/a(\bar t)$ with $a(\bar t)\equiv a(t(\bar t))$) is instead relevant for the propagation of the fermionic sector on the emergent metric; its impact on scalar perturbations enters indirectly through the background functions in Eq.~\eqref{211}. In our setup, the background quantity $z(\eta)$ and the coefficients appearing in Eq.~\eqref{211} are determined by the full semiclassical dynamics: they depend on $H(\eta)$ and $\dot H(\eta)$ are fixed by the renormalized fermionic backreaction.

\subsection{Tensor perturbations}
\label{sec:tensor_pert}

Tensor perturbations are the transverse--traceless fluctuations $h_{ij}$ of the gravitational metric $g_{\mu\nu}$. They are gauge invariant at linear order and their dynamics follow from the quadratic expansion of the Einstein--Hilbert action around the FLRW background. Upon Fourier decomposition one introduces the canonically normalized variable $\mu_k\equiv a\,h_k/\sqrt{2\kappa}$, which satisfies the standard tensor mode equation \cite{Mukhanov2005,BrandenbergerPeter2017}
\begin{equation}
\mu_k''+\left(k^2-\frac{a''}{a}\right)\mu_k=0.
\label{212}
\end{equation}
The ``pump'' term $a''/a$ captures how the time-dependent background amplifies or suppresses gravitational waves; therefore, tensor stability across the bounce amounts to verifying that $a(\eta)$ remains regular and that the effective potential $a''/a$ does not lead to singular behavior of $h_k$ for the relevant modes. Although one may also describe propagation in terms of the emergent/characteristic geometry associated with k-essence, which can be packaged as an additional dispersive/effective-mass contribution \cite{Bhunia2026GW}, this refinement is not required for our present purpose: here the emergent sector influences tensors primarily through its semiclassical backreaction on the background history $a(\eta)$ entering Eq.~\eqref{212}.

\subsection{Stability criteria}
\label{sec:stability_criteria}

Having constructed a nonsingular background, viability further requires that linear perturbations remain well behaved throughout contraction, the bounce, and the subsequent expansion. Concretely, one must check: (i) \emph{absence of ghosts}, i.e. positive kinetic terms in the quadratic action (for scalars this requires $z^2>0$); (ii) \emph{absence of gradient instabilities}, i.e. positive squared propagation speeds (for the DBI scalar this means $c_s^2>0$, equivalently $\mathcal C^2>0$); and (iii) \emph{regular evolution across the turning point} $H=0$, which is best assessed using gauge-invariant variables that remain finite at the bounce and verifying their continuity (or matching) in a fixed gauge. Finally, since contraction can amplify shear, one must ensure that anisotropies remain under control, and that the semiclassical description stays reliable, in the sense that stress-tensor fluctuations remain subdominant compared to the renormalized mean sources driving the background.\\

\section{Discussion and Conclusion}
\label{sec:discussion_conclusion}

Sections~\ref{sec:cosmological_reduction} --\ref{sec:gravitational_focusing} established the coupled Einstein--DBI--Dirac system in which gravity is governed by $g_{\mu\nu}$ while fermions propagate on the DBI-induced emergent metric $\bar G_{\mu\nu}$ (Eq.~\eqref{90}). The key model-specific ingredient is the DBI factor $\mathcal C$ (Eq.~\eqref{125}), which controls when the emergent geometry is Lorentzian and also sets the scalar characteristic speed via the DBI sound speed (Eq.~\eqref{13}) \cite{GarrigaMukhanov1999,Babichev2008}. Within this framework, a regular bounce in spatially flat FLRW is defined by the geometric conditions in Eq.~\eqref{176}. Evaluated on the background Einstein equations (Eqs.~\eqref{118}--\eqref{119}), these conditions become algebraic constraints on the emergent-frame fermionic sources: the Friedmann constraint fixes $\bar\rho_{D,b}=-V_b$ (Eq.~\eqref{177}) and the turning-point condition requires $\bar p_{D,b}<V_b$ (Eq.~\eqref{179}), implying gravitational-frame NEC violation (Eq.~\eqref{183}). Put differently, in the DBI-only limit with $V(\phi)>0$, the Friedmann constraint (Eq.~\eqref{118}) cannot be satisfied at a regular turning point in a spatially flat FLRW background, so one cannot achieve $H=0$ (and hence a flat bounce) without additional sources.

Importantly, these bounce requirements are not additional conditions imposed by hand; they are consistent with the coupled dynamics provided that the fermionic sources and the scalar source term are computed from the same quantum state. Energy exchange between the DBI scalar and Dirac sectors is fixed by the balance laws (Eqs.~\eqref{112}--\eqref{114}), which in FLRW reduce to the interacting continuity equations (Eqs.~\eqref{160}--\eqref{162}); as a result, once $\bar\rho_D$, $\bar p_D$, and $\langle\widehat{\mathcal J}_\phi^{(D)}\rangle_{\rm ren}$ are obtained consistently (Sec.~\ref{sec:ren_backreaction}), the Friedmann constraint (Eq.~\eqref{130}) is preserved along the evolution, including through any putative turning point.

A central model-specific issue is that a local minimum of $a(t)$ does not automatically guarantee global singularity avoidance. While gravitational invariants can remain finite at the bounce when $\dot H_b$ is finite, the corresponding invariants in the emergent geometry are enhanced by powers of $\mathcal C^{-1}$ (Eqs.~\eqref{190}--\eqref{193}). Therefore, regularity requires maintaining a Lorentzian emergent metric ($\mathcal C>0$, Eq.~\eqref{125}) and satisfying the bounds in Eqs.~\eqref{192}--\eqref{193} over a finite interval around the bounce, not merely at $t_b$. Establishing true nonsingularity thus calls for a global analysis (including geodesic extendibility in both metrics), beyond checking the instantaneous bounce conditions.

Whether the required negative enthalpy and regularity conditions are actually realized is a state-dependent semiclassical question. In practice, one must specify an admissible quantum state for the Dirac field (e.g.\ an adiabatic vacuum in the contracting phase), evolve the fermionic modes in the emergent FLRW geometry (Eq.~\eqref{204}), and renormalize the resulting mode sums to obtain $\bar\rho_D$ and $\bar p_D$ via adiabatic subtraction (Eqs.~\eqref{205}--\eqref{209}). These renormalized sources then determine the background through Eqs.~\eqref{130}--\eqref{131}, together with the scalar source relation (Eq.~\eqref{153}) and the balance law (Eq.~\eqref{162}). Consistency also requires that the chosen state respects the assumed homogeneity and isotropy (no residual anisotropic stress) and that semiclassical gravity remains under control, in the sense that stress-tensor fluctuations do not invalidate the mean-field description \cite{BirrellDavies1982,Wald1984}.

Finally, observational consequences require perturbations around an explicit, self-consistent bouncing solution. We did not undertake any observational study via data analysis or related empirical examples; this work is purely theoretical and analytical. The scalar sector depends on the DBI sound speed and on the time-dependent background sourced by the renormalized fermions through the quadratic action for $\mathcal R$ (Eq.~\eqref{211}), while tensor modes follow the $g$-frame evolution through Eq.~\eqref{212}. Any viable scenario must therefore demonstrate perturbative stability across contraction, bounce, and expansion (no ghost/gradient instabilities and controlled anisotropies), as outlined in Sec.~\ref{sec:perturbations_stability} and emphasized in bouncing-cosmology reviews \cite{NovelloPerezBergliaffa2015}. Carrying out the explicit renormalized backreaction computation and the full perturbation/stability analysis for concrete states and parameter choices is left for future work.

Beyond the bounce mechanism studied here, the same Einstein-DBI-Dirac setup could in principle be pushed toward phenomenology: early-universe applications (for instance, setting pre-bounce initial conditions and predicting primordial spectra), effective dark-matter or dark-energy behavior emerging from the fermionic sector and/or the DBI scalar, and even late-time acceleration in the current universe \cite{Bertone2005,Copeland2006,DindaBanerjee2024}. One can also ask whether the resulting changes to the background expansion history might help with outstanding cosmological tensions, in particular the Hubble-constant ($H_0$) tension \cite{Planck2018,Verde2019,DiValentino2021}. Addressing any of these questions quantitatively would require choosing explicit quantum states and parameter values, computing the renormalized backreaction, and confronting the predictions with observations; all of these directions are beyond the scope of the present work.

\begin{acknowledgments}
G.M. (an IUCAA Associate) acknowledges the Inter-University Centre for Astronomy and Astrophysics (IUCAA), Pune, India, for facilitating part of this work during their visit. G.M. thanks the COST Association (CA21136 CosmoVerse), European Union, for the opportunity to participate in this international association as a group member. G.M. extends his gratitude to all undergraduate, postgraduate, and doctoral students, along with his teachers, collaborators, well-wishers, and his son (Aditya), whose support has significantly enhanced his academic journey.\\

\textbf{Conflicts of interest:} The author declares no competing financial or personal interests.\\


\textbf{Data availability:} This is a purely theoretical and analytical study; no experimental or observational data were used or analyzed.\\

\end{acknowledgments}

\end{document}